\documentclass[10pt, notitlepage, reqno]{amsart}% Document starts from the title page and eqs numbers appear on the right
\usepackage[utf8]{inputenc}
\usepackage[T1]{fontenc}
\usepackage[british]{babel}

\usepackage{times}
\usepackage{amsaddr, amsbsy, amscd, amsfonts, amsmath, amssymb, amsthm, dsfont, mathrsfs, mathtools}
\usepackage[pdfusetitle,
        pdfauthor={D. Ferretti},
		pdfsubject={Paper in Mathematical Physics},%
		pdfkeywords={%
                Many-body Quantum Mechanics, Effective Bosonic Dynamics, Mean-Field, High-Density%
            }]{hyperref}
\usepackage{enumitem}
\usepackage{faktor}
\usepackage{xparse}
\usepackage{soul, xcolor}
\usepackage[bottom, hang, flushmargin]{footmisc}
\usepackage{eqnarray}
\usepackage{scalerel, stackengine}
\usepackage{fancyhdr}
\usepackage{indentfirst}
\usepackage[square,comma,numbers]{natbib}

\usepackage[a4paper, hmargin=2.5cm, vmargin={1.375cm, 1.5cm}, nomarginpar, hcentering, includeheadfoot]{geometry}
\usepackage[toc, page]{appendix}
\let\oldtocsection=\tocsection
\let\oldtocsubsection=\tocsubsection
\let\oldtocsubsubsection=\tocsubsubsection

\renewcommand{\tocsection}[2]{%
    \bfseries\oldtocsection{#1}{#2}%
}
\renewcommand{\tocsubsection}[2]{%
  \hspace{1.5em}%
  \oldtocsubsection{#1}{#2}
}
\renewcommand{\tocsubsubsection}[2]{%
    \hspace{2.5em}%
    \oldtocsubsubsection{#1}{#2}%
}

\makeatletter
\renewcommand{\section}{%
    \@startsection{section}%
    {1}% level
    {0em}% indent
    {1.25cm \@plus 0.1ex \@minus -0.05ex}% Beforeskip
    {0.625cm \@plus 0.2em}% Afterskip
    {\centering\Large\scshape}% Style
}

\renewcommand{\subsection}{%
    \@startsection{subsection}%
    {2}% level
    {0em}% indent
    {0.625cm \@plus 0.1ex \@minus -0.05ex}% Beforeskip
    {0.208cm \@plus 0.2em}% Afterskip
    {\bf\large}% Style
}

\renewcommand{\subsubsection}{%
  \@startsection{subsubsection}%
    {3}% level
    {0em}% indent
    {0.315cm \@plus 0.1ex \@minus -0.05ex}% Beforeskip
    {-0.208cm \@plus 0.2em}% Afterskip
    {\normalfont\normalsize\bfseries}% Style
}

\renewcommand{\paragraph}[1]{%
  \par% ensure starting on a new paragraph
  \addvspace{\medskipamount}% some vertical space
  \noindent\textit{#1\@addpunct{.}}\quad\ignorespaces
}

\makeatother

\theoremstyle{definition}
\newtheorem{defn}{Definition}
\newtheorem{assumption}{Assumption}
\theoremstyle{plain}
\newtheorem{remark}{Remark}
\newtheorem{theo}{Theorem}[section]
\newtheorem{lemma}[theo]{Lemma}
\newtheorem{prop}[theo]{Proposition}
\newtheorem{cor}[theo]{Corollary}

\numberwithin{equation}{section}
\numberwithin{defn}{section}
\numberwithin{remark}{section}

\providecommand{\hide}[1]{}

\setstcolor{red}

\ProvideDocumentCommand \comment {o m m}{%
    \hl{#2}\footnote{%
        \IfValueT{#1}{#1:} \textcolor{red}{#3.}%
    }%
}

\newcommand{\ie}{\hbox{\emph{i.e.}}}
\newcommand{\eg}{\hbox{\emph{e.g.}}}
\newcommand{\cfr}{\hbox{\emph{cf.}}}

\RenewDocumentCommand \newline {o}{%
\hfill\\[\IfValueTF{#1}{#1}{0} pt]
}
\newcommand{\ts}{\mspace{0.75mu}}       % TINY SPACE 
\newcommand{\nts}{\mspace{-0.75mu}}

\newcommand{\ls}{\mspace{1.5mu}}        % LITTLE SPACE
\newcommand{\nls}{\mspace{-1.5mu}}

\newcommand{\ns}{\mspace{-6mu}}

\newcommand{\Ls}{\mspace{9mu}}          % LARGE SPACE
\newcommand{\nLs}{\mspace{-9mu}}

\newcommand{\hs}{\mspace{13.5mu}}       % HUGE SPACE
\newcommand{\nhs}{\mspace{-13.5mu}}

\newcommand{\nquad}{\mspace{-18mu}}
\newcommand{\nqquad}{\mspace{-36mu}}

\renewcommand{\Im}{\mathrm{Im}}
\renewcommand{\Re}{\mathrm{Re}}

\DeclareMathOperator{\var}{\mathbb{V}ar}

\let\oldker\ker
\let\oldforall\forall
\let\oldexists\exists
\renewcommand{\forall}{\oldforall\,}
\RenewDocumentCommand \exists {s}{%
    \IfBooleanTF{#1}{\oldexists!}{\oldexists} \;%
}
\newcommand \infrac[2]{%        % Inline fraction
    {{}^{#1}}\!/\nls {{}_{#2}}\ls %
}

\RenewDocumentCommand \to {o}{%
    \IfValueTF{#1}{%
        \xrightarrow[\,#1\,]{\;}%
    }{%
        \,\rightarrow\,%
    }%
}

\NewDocumentCommand \fromToParser {m m m}{%
    \IfValueTF{#3}{%
        \fromTo{#1}{#2}[#3]%
    }{%
        \fromTo{#1}{#2}%
    }%
}
\NewDocumentCommand \fromTo {m m o}{%
    #1\! \IfValueTF{#3}{%
            \to[#3]
        }{%
            \to[\!\quad\!]
        } \!#2%
}

\NewDocumentCommand \maps {m >{\SplitArgument{2}{;}} m}{%
    #1\!: \fromToParser #2%
}

\NewDocumentCommand \defsym {s}{%
    \IfBooleanTF{#1}{%
        =\vcentcolon%
    }{%
        \vcentcolon=%
    }%
}

\ProvideDocumentCommand \conj {s m}{%
    \IfBooleanTF{#1}{%
        \overline{#2}%
    }{%
        \bar{#2}%
    }%
}

\newcommand{\integrand}[2]{\ls #2 \mspace{7mu} #1}

\NewDocumentCommand \integralLimits {m m}{%
    _{\ls\mathrlap{#1}\nls}\IfValueTF{#2}{^{\,\mathrlap{#2}\!}\nls}{\,\,}%
}

\NewDocumentCommand \integrate { >{\SplitArgument{1}{;}} o >{\SplitArgument{1}{;}} m}{%
    \int \IfValueTF{#1}{\integralLimits #1}{\nls} \integrand #2%
}

\newcommand{\C}{\mathbb{C}}
\newcommand{\R}{\mathbb{R}}

\newcommand{\N}{\mathbb{N}}
\newcommand{\No}{\mathbb{N}_0}
\NewDocumentCommand \Z {o}{%
    \IfValueTF{#1}{%
        \mathbb{Z}_{\,#1}%
    }{%
        \mathbb{Z}%
    }%
}
\NewDocumentCommand \T {o}{\mathbb{T}\IfValueT{#1}{^{\mspace{1.125mu} #1}}}

\NewDocumentCommand \abs {s m}{%
    \IfBooleanTF{#1}{\left\lvert#2\right\rvert}{\lvert#2\rvert}%
}
\renewcommand*{\vec}[1]{\boldsymbol{#1}}

\newcommand{\Id}{\mathds{1}}
\stackMath
\renewcommand\widehat[1]{%
\savestack{\tmpbox}{\stretchto{%
    \scaleto{%
        \scalerel*[\widthof{\ensuremath{#1}}]{\kern.1pt\mathchar"0362\kern.1pt}%
        {\rule{0ex}{\textheight}}%WIDTH-LIMITED CIRCUMFLEX
    }{\textheight}% 
}{2.4ex}}%
\stackon[-6.9pt]{#1}{\tmpbox}%
}
\NewDocumentCommand \FT {s m}{%
    \IfBooleanTF{#1}{%
        \widehat{#2}%
    }{%
        \hat{#2}%
    }%
}
\NewDocumentCommand \hilbert{s}{%
    \IfBooleanTF{#1}{\mathfrak{H}}{\mathscr{H}}%
}
\NewDocumentCommand \scalar { m m o }{%
    \langle#1,\,#2\rangle\IfValueT{#3}{_{#3}}%
}
\NewDocumentCommand \norm { s m o }{%
    \IfBooleanTF{#1}{\left\lVert #2\right\rVert}{\lVert #2\rVert}\IfValueT{#3}{_{#3}}%
}

\newcommand*{\dom}[1]{\mathfrak{D}(#1)}     % Operator domain
\newcommand*{\fdom}[1]{\mathfrak{Q}(#1)}    % Form domain

\renewcommand*{\ker}[1]{\oldker(#1)}
\newcommand*{\adj}[1]{{#1}^{\ast}}
\NewDocumentCommand \tr {s o}{%
    \mathop{\mathrm{Tr}}\IfValueT{#2}{%
        \IfBooleanTF{#1}{%
            \nls\left(#2\right)%
        }{%
        \ls (#2)%
        }%
    }%
}
\NewDocumentCommand \schatten { s m o }{%
    \mathfrak{L}^{#2}\IfValueT{#3}{%
        \IfBooleanTF{#1}{%
            \!\left(#3\right)\nls }{%
            (#3)%
        }%
    }%
}
\NewDocumentCommand \sobtr { s m m o }{%
    \mathfrak{W}^{\ts #2, \ls #3}\IfValueT{#4}{%
        \IfBooleanTF{#1}{%
            \!\left(#4\right)\nls }{%
            (#4)%
        }%
    }%
}

\NewDocumentCommand \linear { s m }{%
    \mathscr{L}\IfBooleanTF{#1}{%
        \!\left(#2\right)\nls%
    }{%
        (#2)%
    }%
}

\NewDocumentCommand \alinear { s m }{%
    \mspace{6mu}\overline{\mspace{-6mu}\mathscr{L}\,}\!\IfBooleanTF{#1}{%
        \!\left(#2\right)\nls%
    }{%
        (#2)%
    }%
}

\NewDocumentCommand \bounded { s m }{%
    \mathscr{B}\IfBooleanTF{#1}{%
        \nls\left(#2\right)%
    }{%
        (#2)%
    }%
}

\NewDocumentCommand \abounded { s m }{%
    \,\overline{\!\mathscr{B}\,}\nls\IfBooleanTF{#1}{%
        \nls\left(#2\right)%
    }{%
        (#2)%
    }%
}

\NewDocumentCommand \unitary { s m }{%
    \mathscr{U}\IfBooleanTF{#1}{%
        \!\nls\left(#2\right)%
    }{%
        \nls(#2)%
    }%
}

\NewDocumentCommand \aunitary { s m }{%
    \,\overline{\!\mathscr{U}}\IfBooleanTF{#1}{%
        \!\nls\left(#2\right)%
    }{%
        \nls(#2)%
    }%
}

\NewDocumentCommand \dualL {s}{%
    \IfBooleanTF{#1}{%
        \frac{2\pi}{L}\Z^3%
    }{%
        \tfrac{2\pi}{L}\ls\Z^3%
    }%
}

\allowdisplaybreaks

\title[Locally Uniform-in-Time Dynamics of Weakly Interacting Bosons at High Density]{\texorpdfstring{\large Locally Uniform-in-Time Control for the\\[-2.5pt] Effective Dynamics of Weakly Interacting Bosons\\[2.5pt] in the Iterated High-Density Thermodynamic Limit}{Locally Uniform-in-Time Control for the Effective Dynamics of Weakly Interacting Bosons in the Iterated High-Density Thermodynamic Limit}}

\author[D. Ferretti]{Daniele Ferretti}
\address{\vspace{-0.25cm}\small Ludwig--Maximilians-Universit\"at, Theresienstra{\ss}e 39---80333, M\"unchen (DE)\\{\footnotesize \textsf{daniele.ferretti@math.lmu.de} }
}

\thanks{ORCiD: \href{https://orcid.org/0000-0003-4088-6574}{0000-0003-4088-6574}.\newline
The author acknowledges the support of the GNFM Gruppo Nazionale per la Fisica Matematica - INdAM}

\begin{document}

\begin{abstract}
    The validity of the Hartree description for the evolution of $N$ weakly interacting bosons on the three-dimensional torus $\R^3/( L\, \Z^3 )$ is investigated in the grand canonical picture, in the regime where the coupling constant is inversely proportional to the system density $\varrho=N/L^3$.
    A class of initial (quasi-canonical) coherent states exhibiting (quasi-)complete Bose--Einstein condensation is considered.
    For such states, the corresponding one-particle reduced density matrix has recently been shown~\cite{FeKo25} to converge, in the iterated high-density thermodynamic limit, towards the projection onto the condensate order parameter, which evolves according to the nonlinear Hartree equation.
    While this convergence was previously established only on a specific finite time interval whose endpoint depends on the initial data, the present work removes this restriction and shows convergence uniformly on \emph{every} compact time interval.
    Moreover, the macroscopic evolution of the condensate order parameter is identified through an explicitly solvable limiting nonlinear equation.\newline[10]
\begin{footnotesize}

\noindent \emph{MSC 2020:
    %35B25; %   Partial differential equations - Singular perturbations
    %35P15;%    Partial differential equations - Estimation of eigenvalues, upper and lower bounds
    35Q40; %  PDEs in connection with quantum mechanics
    46N50; %    Functional analysis - Applications in quantum physics
    %47A99; %    Operator theory - None of the above, but in this section
    %47B25; %   Symmetric and self-adjoint operators (unbounded)
    %70F07; %    Mechanics of particles and systems - Three-body problems
    81Q05; %    Quantum theory - Closed and approximate solutions to the Schrödinger, Dirac, Klein-Gordon and other equations of quantum mechanics
    %81Q10; %    Self-adjoint operator theory in quantum theory, including spectral analysis
    %81Q15; %    Quantum theory - Perturbation theories for operators and differential equations
    %81Q20; %     Semiclassical techniques, including WKB and Maslov methods applied to problems in quantum theory.
    81V70; %     Quantum theory - Many-body theory; quantum Hall effect
    81V73; %     Bosonic systems in quantum theory
    82C10.%    Quantum dynamics and nonequilibrium statistical mechanics
}
\end{footnotesize}
\end{abstract}

\maketitle

{\tableofcontents}

%-------------------------------------------
%  ######  ########  ######            ##    
% ##    ## ##       ##    ##         ####   
% ##       ##       ##                 ##   
%  ######  ######   ##                 ##   
%       ## ##       ##                 ##   
% ##    ## ##       ##    ## ###       ##   
%  ######  ########  ######  ###     ###### 
%-------------------------------------------

\section{Introduction}\label{sec:Intro}

A central problem in Statistical Mechanics is to construct effective equations describing the evolution of an interacting system in terms of a reduced set of collective degrees of freedom, starting from the underlying microscopic theory.\newline
In particular, the many-body evolution of low energy quantum particles is well described by the Schr\"odinger dynamics.
For bosonic systems, the Bose--Einstein condensation (first predicted by~\cite{Bo1924} and~\cite{Ei1924, Ei1925}, and experimentally verified by~\cite{Ke95} and~\cite{CoWi95}) is a quantum phase of matter that occurs when the temperature falls below a critical threshold and consists in the occupation of a single one-body state by a macroscopic fraction of particles.
The corresponding one-body wave function, whose squared $L^2$-norm is equal to the number of particles contained in the Bose--Einstein condensate (BEC), is known as the \emph{order parameter} and provides a natural effective description of the collective behaviour of the system.\newline
A well-established framework for investigating weakly interacting bosons in the high-density regime is the mean-field scaling (see, \eg~\cite{FrLe04},~\cite[Chapters 2--4]{BePoSc16},~\cite{Na23}, or~\cite{BoLeMiPe24} for a review), where the coupling constant is inversely proportional to the number of particles $N$.
In this case, the initial order parameter is $\sqrt{N}\varphi$, where $\varphi$ is a sufficiently regular normalised one-body wave function essentially localised in a region of volume of order one.
The effective dynamics is governed by the \emph{Hartree equation}
\begin{equation*}
    \begin{cases}
        i\ls\hbar\,\partial_t\ls \phi^{\ls t} = -\frac{\;\hbar^2\ns}{2m}\ts\Delta\ts\phi^{\ls t} + \big(V\!\ast \abs{\phi^{\ls t}}^2\big) \ls\phi^{\ls t},\qquad \text{in}\;\R^3,\\[-5pt]
        \phi^{\ls 0}=\varphi.
    \end{cases}
\end{equation*}
Its solution $\varphi^t$ represents the evolution of the order parameter.
More precisely, under mild assumptions on the interaction $V$, the normalised $k$-particle reduced density matrix $\gamma^{(k)}_{\Psi^t}$ converges, as $N\to\infty$, towards $\lvert\varphi^t\rangle\langle\varphi^t\rvert^{\ls\otimes\ls k}$, in a suitable topology.
Here, the many-body state $\Psi^t$ exhibits complete\footnote{The condensate occupation fraction converges to $1$ in the limit $N\to\infty$.} condensation and evolves according to the Schr\"odinger dynamics.\newline
The mean-field scaling stands as a good description of the behaviour of a high-density, weakly interacting Bose gas, at least for time scales of order one.
Indeed, owing to the dispersive character of the Hartree equation~\cite{DiLe23}, an initially localised condensate progressively spreads over larger spatial regions, resulting in a decrease of its \emph{sample density} over time.
Consequently, this model represents a high-density regime only as long as the effective volume over which the condensate is appreciably distributed remains much smaller than $N$.
To prevent this resulting dilution, one may confine the system within a bounded region~\cite{BeBoMo26}.

\medskip

\noindent In the present paper, a more challenging model is investigated for the weakly interacting, high-density Bose gas: the system is confined to a finite volume region whose size is allowed to diverge in the thermodynamic limit, while the coupling constant is inversely proportional to the system density.\newline
According to Bogoliubov's theory~\cite{Bo1947} for a homogeneous Bose gas, the dispersion relation $E_{\mathrm{Bog}}(\vec{p})$ of a quasi-particle with momentum $\vec{p}$ above the condensate is
$$E_{\mathrm{Bog}}(\vec{p})=\sqrt{\frac{\:\abs{\vec{p}}^4\!}{4\ls m^2} +4\pi\hbar^2\ls\varrho\ls a_{\mathrm{s}}\ls\frac{\:\abs{\vec{p}}^2\!}{\:m^2\!}\ls }\ls ,$$
where $a_{\mathrm{s}}$ stands for the $\mathrm{s}$-wave \emph{scattering length} associated with the pairwise potential $V$.
Crucially, the dispersion relation becomes linear at low momenta $\abs{\vec{p}}\nls \ll\nls  \hbar\ls  \sqrt{\varrho\ls a_{\mathrm{s}}\ls }\ls $.
Specifically, $E_{\mathrm{Bog}}(\vec{p})\approx c_s \abs{\vec{p}}$, where $c_s\!=\nls \frac{2\ls \hbar}{m}\ls \sqrt{\pi\ls  \varrho\ls a_{\mathrm{s}}\ls }\ls $ represents the group velocity at which fluctuations propagate through the condensate at zero temperature -- often referred to as the \emph{speed of sound}.
Any physically reasonable scaling regime that aims to model Bogoliubov's theory should ensure that $c_s$ remains finite and strictly positive in the limit under consideration.
Let $R$ denote the characteristic range of the potential $V$, and assume that its profile is fixed while the interaction strength scales as $\frac{1}{\varrho R^3}$.
Then, the scattering length admits the \emph{Born expansion}
$$a_{\mathrm{s}} \propto \frac{\norm{V}[1]}{\varrho R^2} \Big(1+O\big(\tfrac{1}{\varrho R^3}\nts\big)\!\Big),\qquad \varrho R^3\gg 1.$$
%$$a_{\mathrm{s}} = g_0\,\frac{m R^2}{\hbar^2}\,\frac{\norm{V}[1]}{4\pi\ls\varrho R^2} \Big(1+O\big(\tfrac{1}{\varrho R^3}\nts\big)\!\Big),\qquad \varrho R^3\gg 1,\; \frac{g_0\ls m R^2}{\hbar^2} = O(1).$$
This ensures that, at fixed interaction range (later chosen as the unit length), the speed of sound remains finite and nonzero when the density increases.
Note that the mean interparticle distance is much smaller than the interaction range in this regime, but it is much larger than the scattering length, since $\varrho\ls a_{\mathrm{s}}^3\ll 1$.
Moreover, the \emph{healing length} $\frac{1}{\!\sqrt{\varrho\ls a_{\mathrm{s}}\ls}\ls}$ is comparable with the interaction range, by construction.
In short,
$$a_{\mathrm{s}}\ll \varrho^{-\frac{1}{3}} \ll \frac{1}{\!\nls\sqrt{\varrho\ls a_{\mathrm{s}}\ls}\ls}.$$
In contrast to the usual mean-field scaling, the finite-volume Hartree dynamics provides an effective description of the many-body Schr\"odinger evolution in the regime $L\gg R,\, N \sim \varrho L^3$, and such an approximation eventually improves as the system density $\varrho$ increases.
The contribution of the present work is to extend the result obtained in~\cite[Theorem 2.3]{FeKo25}: there, the convergence on a time interval $t\in[0,T_*]$ was established, where $T_*>0$ is determined by the initial datum; here, such a constraint is removed and the proof holds for every fixed $t>0$ (actually, the result is even stronger, as the convergence holds uniformly on every compact time interval).

\subsection{The Model}

Working in units where $\hbar =1$, consider the Hamiltonian of an isolated system composed of $N$ nonrelativistic, spinless bosons of mass $\infrac{1}{2}$ confined to the torus $\Lambda_L\vcentcolon=\R^3/ (L \ls \Z^3)$:
\begin{equation}\label{def:Hamiltonian}
    H^N_{\nls\varrho,\ls L}\vcentcolon=-\sum_{i\,=\ls 1}^N\Delta_{\vec{x}_i}\nls +\frac{1}{\varrho}\ls \sum_{i\ls <\ls j}^N V_L(\vec{x}_i\nls -\vec{x}_j),\qquad \text{on } L^2_{\mathrm{s}}(\Lambda^N_L).
\end{equation}
Here, the interaction strength scales as $\varrho^{-1}$.
The pairwise interaction $\maps{V_L}{\Lambda_L;\R}$ is obtained by periodising a real-valued, spherically symmetric (nonzero) function $V_\infty\nls \in\nls L^1(\R^3)$, whose characteristic interaction range sets the unit length scale.
Assume that for some constants $C,\delta_1, \delta_2>0$,
\begin{equation}\label{eq:potentialDecay}
    0\leq V_\infty(\vec{y}) \leq \frac{C}{\;(1+\abs{\vec{y}})^{\ls 3\ls +\ls \delta_1}\nquad}\quad,\qquad \abs{ \FT{V}_\infty(\vec{q})} \leq \frac{C}{\;(1+\abs{\vec{q}})^{\ls 3\ls +\ls \delta_2}\nquad}\quad,\qquad\forall \vec{y},\vec{q}\in\R^3,
\end{equation}
where $\maps{\FT{V}_\infty}{\R^3;\R}$ denotes the Fourier transform\footnote{By the Riemann--Lebesgue lemma, $\FT{V}_\infty$ is at least $C^{\ts \lceil\delta_1-1\rceil}\mspace{-2.25mu}(\R^3)$ -- analogously, $V_\infty$ belongs to $C^{\ts \lceil\delta_2-1\rceil}\mspace{-2.25mu}(\R^3)$.%, and $\forall\epsilon\nls >\nls 0\quad\exists K\!\subset\nls \R^3$ compact set such that $\abs{\partial^{\ls \alpha}\FT{V}_\infty(\vec{p})}<\epsilon$, for any $\vec{p}\in \R^3\smallsetminus K$ and three-dimensional multi-index $\alpha$ with $|\alpha|\leq \lceil\delta_1\!-\nls 1\rceil$.
} of $V_\infty$
\begin{equation}\label{eq:potentialFT}
    \FT{V}_\infty:\:\vec{q}\,\longmapsto\nls \integrate[\R^3]{e^{-i\ls \vec{q}\ls \cdot\ls \vec{y}}\, V_\infty(\vec{y}); d\vec{y}},\qquad\vec{q}\in\R^3.
\end{equation}
The periodised potential is then given by the Fourier series
\begin{subequations}\label{eqs:pairwisePotentialConstruction}
\begin{equation}\label{def:pairwisePotential}
    V_L:\;\vec{x}\, \longmapsto\, \frac{1}{L^3}\:\sum_{\mathclap{\vec{p}\ls \in\frac{2\pi}{L}\Z^3}} \: e^{i\ls \vec{p}\ls \cdot\ls \vec{x}}\:\FT{V}_\infty(\vec{p}),\qquad \vec{x}\in\Lambda_L.
\end{equation}
In this framework, the \emph{Poisson summation formula} is valid (\cfr~\cite[Chapter VII, \S 2, Corollary 2.6]{StWe71}):
\begin{equation}\label{eq:Poisson}
    V_L(\vec{x})=\sum_{\mathclap{\vec{n}\ls \in\,\Z^3}}\:V_\infty(\vec{x}+\vec{n} L),\qquad \vec{x}\in\Lambda_L.
\end{equation}
\end{subequations}
More precisely,~\eqref{eq:Poisson} holds in the sense that both the Fourier series in~\eqref{def:pairwisePotential} and the periodisation sum in~\eqref{eq:Poisson} converge absolutely and uniformly on $\Lambda_L$, defining the same function $V_L$.
Several properties of $V_L$ follow:
\begin{itemize}
    \item identity~\eqref{eq:Poisson} implies $V_L\geq 0$;
    \item $V_L\in C^{\ls 0\nts}(\Lambda_L)$ due to the uniform convergence on the r.h.s. of~\eqref{eq:Poisson};
    \item $V_L\nls \xrightarrow[\mspace{-3.75mu}L\mspace{-0.75mu}\to\mspace{-0.75mu} \infty\mspace{-3.75mu}]{} \nls V_\infty$ pointwise, since definition~\eqref{def:pairwisePotential} recovers a Riemann sum in the limit;
    \item combining~\eqref{eq:Poisson} with the integrability of $V_\infty$ yields $V_L\!\in\nls L^1(\Lambda_L)$, with
    $$\norm{V_L}[1]\leq \norm{V_\infty}[L^1(\R^3)]=\vcentcolon\mathfrak{b}=\FT{V}_\infty(\vec{0})\vspace{-0.25cm}.$$
    Moreover, because of the decay condition~\eqref{eq:potentialDecay},
    $$\norm{V_L}[\infty]%\leq\norm{V_\infty}[L^{\infty}(\R^3)]\!+\frac{1}{L^{3\ls +\ls \delta_1}}\ns \sum_{\substack{\vec{n}\ls \in\,\Z^3 \ls :\\[1.5pt] \vec{n}\ls \neq\ls  \vec{0}}}\frac{C}{(\abs{\vec{n}}\nls -\nls \sqrt{3\ls}/2)^{\ls 3\ls +\ls \delta_1}}
    \leq \norm{V_\infty}[L^\infty(\R^3)]\! + O(L^{-3\ls -\ls \delta_1}).$$
    %since $\abs{\vec{x}\nls +\nls \vec{n}L}\geq L\ls (\mspace{0.75mu}\abs{\vec{n}}\nls -\nls \sqrt{3\ls}/2)$ for all $\vec{x}\nls \in\nls \Lambda_L$ and the series converges for any $\delta_1\nls >\nls 0$.
\end{itemize}
Owing to~\eqref{eq:Poisson}, $V_L$ is designed to model a pairwise potential on a torus, as each particle interacts with every other particle \emph{and} with their respective images in the copies of the box generated by the periodic boundary conditions.\newline
Since $V_L$ is bounded, the Hamiltonian $H^N_{\nls\varrho,\ls L}$ is self-adjoint on the domain $H^2(\Lambda^N_L)\cap L^2_{\mathrm{s}}(\Lambda^N_L)$.

\medskip

\noindent The goal is to establish that the Hartree equation provides an effective description of the many-body Schr\"odinger dynamics in the high-density thermodynamic limit, \ie~the regime obtained by letting the side length $L$ approach infinity with $N\sim \varrho L^3$, while keeping the system density $\varrho$ fixed and sufficiently large.
Indeed, although the results are presented in the iterated limit where $L\to\infty$ is taken \emph{before} $\varrho\to\infty$, the convergence in such a regime should be understood as a two-step procedure: first, the thermodynamic limit is taken at fixed density; subsequently, the approximation is shown to become exact in the high-density limit.
In particular, the rate of convergence quantifies the validity of the effective description for arbitrarily large but \emph{finite} densities.\hide{\newline
To be precise, the $N$-body Hamiltonians introduced above will subsequently be assembled into a single \emph{grand canonical} Hamiltonian acting on the \emph{symmetric Fock space}, with the initial states chosen so that their expected particle number is asymptotic to $\varrho L^3$.
}

\medskip

\hide{\noindent Notably, self-interactions -- arising from the force between each particle and its own images in the copies of the box produced by the periodic boundary conditions -- are absent in the Hamiltonian $H^N_{\nls\varrho,\ls L}$.
However, their contribution becomes negligible in the thermodynamic limit:
\begin{align*}
    \tfrac{N}{\varrho}\sum_{\mathclap{\substack{\vec{n}\ls \in\,\Z^3 \ls :\\[1.5pt] \vec{n}\ls \neq\ls  \vec{0}}}}\: V_\infty(\vec{n}L)\leq \tfrac{N}{\varrho}\sum_{\mathclap{\substack{\vec{n}\ls \in\,\Z^3 \ls :\\[1.5pt] \vec{n}\ls \neq\ls  \vec{0}}}} \:\frac{C}{(1+|\vec{n}| L)^{\ls 3\ls +\ls \delta_1}\nquad}\quad\leq \tfrac{N}{\varrho L^3\!}\,L^{-\delta_1}\sum_{\mathclap{\substack{\vec{n}\ls \in\,\Z^3 \ls :\\[1.5pt] \vec{n}\ls \neq\ls  \vec{0}}}}\:\frac{C}{\;|\vec{n}|^{\ls 3\ls +\ls \delta_1}\!\nls }\:=O(L^{-\delta_1}).
\end{align*}
}
\noindent To clarify the physical interpretation of the model, the thermodynamic limit encodes a separation of length scales.
Specifically, two distinct viewpoints can be adopted in such an approximation:
\begin{itemize}
    \item the macroscopic perspective is obtained by unitarily rescaling the Hamiltonian to $L^2_{\mathrm{s}}(\T[3N])$; in this picture, the system occupies a volume of order one, while the interaction range shrinks as $L$ grows; 
    \item the microscopic perspective retains the original Hilbert space $L^2_{\mathrm{s}}(\Lambda_L^N)$.
    In this description, the interaction range remains of order one, while the volume of the system diverges as $L\to\infty$.
\end{itemize}
In principle, the torus stands as a particularly convenient choice of geometry that does not represent a loss of generality, as one expects boundary effects to become negligible in the thermodynamic limit.
However, some of the assumptions made on the initial data \emph{do depend} on the entire box $\Lambda_L$; therefore, the present framework does not establish the independence of the limiting dynamics from the geometry of the finite-volume system.\newline
A more general formulation would impose requirements on the class of initial states in terms of a local topology, \ie~a weaker notion of convergence obtained by testing against a suitable class of observables localising on length scales much smaller than $L$, in the spirit of~\cite{FrPoSc25}.
In such a framework, convergence would naturally be established only in this local sense; nevertheless, the resulting infinite-particle system one obtains by taking $L\to\infty$ should be completely independent of the boundaries of the generating finite-volume model.
Such a local formulation, however, appears to be substantially more challenging than the global framework considered here and will not be pursued further.

\subsection{Previous Related Works}

Several rigorous results are available concerning the static properties of weakly interacting Bose gases.
Among these, the results most closely related to the present work are~\cite{GiSe09}, and~\cite{DeNa14}.
\begin{itemize}
    \item Giuliani and Seiringer~\cite{GiSe09} established the \emph{Lee--Huang--Yang formula}~\cite{LeHuYa57} for the ground state energy of a three-dimensional Bose gas with an exponentially decaying repulsive potential.
    Their result applies in a simultaneous weak-coupling and high-density regime, which includes the scaling considered here when the interaction range is fixed and the coupling constant is proportional to $\varrho^{-1}$.
    \item Derezi\'nski and Napi\'orkowski~\cite{DeNa14} consider a homogeneous Bose gas on a large three-dimensional torus with precisely the same density-dependent scaling of the interaction strength as in the present work.
    They rigorously justify the Bogoliubov approximation for the low-lying excitation spectrum.
    However, their results require the volume of the system to remain sufficiently small compared with the density.
    More precisely, in three dimensions, the conditions for the lower and upper bounds translate, respectively, into $L^5\lesssim\varrho$ and $\max\{L,L^4\}\lesssim\varrho$, when $N\sim\varrho L^3$ (\cfr~their Theorem 1.1).
    Neither condition is compatible with the iterated thermodynamic limit considered here, in which $L\to\infty$ precedes $\varrho\to\infty$.
\end{itemize}
Turning to the dynamics, Deckert, Fr\"ohlich, Pickl, and Pizzo~\cite{DeFrPiPi16}, and subsequently Petrat, Pickl, and Soffer~\cite{PePiSo20}, investigate the evolution of an initially localised Bose gas in the whole space $\R^3$.
More precisely, the initial many-body state exhibits BEC, and the corresponding order parameter is supported in a region $\Omega\subset\R^3$.
Although the initial configuration is localised in $\Omega$, the subsequent evolution takes place in the whole space.
The coupling constant of the many-body Hamiltonian is fixed to be the inverse of the \emph{initial sample density}\footnote{This choice is physically motivated when typical velocities are of order one, and therefore the gas is not expected to spread appreciably on sufficiently short time scales.
Consequently, the time-dependent sample density should remain comparable with its initial value.} $\rho=N/\lvert\Omega\rvert$, with $\lvert\Omega\rvert$ parametrising the class of initial data rather than the volume of a region confining the system throughout its evolution.\newline
In~\cite{DeFrPiPi16}, an effective nonlinear equation is derived for the evolution of a localised excitation; in particular, the convergence of the reduced one-particle density matrix of the evolving many-body state towards the rank-one projection onto the time-dependent order parameter solving the Hartree equation is established in~\cite[Theorem 1.4]{DeFrPiPi16} for every fixed $t>0$, provided that
\begin{itemize}
    \item the potential is nonnegative, smooth, and compactly supported;
    \item the initial volume satisfies $\lvert\Omega\rvert^3\ll\rho$.
\end{itemize} 
Petrat, Pickl, and Soffer~\cite[Theorem 2.5]{PePiSo20} subsequently extended this result to the same class of potentials under the less restrictive condition $\lvert\Omega\rvert\ll\rho$.
Neither result provides control in the limit $\lvert\Omega\rvert\to\infty$ at fixed density.\newline
Furthermore,~\cite[Theorem 2.2]{PePiSo20} establishes the validity of the Bogoliubov--de Gennes dynamics for the fluctuations around the condensate for every fixed $t>0$; this stronger approximation, however, still requires $\lvert\Omega\rvert^3\ll\rho$.\newline
Further related results with a similar construction are obtained in~\cite{LaPiSp26}, and in~\cite{FrPoSc23, FrPoSc25} (for fermions%, where the convergence occurs for $\rho\to\infty$ uniformly in $\lvert\Omega\rvert$
).

\medskip

\noindent The present model differs from those discussed above, both in its mathematical formulation and in its physical interpretation.
This distinction is particularly relevant when considering the long-time behaviour of the system.
In~\cite{DeFrPiPi16, PePiSo20}, the many-body evolution takes place in the whole space, and the corresponding effective description is obtained by considering a joint limit $\rho,\lvert\Omega\rvert\to\infty$ on the initial datum.
Although this procedure involves increasing both the particle number and the volume occupied by the initial configuration, it does not correspond to the thermodynamic limit of a family of finite-volume dynamical systems.
Indeed, the evolution already takes place in the infinite-volume setting, while $\lvert\Omega\rvert$ only parametrises the initial preparation of the gas.
Consequently, even when $\lvert\Omega\rvert$ diverges at fixed $\rho$, the resulting construction does not describe the thermodynamic limit of a gas evolving in finite volumes at fixed density.
By contrast, in the present work, the dynamics is first defined in $\Lambda_L$, and the thermodynamic limit is subsequently taken at fixed density and for each fixed time.
In this sense, the present approach is more directly concerned with a macroscopic characterisation of the evolution rather than with an effective microscopic description of a gas evolving in the whole space.\newline
A further long-time result for mean-field bosons evolving in $\R^3$ has been recently obtained by Nam, Rademacher, and Soffer~\cite{NaRaSo25}, who have shown the validity of the Bogoliubov--de Gennes dynamics uniformly in time.
Moreover, \cite[Corollary 1.3]{NaRaSo25} shows that, for all $t\geq t_0\gtrsim N^2$, the evolution of the fluctuations is approximately free starting from the Bogoliubov-evolved state at time $t_0$.
This result relies on the dispersive estimates established in~\cite[Theorem 1.1]{NaRaSo25}.\newline
A heuristic explanation of this behaviour can be given in terms of the speed of sound: in their regime, $c_s$ remains of order one only as long as the gas is effectively localised in a region of order one, and decreases as the Hartree profile disperses.
Therefore, the Bogoliubov dispersion relation approaches that of free particles.\newline
In the setting proposed in this work, the density and the interaction strength are designed to scale in such a way that the speed of sound remains of order one in the iterated limit throughout the evolution; consequently, the dilution mechanism described above is absent.\newline
The goal of this paper, however, is not to derive the Bogoliubov dynamics of the fluctuations, but to establish the validity of the Hartree description of the BEC in the iterated high-density thermodynamic limit, uniformly on every compact time interval (no restriction is imposed on the volume relative to the density).
A quantitative description of the dynamics of fluctuations outside the condensate would require a finer approximation and is beyond the scope of the present work.

\bigskip

The rest of the paper is organised as follows:
\begin{itemize}[itemsep=5pt]
    \item[] in Section~\ref{sec:MainResults}, the subjects of the analysis are introduced, and the main results are formulated;
    \item[] in Section~\ref{sec:UniformWellPosedness}, both the finite-volume Hartree evolution and its limiting macroscopic dynamics are investigated to provide locally uniform-in-time control of the effective dynamics;
    \item[] in Section~\ref{sec:growthFluctuationsControl}, the generator of the fluctuation dynamics is introduced, and its \emph{a priori} estimates and the method to control the growth of the fluctuation number are discussed;
    \item[] in Appendix~\ref{sec:qcBECproperties}, the main properties of the quantities defined in Section~\ref{sec:qcBEC} and their relations are recalled.
\end{itemize}

\subsection*{Notation Adopted}

For the reader's convenience, some of the notation used throughout the text is collected here.
\begin{itemize}
    \item Given the $n$-dimensional Euclidean space $(\R^n,\ls \cdot\ls )$, $\vec{x}$ denotes a vector in $\R^n$ and $\abs{\vec{x}}$ its magnitude.
    \item For any $p\in \nls [1,\infty]$ and Borel set $\Omega\subset\R^n$, $L^p(\Omega)$ is the Banach space of $p\ls $-integrable functions with respect to the Lebesgue measure.
    The shorthand $\norm{\ls \cdot\ls }[p]\nls \vcentcolon= \nls \norm{\ls \cdot\ls }[L^p(\Lambda_L)]$ is adopted.\newline
    If $\Omega$ is countable, $\ell_p(\Omega)$ is the Banach space of $p$-summable sequences.
    \item $W^{r,\ls p}(\Lambda_L)$ is the Bessel potential space of functions with $r\nls >\nls 0$ fractional derivatives (defined via Fourier transform) in $L^p(\Lambda_L)$.\newline
    Moreover, $H^r(\Lambda_L)\vcentcolon= W^{r,\ls 2}(\Lambda_L)$ denotes the Hilbert--Sobolev space of order $r$.
    \item If $\hilbert*$ is a complex Hilbert space, $\scalar{\cdot\ls }{\!\cdot}_{\hilbert*}\ls $ and  $\norm{\ls \cdot\ls }[\hilbert*]\!\vcentcolon= \!\sqrt{\scalar{\cdot\ls }{\!\cdot}_{\hilbert*}}$ denote its inner product and the induced norm, respectively.\newline
    The subscript is dropped when $\hilbert*=\mathcal{F}_{\mathrm{s}}\big(L^2(\Lambda_L)\big)$.
    \item Given two Hilbert spaces $\hilbert*_1$ and $\hilbert*_2$, $\linear{\hilbert*_1,\hilbert*_2}$ and $\bounded{\hilbert*_1,\hilbert*_2}$ denote, respectively, the set of linear operators and the Banach space of bounded operators from $\hilbert*_1$ to $\hilbert*_2$.\newline
    For short, $\linear{\hilbert*_1}\vcentcolon=\linear{\hilbert*_1,\hilbert*_1}$ and $\bounded{\hilbert*_1}\vcentcolon=\bounded{\hilbert*_1,\hilbert*_1}$.
    \item Given two Hilbert spaces $\hilbert*_1$ and $\hilbert*_2$, and an operator $A,\dom{A}\!\in\!\linear{\hilbert*_1,\hilbert*_2}$, the linear subspace $\dom{A}\nls \subseteq\nls \hilbert*_1$ stands for its domain, and $\fdom{A}\supseteq \dom{A}$ for its form domain.
    \item For a Hilbert space $\hilbert*$ and $p\nls \in\nls [1,\infty)$, $\schatten{p}(\hilbert*)$ denotes the Banach space of compact operators $K\!\nls \in\!\bounded{\hilbert*}$ with finite $p$-Schatten norm $\norm{K}[\schatten{p}[\hilbert*]]\!=\big(\tr{\abs{K}^p}\big)^{1/p}$.\newline%, and $\norm{K}[\schatten{\infty}[\hilbert*]]=\norm{K}[\linear{\hilbert*}]$.\newline
    In particular, $\norm{K}[\mathrm{HS}]\vcentcolon=\norm{K}[\schatten{2}[L^2(\Lambda_L)]]$ and $\norm{K}[\mathrm{Tr}]\vcentcolon=\norm{K}[\schatten{1}[L^2(\Lambda_L)]]$ stand for the Hilbert--Schmidt norm and the trace norm, respectively.
    \item Given a complex Hilbert space $\hilbert*$ and the self-adjoint operator $A,\dom{A}\in\linear{\hilbert*}$, $\mathbb{E}_\psi[A\ls ]\!\vcentcolon=\!\scalar{\psi}{A\psi}[\hilbert*]$ denotes the expectation value of the observable associated with $A,\dom{A}$ in a quantum state $\psi\!\in\nls \dom{A}$, and $\var_\psi[A\ls ]\! \vcentcolon= \nls \norm{A\psi}[\hilbert*]^2\!-\nls (\mathbb{E}_\psi[A\ls ])^2$ is its variance.
\end{itemize}

%---------------------------------------------
%  ######  ########  ######          #######  
% ##    ## ##       ##    ##        ##     ## 
% ##       ##       ##                     ## 
%  ######  ######   ##               #######  
%       ## ##       ##              ##        
% ##    ## ##       ##    ## ###    ##        
%  ######  ########  ######  ###    ######### 
%---------------------------------------------

\section{Setting and Obtained Results}\label{sec:MainResults}

In this section, the precise framework of the problem and the obtained results are formulated.

\paragraph{Grand Canonical Picture}
It is helpful to treat the collection of $N$-body Hamiltonians on $L^2_{\mathrm{s}}(\Lambda_L^N)$ as a single operator acting on one Hilbert space, as $N$ and $L$ both grow to infinity in the thermodynamic limit.
Such a setting can be constructed by embedding the system in the \emph{symmetric Fock space} $$\mathcal{F}_{\mathrm{s}}\big(L^2(\Lambda_L)\nls\big)\nls=\C\ls\oplus\:\bigoplus_{\mathclap{n\ls\in\ls\N}} L^2_{\mathrm{s}}(\Lambda_L^n).$$
The elements of this separable Hilbert space do not have to be eigenvectors of the number operator $\mathcal{N},\dom{\mathcal{N}}\nls\in\nls\linear*{\mathcal{F}_{\mathrm{s}}\big(L^2(\Lambda_L)\big)}$, whose sector-wise action is $(\mathcal{N}\psi)^{(n)}\!=\nls n\ls\psi^{(n)}$.
%For further details on symmetric Fock space, see \eg~\cite[Section 2.1]{FeKo25}.\newline
The so-called \emph{second quantisation} of the Hamiltonian $H^N_{\nls \varrho,\ls L}$ is $\mathcal{H}_{\varrho,\ls L},\dom{\mathcal{H}_{\varrho,\ls L}}\nls\in\nls \linear*{\mathcal{F}_{\mathrm{s}}\big(L^2(\Lambda_L)\big)}$, which is characterised by
\begin{subequations}\label{eqs:HamiltonianFock}
\begin{equation}\label{def:HamiltonianFock}
    \begin{split}
        (\mathcal{H}_{\varrho,\ls L}\ls \psi)^{(0)}=0,&\qquad (\mathcal{H}_{\varrho,\ls L}\ls \psi)^{(1)}=-\Delta\psi^{(1)},\\(\mathcal{H}_{\varrho,\ls L}\ls \psi)^{(n)}&=H^{\ts n}_{\nls \varrho,\ls L}\ls \psi^{(n)},\qquad n\geq 2,
    \end{split}
\end{equation}
\begin{equation*}
        \dom{\mathcal{H}_{\varrho,\ls L}}=
        \Big\{\psi\nls \in\nls \mathcal{F}_{\mathrm{s}}\big(L^2(\Lambda_L)\big)\,\Big\vert\; \psi^{(n)}\!\in\nls H^2(\Lambda^n_L),\,\sum_{\mathclap{n\ls\in\ls\No}}\:\norm{H^{\ts n}_{\nls\varrho,\ls L}\psi^{(n)}}^2_{L^2_{\mathrm{s}}(\Lambda_L^n)}<\infty\Big\}.
\end{equation*}
By introducing the operator-valued distribution associated with the annihilation operator
\begin{equation*}
    \begin{split}
        \integrate[\Lambda_L]{\conj*{f(\vec{x})}\,(a_{\vec{x}}\ts\psi)^{(n)}(\vec{x}_1,\ldots, \vec{x}_n); d\vec{x}}&=\sqrt{n\nts +\nls 1\ls}\nls\integrate[\Lambda_L]{\conj*{f(\vec{x})}\,\psi^{(n+1)}(\vec{x},\vec{x}_1,\ldots,\vec{x}_n); d\vec{x}}\\
        &=(a(f)\ls \psi)^{(n)}(\vec{x}_1,\ldots,\vec{x}_n),\qquad \forall f\in L^2(\Lambda_L),\,\psi\in\fdom{\mathcal{N}},
    \end{split}
\end{equation*}
the Hermitian quadratic form of the Hamiltonian can be rewritten
\begin{align}\label{eq:formHamiltonianFock}
    \mathcal{H}_{\varrho,\ls L}[\psi]&=\integrate[\Lambda_L]{\norm{\nabla_{\!\vec{x}\ls} a_{\vec{x}}\ts\psi}^2; d\vec{x}}+\frac{1}{2\varrho}\integrate[\Lambda^2_L]{V_L(\vec{x}\nls -\nls \vec{y})\,\norm{a_{\vec{y}}a_{\vec{x}}\ts\psi}^2; d\vec{x}d\vec{y}}\\
    &=\vcentcolon \mathcal{K}_L[\psi]+\tfrac{1}{\varrho}\ls \mathcal{V}_{\nls L}[\psi],\qquad \psi\in\fdom{\mathcal{H}_{\varrho,\ls L}}.\nonumber
\end{align}
\end{subequations}
This representation is valid, as one has $\fdom{\mathcal{H}_{\varrho,\ls L}}\subset \fdom{\mathcal{N}}$.
The argument of such inclusion follows.\newline
Since $V_L\geq 0$ is nonzero, the two-particle Hamiltonian $h_{\varrho,\ls L}\vcentcolon=H^{\ts 2}_{\nls\varrho, L}, H^2(\Lambda_L^2)\cap L^2_{\mathrm{s}}(\Lambda_L^2)$ has a strictly positive infimum of the spectrum for each fixed $\varrho, L>0$
\begin{equation}\label{eq:2particleInfimum}
    e_{\varrho,\ls L}\vcentcolon=\nhs\inf_{\substack{f\ls\in\ts H^1\nls(\Lambda_L^2)\: :\\ \norm{f}[L^{\nls 2}_{\mathrm{s}}(\Lambda_L^2)]=1}}\! \norm{h^{1/2}_{\nls\varrho,\ls L}\ls f}[L^2_{\mathrm{s}}(\Lambda_L^2)]^2\gneq 0.
\end{equation}
Therefore, the identity
$$(n\nls -\nls 1)\sum_{i\ls =1}^n\, (-\Delta_{\vec{x}_i})=\sum_{\mathclap{1\leq\ts i\ls <\ls j \ts\leq n}}\,(-\Delta_{\vec{x}_i}\!-\Delta_{\vec{x}_j})$$
implies for all $n\geq 2$
\begin{align*}
    H^{\ts n}_{\nls\varrho,\ls L}&=\sum_{\mathclap{1\leq\ts i\ls <\ls j \ts\leq n}}\,\frac{-\Delta_{\vec{x}_i}\!-\Delta_{\vec{x}_j}}{n\nts-\nls 1}+\frac{1}{\varrho}\, V_L(\vec{x}_i\nls -\nts\vec{x}_j)\geq \frac{1}{n\nts-\nls 1}\quad\sum_{\mathclap{1\leq\ts i\ls <\ls j \ts\leq n}}\,(-\Delta_{\vec{x}_i}\!-\Delta_{\vec{x}_j}) +\frac{1}{\varrho}\, V_L(\vec{x}_i\nls -\nts\vec{x}_j).
\end{align*}
In other words, $\bigg(\begin{matrix} \ls n\ls \\ \ls2\ls\end{matrix}\bigg)$ copies of the two-particle subsystem associated with $h_{\varrho,\ls L}$ appear in the previous lower bound.
Therefore, as a consequence of~\eqref{eq:2particleInfimum}, the following operator inequalities hold
$$H^{\ts n}_{\nls\varrho,\ls L}\geq \tfrac{n}{2}\, e_{\varrho,\ls L}\ls \Id_{L^{\nls 2}_{\mathrm{s}}(\Lambda_L^n)},\quad\forall n\geq 2\qquad\implies\qquad \mathcal{H}_{\varrho,\ls L}\nts+\ts\tfrac{e_{\varrho,\ls L}}{2}\,\Id\geq \tfrac{e_{\varrho,\ls L}}{2}\,\mathcal{N}.$$
This justifies the inclusions
$$\dom{\mathcal{H}_{\varrho,\ls L}}\subset\dom{\mathcal{N}},\qquad \fdom{\mathcal{H}_{\varrho,\ls L}}\subset\fdom{\mathcal{N}}.$$
Moreover, one has $\fdom{\mathcal{V}_{\nls L}}\nls \supseteq\nls \dom{\mathcal{N}}$, while $\fdom{\mathcal{K}_L}\nls =\nls \big\{\psi\nls \in\nls\mathcal{F}_{\mathrm{s}}\big(L^2(\Lambda_L)\nls \big)\,\big\vert\;\psi^{(n)}\!\in\nls  H^1\nls(\Lambda_L^n),\,\nabla\psi\nls \in\nls \mathcal{F}_{\mathrm{s}}\big(L^2(\Lambda_L)\big)\nls\big\}$.
Their intersection is the form domain of the Hamiltonian
$$\fdom{\mathcal{H}_{\varrho,\ls L}}\nls =\nls  \big\{\psi\nls \in\nls \fdom{\mathcal{V}_L}\,\big\vert\;\psi^{(n)}\!\in\nls H^1(\Lambda^n_L),\,\nabla\psi\nls \in\nls \mathcal{F}_{\mathrm{s}}\big(L^2(\Lambda_L)\big)\big\}.$$
By construction, $\mathcal{H}_{\varrho,\ls L}$ coincides with $H^N_{\nls \varrho,\ls L}$ when applied to any $N$-particle vector $\big(\psi^{(n)}\delta_{n,N}\big)_{n\ls \in\,\No}\nls$ of $\dom{\mathcal{H}_{\varrho,\ls L}}$.
Observe that this definition does not couple different $n$-particle sectors; therefore, the number operator $\mathcal{N}$ commutes with $\mathcal{H}_{\varrho,\ls L}$ -- \ie~$e^{-i\ls\mathcal{H}_{\varrho, L} \ls t}\ts\mathcal{N}\nls\subseteq\nts \mathcal{N}e^{-i\ls\mathcal{H}_{\varrho, L} \ls t}$ for all $t\nls \in\nls \R$ -- and $\dom{\mathcal{N}}$ is left invariant under the unitary evolution $e^{-i\ls\mathcal{H}_{\varrho, L} \ls t}$, owing to Noether's theorem.

\bigskip

Hereafter, the dynamics generated by the Hamiltonian $\mathcal{H}_{\varrho,\ls L}$ is investigated in the high-density thermodynamic limit.
In particular, since the number of particles is not fixed in this picture, the thermodynamic limit shall be encoded by considering a proper class of initial states where the expectation of the number operator behaves asymptotically as $\varrho L^3$.
The conservation of the number operator $\mathcal{N}$ ensures that the way the thermodynamic limit is performed remains consistent over time in the grand canonical picture: the system density is constant by construction, as both the expected number of particles in the evolving (quasi-coherent) state and the volume of the box do not vary in time.\newline
In particular, the focus is on the time evolution of quantum states exhibiting (quasi-complete) Bose--Einstein condensation.
%Accordingly, the Hamiltonian~\eqref{def:HamiltonianFock} must be considered as the energy operator acting \emph{after} the system has been prepared such that a (quasi-complete) BEC emerges as a bound state at the initial time $t\nls =\nls 0$.

\subsection{Quasi-Complete Bose--Einstein Condensates}\label{sec:qcBEC}
For an ideal Bose gas, the critical temperature $T_c$ is proportional to $\varrho^{\frac{2}{3}}$; consequently, Bose--Einstein condensation can occur at any temperature, provided the density $\varrho$ is sufficiently large.
In this situation, the condensate becomes progressively more complete as the density increases, \ie~the fraction of particles outside the condensate becomes negligible when $\varrho\to\infty$.
In the interacting case, the same picture is expected to hold true when $\varrho \ls a_{\mathrm{s}}^3\ll 1$ (which is the case of interest here), as the relative variation of the critical temperature is believed to be of order $\varrho^{\frac{1}{3}} a_{\mathrm{s}}$ in this family of regimes.\newline
In the literature, attention is typically restricted to states exhibiting Bose--Einstein condensation when they are endowed with a coherent structure.
Below, Definitions~\ref{def:Q-Omega} and~\ref{def:Q-CCS} are introduced in order to adapt this standard construction to the present setting, where both the thermodynamic limit and a subsequent high-density limit are considered.
Specifically, these notions are designed to describe states equipped with a proper \emph{quasi-coherent} structure meant to exhibit a \emph{quasi-complete} BEC (see Definition~\ref{def:QCBEC}), which in turn is meant to mimic the heuristic physical picture mentioned above.

\medskip

\noindent First, a generalisation of the vacuum state is presented.
\begin{defn}[Quasi-Vacuum States]\label{def:Q-Omega}
    Given a nonzero one-particle wave function $f_{\varrho,\ls L}\!\in\nls L^2(\Lambda_L)$, a vector $\Omega_{\varrho,\ls L}\!\in\dom{\mathcal{N}}$ is a \emph{quasi-vacuum} state with respect to $f_{\varrho,\ls L}$ if
    \begin{enumerate}[label=\roman*), font=\itshape, itemsep=2.5pt]
        \item $\norm{\Omega_{\varrho,\ls L}}=1$, for all $\varrho,L\nls >\nls 0$;
        \item $\lim\limits_{\varrho\to\infty}\limsup\limits_{\vphantom{{}_{q}}L\to\infty} \frac{\norm{\mathcal{N}^{\ls\infrac{1}{2}}\Omega_{\varrho, L}}}{\vphantom{|^{[]}}\norm{f_{\varrho, L}}[2]}=0$;
        \item $\displaystyle\lim_{\varrho\to\infty}\limsup_{L\to\infty}\ls  \abs*{\frac{\var_{\ls \Omega_{\varrho,\ls L}}\!\big[\ls \mathcal{N}\nls +\adj{a}(f_{\varrho,\ls L})+a(f_{\varrho,\ls L})\big]}{\vphantom{|^1}\norm{f_{\varrho,\ls L}}[2]^2}-1\ls }=0$.
    \end{enumerate}
\end{defn}
\begin{remark}
%    Since $\mathcal{N}$ and $\adj{a}(f_{\varrho,\ls L})+a(f_{\varrho,\ls L})$ do not commute, the variance of the sum is strictly positive (they have no eigenvectors in common).
    For the exact vacuum state $\Omega=(1,0,0,\ldots)\in\mathcal{F}_{\mathrm{s}}\big(L^2(\Lambda_L)\nls\big)$, one has $${\textstyle\var_{\ls \Omega}}\big[\ls \mathcal{N}\nls +\adj{a}(g)+a(g)\big]\nls =\norm{g}[2]^2,\qquad\forall g\in L^2(\Lambda_L).$$
\end{remark}
Before proceeding, let $\mathcal{W}: L^2(\Lambda_L)\longrightarrow\bounded*{\mathcal{F}_{\mathrm{s}}\big(L^2(\Lambda_L)\big)}$ be the \emph{Weyl map}
\begin{equation}\label{def:Weyl}
    \mathcal{W}:\, f \:\longmapsto\; \mathcal{W}(f)\vcentcolon=e^{\adj{a}(f)\ls -\ls a(f)}=e^{-i\ls (\adj{a}(if)\ls +\ls a(if))},
\end{equation}
where $\mathcal{W}(f)$ is unitary since $\adj{a}(if)\ls +\ls a(if),\fdom{\mathcal{N}}\in\linear*{\mathcal{F}_{\mathrm{s}}\big(L^2(\Lambda_L)\big)}$ is self-adjoint -- and therefore $\fdom{\mathcal{N}}$ is left invariant by the action of $\mathcal{W}(f)$ (for further details on the Weyl operator, see~\eg~\cite[Lemma~2.2]{RoSc09}).\newline
Then, let $\xi_{\varrho,\ls L}\!\in\nls \dom{\mathcal{N}}$ be a quasi-vacuum state with respect to the order parameter $\Psi_{\!\varrho,\ls L}\!\in\nls H^1(\Lambda_L)$, and consider the initial state\footnote{Identity~\eqref{eq:WeylNConjugation} shows that also the set $\dom{\mathcal{N}}$ is invariant under the action of the Weyl operator.} $\varphi^{\ls 0}_{\varrho,\ls L}\!\vcentcolon=\nls \mathcal{W}(\Psi_{\!\varrho,\ls L})\ls \xi_{\varrho,\ls L}\!\in\nls \dom{\mathcal{N}}$.
Its many-body Schr\"odinger evolution is
\begin{equation}\label{def:evolutionQ-CCS}
    \varphi^{\ls t}_{\varrho,\ls L}=e^{-i\ls\mathcal{H}_{\varrho, L}\ls t}\,\mathcal{W}(\Psi_{\!\varrho,\ls L})\ls \xi_{\varrho,\ls L},\qquad t\geq 0.
\end{equation}
If $\xi_{\varrho,\ls L}$ were exactly the vacuum $\Omega$, then the vector $\mathcal{W}(\Psi_{\!\varrho,\ls L})\ls \Omega$ would be a superposition of factorised states $\Psi^{\ls \otimes \ls n}_{\!\varrho,\ls L}$, each occurring with probability $e^{-\norm{\Psi_{\!\varrho, L}}[2]^2}\mspace{0.75mu}\frac{\norm{\Psi_{\!\varrho, L}}[2]^{2n}\!\nls }{n!}$, so that the number of particles is a random variable following a \emph{Poisson distribution} with both mean and variance equal to $\norm{\Psi_{\!\varrho,\ls L}}[2]^2\ls$.
Such properties stem from the fact that the \emph{canonical coherent state} $\mathcal{W}(\Psi_{\!\varrho,\ls L})\ls \Omega$ is an eigenvector of the annihilation operator $a(g)$ for any $g\nls \in\!L^2(\Lambda_L)$, with eigenvalue $\scalar{g}{\Psi_{\!\varrho,\ls L}}[2]$.\newline
These properties motivate the following definition.
\begin{defn}[Quasi-Coherent States]\label{def:Q-CCS}
    A vector $\phi_{\varrho,\ls L}\!\in\nls \dom{\mathcal{N}}$ is a \emph{quasi-coherent state} if
    \begin{enumerate}[label=\roman*), font=\itshape, itemsep=2.5pt]
        \item $\vphantom{\lim\limits_{|}}\norm{\phi_{\varrho,\ls L}}=1$, for all $\varrho,L\nls >\nls 0$;
        \item $\lim\limits_{\varrho\to\infty}\limsup\limits_{\vphantom{|_q}L\to\infty} \ls \abs*{\frac{1}{\varrho L^3}\ls \mathbb{E}_{\phi_{\varrho,\ls L}}[\ls \mathcal{N}\ls ]-1}=0$;
        \item $\lim\limits_{\varrho\to\infty}\limsup\limits_{L\to\infty}\ls \abs*{\frac{1}{\varrho L^3}\nls \var_{\phi_{\varrho,\ls L}}[\ls \mathcal{N}\ls ]-1}=0$.
    \end{enumerate}
    Additionally, $\phi_{\varrho,\ls L}\!\in\nls\dom{\mathcal{N}}\smallsetminus \ker{\mathcal{N}}$ is a \emph{quasi-canonical coherent state} if for any $g_{\varrho,\ls L}\nls \in\nls L^2(\Lambda_L)$ with $\norm{g_{\varrho,\ls L}}[2]=1$, there also exists\footnote{Any quasi-eigenvalue must satisfy $\limsup\limits_{\varrho\to\infty}\limsup\limits_{L\to\infty}\,\frac{\abs{z_{\varrho, L}}}{\vphantom{\big|}\norm*{\mathcal{N}^{1/2}\phi_{\nts\varrho, L}}}\leq 1$.} $z_{\varrho,\ls L}\!\in\C\,$ s.t.
    $$\lim_{\varrho\to\infty}\limsup_{L\to\infty}\ls \frac{\norm*{\big(a(g_{\varrho,\ls L})-z_{\varrho,\ls L}\big)\ls \phi_{\varrho,\ls L}}}{\norm{\mathcal{N}^{\frac{1}{2}}\phi_{\varrho,\ls L}}}=0.$$
    In this case, $\phi_{\varrho,\ls L}$ is a \emph{quasi-eigenstate} of $a(g_{\varrho,\ls L})$ with \emph{quasi-eigenvalue} $z_{\varrho,\ls L}\ls $.
\end{defn}
\begin{remark}
    Since $\mathcal{N}$ commutes with $\mathcal{H}_{\varrho,\ls L}$, $\varphi^{\ls t}_{\varrho,\ls L}$ introduced in~\eqref{def:evolutionQ-CCS} is a quasi-coherent state for all $t\nls \geq\nls 0$ by Proposition~\ref{th:WeylCoherent}, and it is also quasi-canonical coherent at $t=0$.
\end{remark}
Let $\gamma^{(1)}_\psi\!\in\nls  \schatten{1}\big(L^2(\Lambda_L)\nts\big)$ denote the normalised one-particle reduced density matrix for $\psi\nls \in\nls \fdom{\mathcal{N}}\nls\smallsetminus\nls\ker{\mathcal{N}}$.
Its integral kernel is given by
\begin{equation}\label{def:gamma1Kernel}
    \gamma^{(1)}_\psi(\vec{x},\vec{y})=\frac{\scalar{\ls a_{\vec{y}}\ls \psi}{a_{\vec{x}}\ls \psi}}{\norm{\mathcal{N}^{\frac{1}{2}}\psi}^2}.
\end{equation}
When $1$ is an eigenvalue of $\gamma^{(1)}_\psi$, the corresponding eigenfunction represents the normalised order parameter of the complete condensate.
The following generalisation of a complete BEC is taken into account.
\begin{defn}[Quasi-Complete BEC]\label{def:QCBEC}
    A state $\psi_{\varrho,\ls L}\nls \in\nls \fdom{\mathcal{N}}\nls\smallsetminus\nls \ker{\mathcal{N}}$ s.t. $\norm{\psi_{\varrho,\ls L}}=1$, exhibits \emph{quasi-complete condensation} if there exists $\Phi_{\nls\varrho,\ls L}\!\in\! H^1(\Lambda_L)$ for which the following properties hold:
    \begin{subequations}
    \begin{gather}
        \lim_{\varrho\to\infty}\limsup_{L\to\infty}\abs*{1-\tfrac{\norm{\Phi_{\nls\varrho, L}}[2]^2}{\varrho L^3}}=0;\label{eq:becNormalization}\\
        \intertext{$\exists \Phi\nls \in\! H^1(\T[3])$ with $\norm{\Phi}[L^2(\T[3])]\nls =1$  s.t. }
        \lim_{\varrho\to\infty}\limsup_{L\to\infty}\,\norm*{\tfrac{\Phi_{\nls\varrho, L}}{\norm{\Phi_{\nls\varrho, L}}[2]\!\nls}-\tfrac{1}{L^{3/2}}\ls \Phi\nls \big(\mspace{-0.75mu}\tfrac{\vec{\cdot}}{L}\mspace{-0.75mu}\big)\nls }[H^1(\Lambda_L)]\! =0;\label{eq:macroscopicCounterpart}\\
        \lim_{\varrho\to\infty}\limsup_{L\to\infty}\ls \abs*{\frac{\norm{\Phi_{\nls\varrho,\ls L}}[2]^2}{\varrho L^3}-\frac{\norm*{a\Big( \tfrac{\Phi_{\nls\varrho, L}}{\norm{\Phi_{\nls\varrho, L}}[2] \!\nls}\Big)\ls \psi_{\varrho,\ls L}}^2\!\nls }{\norm{\mathcal{N}^{\frac{1}{2}}\psi_{\varrho,\ls L}}^2}\:}\nls =0.\label{eq:BECoccurs}
    \end{gather}
    \end{subequations}
    If so, $\Phi_{\nls\varrho,\ls L}$ is a \emph{quasi-complete Bose--Einstein condensate} for $\psi_{\varrho,\ls L}\ls $.
\end{defn}
\begin{remark}
    Condition~\eqref{eq:becNormalization} encodes the asymptotic completeness of the BEC and is equivalent to
    $$\lim_{\varrho\to\infty}\limsup\limits_{L\to\infty}\tfrac{\norm{\Phi_{\nls\varrho, L}}[2]^2\!}{\varrho L^3}=1,\qquad\lim_{\varrho\to\infty}\liminf\limits_{L\to\infty} \tfrac{\norm{\Phi_{\nls\varrho, L}}[2]^2\!}{\varrho L^3}=1.$$
    Then,~\eqref{eq:macroscopicCounterpart} requires that the BEC can be described from the macroscopic perspective with a well-defined mass and energy in the iterated high-density thermodynamic limit.
    In other words, the double sequence of functions
    $\widetilde{\Phi}_{\nls\varrho,\ls L} : \vec{y}\longmapsto\frac{L^{\frac{3}{2}}}{\norm{\Phi_{\nls\varrho, L}}[2]\!\nls}\ls\Phi_{\nls\varrho,\ls L}(L\ls\vec{y})\in H^1(\T^3)$ converges in the iterated limit to the function $\Phi$ in the following sense:
    $$\lim_{\varrho\to\infty}\limsup_{L\to\infty}\Big[\norm{\widetilde{\Phi}_{\nls\varrho,\ls L}\nls-\ls\Phi\ls }[L^2(\T[3])]^2\!+\tfrac{1}{L^2}\nls\norm{\nabla\widetilde{\Phi}_{\nls\varrho, L}\nls-\ls\nabla\Phi\ls }[L^2(\T[3])]^2\nls\Big]\nls =0.$$
    Observe that this differs from the convergence in $H^1(\T^3)$ by a scaling factor in the derivative.\newline
    Additionally, due to~\eqref{eq:becNormalization},~\eqref{eq:BECoccurs} holds if and only if
    $$\lim_{\varrho\to\infty}\limsup_{L\to\infty}\ls \left[1-\frac{\norm*{a\Big( \tfrac{\Phi_{\nls\varrho, L}}{\norm{\Phi_{\nls\varrho, L}}[2] \!\nls}\Big)\ls \psi_{\varrho,\ls L}}^2\!\nls }{\norm{\mathcal{N}^{\frac{1}{2}}\psi_{\varrho,\ls L}}^2}\:\right]\!\nls =0.$$
    This entails the existence of a constant $c_\varrho\!\in\nls [\ls 0,1]$ such that $\lim\limits_{\varrho\to\infty} \!c_\varrho=0$, and
    \begin{equation}
        \liminf_{L\to\infty}\frac{\norm*{a\Big( \tfrac{\Phi_{\nls\varrho, L}}{\norm{\Phi_{\nls\varrho, L}}[2] \!\nls}\Big)\ls \psi_{\varrho,\ls L}}^2\!\nls }{\norm{\mathcal{N}^{\frac{1}{2}}\psi_{\varrho,\ls L}}^2}=\:\liminf_{L\to\infty}\frac{1}{\norm{\Phi_{\nls\varrho,\ls L}}[2]^2\!}\: \scalar{\Phi_{\nls\varrho,\ls L}}{\gamma^{(1)}_{\psi_{\varrho, L}}\!\Phi_{\nls\varrho,\ls L}}[2]= 1-c_\varrho.
    \end{equation}
    This means that a quasi-complete Bose--Einstein condensate is also a standard (incomplete) Bose--Einstein condensate when $\varrho$ is large enough (so that $c_\varrho \nls \lneq\nls  1$), and complete condensation is approached when $\varrho\to\infty$.
    However, the identification between the mass $\norm{\Phi_{\nls\varrho, \ls L}}[2]^2$ of the effective order parameter and the condensate occupation extracted from the one-particle reduced density matrix is posed at the leading order in the high-density thermodynamic limit.
    This ensures that both quantities encode the same macroscopic fraction of particles, up to errors much smaller than $\varrho L^3$.
    This is precisely the scale relevant for the condensate, but it is too coarse to resolve the dynamics of quantities whose natural size is subleading with respect to $\varrho L^3$, such as fluctuations.
    As a consequence, the evolution of the condensate fraction cannot be reliably inferred at this level of precision\footnote{The mass $\norm{\Psi^{\ls t}_{\!\varrho,\ls L}}[2]^2$ is preserved by the Hartree evolution, but the number of particles occupying the BEC is not expected to be conserved.}.
\end{remark}
The initial state taken into account is $\varphi^{\ls 0}_{\varrho,\ls L}\!=\mathcal{W}(\Psi_{\!\varrho,\ls L})\ls \xi_{\varrho,\ls L}$; therefore, a specific class of quasi-canonical coherent states is selected among all possible vectors exhibiting quasi-complete condensation.
As pointed out in Remark~\ref{rmk:qcCoherentExhibitsqcBEC}, quasi-canonical coherent states always exhibit quasi-complete condensation, provided that the order parameter has a macroscopic counterpart (namely, it satisfies~\eqref{eq:macroscopicCounterpart}).

\medskip

\noindent The initial quasi-canonical coherent state is also required to have energy close to the Hartree energy of the order parameter associated with the quasi-complete BEC.
\begin{defn}[Energy Quasi-Self-Consistency]\label{def:Q-sC}
    Let $\psi_{\varrho,\ls L}\!\in\nls \fdom{\mathcal{H}_{\varrho,\ls L}}$ s.t. $\norm{\psi_{\varrho,\ls L}}=1$, which exhibits the quasi-complete Bose--Einstein condensate $\Phi_{\nls\varrho,\ls L}\!\nls\in\nls\nts H^1(\Lambda_L)$.
    The state $\psi_{\varrho,\ls L}$ is said \emph{energetically quasi-self-consistent} if
    \begin{equation*}
        \lim_{\varrho\to\infty}\limsup_{L\to\infty}\frac{1}{\varrho L^3}\ls \Big\lvert\mathcal{H}_{\varrho,\ls L}[\ls \psi_{\varrho,\ls L}]\nls -\mathscr{E}_{\varrho,\ls L}[\Phi_{\nls\varrho,\ls L}]\Big\rvert=0,    
    \end{equation*}
    where the \emph{Hartree energy functional} has been introduced:
    \begin{equation}\label{def:HartreeFunctional}
        \mathscr{E}_{\varrho,\ls L}[\ls \phi\ls ]\vcentcolon=\integrate[\Lambda_L]{\abs{\nabla_{\!\vec{x}\,}\phi(\vec{x})}^2+\tfrac{1}{2\varrho}\big(V_L\!\ast\nls \abs{\ls \phi\ls }^2\big)\nls (\vec{x})\,\abs{\phi(\vec{x})}^2; d\vec{x}},\qquad \phi\in\nls  H^1(\Lambda_L).
    \end{equation}       
\end{defn}
It is noteworthy that
\begin{equation}
    \mathcal{H}_{\varrho,\ls L}\big[\mathcal{W}(\phi)\ls \Omega\big] = \mathscr{E}_{\varrho,\ls L}[\ls \phi\ls ],\qquad\forall \phi\in H^1(\Lambda_L).
\end{equation}
This suggests that the energy quasi-self-consistency condition imposed on $\varphi_{\varrho,\ls L}\nls =\mathcal{W}(\Psi_{\!\varrho,\ls L})\ls\xi_{\varrho,\ls L}$ provides further indication, in energetic terms, of how close $\xi_{\varrho,\ls L}$ is to the vacuum.
\begin{remark}\label{rmk:HartreeEnergyMustBeConserved}
    Owing to energy conservation $\mathcal{H}_{\varrho,\ls L}[\varphi^{\ls t}_{\varrho,\ls L}]=\mathcal{H}_{\varrho,\ls L}[\varphi^{\ls 0}_{\varrho,\ls L}]$, the quasi-self-consistency of $\varphi^{\ls 0}_{\varrho,\ls L}$ implies that of $\varphi^{\ls t}_{\varrho,\ls L}$.
\end{remark}
As pointed out by Remark~\ref{rmk:qcCoherentExhibitsqcBEC}, the application of $\mathcal{W}(\Phi_{\nls\varrho,\ls L})$ on a quasi-vacuum state $\Omega_{\varrho,\ls L}\!\in\nls\dom{\mathcal{N}}$ returns a quasi-canonical coherent state, which in turn exhibits the quasi-complete BEC $\Phi_{\nls\varrho,\ls L}$ (provided that $\Phi_{\nls\varrho,\ls L}$ has a corresponding macroscopic counterpart).
Therefore, rewrite the time-dependent state under consideration in the following way:
$$\varphi^{\ls t}_{\varrho,\ls L}\!=\mathcal{W}(\Psi^{\ls t}_{\!\varrho,\ls L})\,\mathcal{U}_{\varrho,\ls L}(t)\ls \xi_{\varrho,\ls L};$$
here, the so-called \emph{fluctuation dynamics} $\mathcal{U}_{\varrho,\ls L}(t)$ has been introduced:
\begin{equation}\label{def:fluctuationDynamics1}
    \mathcal{U}_{\varrho,\ls L}(t)\vcentcolon=\adj{\mathcal{W}\ls }\nls (\Psi^{\ls t}_{\!\varrho,\ls L})\ls e^{-i\ls\mathcal{H}_{\varrho, L}\ls  t}\ls \mathcal{W}(\Psi_{\!\varrho,\ls L}).
\end{equation}
The goal is to prove that $\xi^{\ls t}_{\varrho,\ls L}\!=\mathcal{U}_{\varrho,\ls L}(t)\ls \xi_{\varrho,\ls L}\!\in\nls\fdom{\mathcal{H}_{\nls\varrho,\ls L}}\cap\dom{\mathcal{N}}$ remains a quasi-vacuum state with respect to $\Psi^{\ls t}_{\!\varrho,\ls L}\ls $ for all $t>0$, since $\varphi^{\ls t}_{\varrho,\ls L}$ would be a quasi-canonical coherent state in this case, and it would therefore exhibit the time-dependent quasi-complete BEC $\Psi^{\ls t}_{\!\varrho,\ls L}\ls $ (the existence of a corresponding macroscopic counterpart at positive times needs to be investigated separately).%, which represents the time evolution of the order parameter $\Psi_{\!\varrho,\ls L}\ls $.

\medskip

\noindent The definition of a quasi-vacuum state is composed of three requirements: item \textit{i)} is trivially extended at $t>0$ due to the unitarity of $\mathcal{U}_{\varrho,\ls L}(t)$; item \textit{iii)} is also straightforward to propagate in the time evolution.
Indeed, the quantity $\var_{\,\mathcal{U}_{\varrho, L}(t)\ls \xi_{\varrho, L}}[\ls \mathcal{N}\nls +\adj{a}(\Psi^{\ls t}_{\!\varrho,\ls L})+a(\Psi^{\ls t}_{\!\varrho,\ls L})]$ is time-independent.\newline
To show this fact, recall that for all $f\nls \in\nls  L^2\big(\Lambda_L\nls \big)$
\begin{subequations}\label{eqs:WeylConjugation}
    \begin{gather}\label{eq:WeylaConjugation}
        \adj{\mathcal{W}\ls }\nls (f)\,a(g)\ls \mathcal{W}(f)\psi=a(g)\psi+\scalar{g}{f}[2]\ls \psi,\qquad\forall g\in L^2(\Lambda_L),\,\psi\in\fdom{\mathcal{N}},\\
        \adj{\mathcal{W}\ls }\nls (f)\ls \mathcal{N}\ls \mathcal{W}(f)\psi=\mathcal{N}\psi+\adj{a}(f)\ls\psi+a(f)\ls\psi+\norm{f}[2]^2\,\psi,\qquad\psi\in\dom{\mathcal{N}}.\label{eq:WeylNConjugation}
    \end{gather}
\end{subequations}
Therefore,
$${\textstyle \var_{\,\mathcal{U}_{\varrho, L}(t)\ls \xi_{\varrho, L}}}[\ls \mathcal{N}\nls +\adj{a}(\Psi^{\ls t}_{\!\varrho,\ls L})+a(\Psi^{\ls t}_{\!\varrho,\ls L})]={\textstyle \var_{\varphi^{\ls t}_{\varrho,\ls L}}}\big[\ls \mathcal{N}\nls -\norm{\Psi_{\!\varrho,\ls L}}[2]^2\, \Id\big].$$
Then, since both $\mathcal{N}$ and $\norm{\Psi_{\!\varrho,\ls L}}[2]^2\, \Id$ commute with $\mathcal{H}_{\varrho,\ls L}$, one can exploit~\eqref{eq:WeylNConjugation} again, so that
\begin{equation}
    {\textstyle \var_{\,\mathcal{U}_{\varrho, L}(t)\ls \xi_{\varrho, L}}}[\ls \mathcal{N}\nls +\adj{a}(\Psi^{\ls t}_{\!\varrho,\ls L})+a(\Psi^{\ls t}_{\!\varrho,\ls L})]={\textstyle \var_{\,\xi_{\varrho, L}}}[\ls \mathcal{N}\nls +\adj{a}(\Psi_{\!\varrho,\ls L})+a(\Psi_{\!\varrho,\ls L})].
\end{equation}
Furthermore, since $\xi_{\varrho,\ls L}$ is a quasi-vacuum state with respect to $\Psi_{\!\varrho,\ls L}\ls $,
$$\lim_{\varrho\to\infty}\limsup_{L\to\infty}\ls  \abs*{\frac{\var_{\,\mathcal{U}_{\varrho, L}(t)\ls \xi_{\varrho, L}}[\ls \mathcal{N}\nls +\adj{a}(\Psi^{\ls t}_{\!\varrho,\ls L})+a(\Psi^{\ls t}_{\!\varrho,\ls L})]}{\norm{\Psi_{\!\varrho,\ls L}}[2]^2}-1\ls }=0.$$
Therefore, proving that $\mathcal{U}_{\varrho,\ls L}(t)\ls \xi_{\varrho,\ls L}$ is a quasi-vacuum state with respect to $\Psi^{\ls t}_{\!\varrho,\ls L}\ls $ reduces to showing that the expected number of particles in the state $\mathcal{U}_{\varrho,\ls L}(t)\ls \xi_{\varrho,\ls L}$ is much smaller than $\varrho L^3$.

\subsection{Main Results}\label{sec:Results}

The assumptions taken on the initial data are listed below.
\begin{assumption}\label{ass:initialBEC}
    Given $\Psi_{\!\varrho,\ls L}\!\in\! H^1(\Lambda_L)$ obeying~\eqref{eq:becNormalization}, assume there exists $\Psi\nls \in\! H^1(\T[3])$ satisfying $\norm{\Psi}[L^2(\T[3])]=1$ and
    $$\lim_{\varrho\to\infty}\limsup_{L\to\infty}\,\norm*{\tfrac{\Psi_{\!\varrho, L}(\ls \vec{\cdot}\ls )}{\norm{\Psi_{\!\varrho, L}}[2]\!\nls}-\tfrac{1}{L^{3/2}}\ls \Psi\nls \big(\nts\tfrac{\vec{\cdot}}{L}\nts\big)\nls }[H^1(\Lambda_L)]\ns =0.$$
\end{assumption}
Together with the quasi-vacuum property of $\xi_{\varrho,L}$, this assumption ensures that the initial quasi-canonical coherent state $\varphi^{\ls 0}_{\!\varrho,\ls L}=\mathcal{W}(\Psi_{\!\varrho,\ls L})\ls\xi_{\varrho,\ls L}$ exhibits quasi-complete Bose--Einstein condensation in the sense of Definition~\ref{def:QCBEC}.
In addition, the kinetic energy per particle of the initial BEC must vanish when the condensate becomes complete, as $\varrho\to\infty$.
Assumption~\ref{ass:initialBEC} fulfils precisely this requirement, as stated in Proposition~\ref{th:goodInitialDatum}, item~\textit{iii)}.\newline 
Then, $\varphi^{\ls 0}_{\!\varrho,\ls L}$ must be required to be energetically quasi-self-consistent.
\begin{assumption}\label{ass:energyConsistence}
    Consider a quasi-vacuum state $\xi_{\varrho,\ls L}\!\nts\in\nls \fdom{\mathcal{H}_{\varrho,\ls L}}\cap\ts\dom{\mathcal{N}}$
    with respect to $\Psi_{\!\varrho,\ls L}\!\in\nls H^1(\Lambda_L)$ such that the corresponding quasi-canonical coherent state\footnote{The Weyl operator leaves $\fdom{\mathcal{H}_{\varrho,\ls L}}$ invariant (\cfr~identity~\eqref{eq:HamiltonianWeylSandwich}).\label{foo:invariantfdomH}} $\varphi^{\ls 0}_{\varrho,\ls L}\!=\mathcal{W}(\Psi_{\!\varrho,\ls L})\ls \xi_{\varrho,\ls L}$ is energetically quasi-self-consistent.
\end{assumption}
This is important to bound the energy of the quasi-vacuum state with respect to $\Psi_{\!\varrho,\ls L}$, which plays an important role at the end of Lemma~\ref{th:fluctuationsNumber}.
Another consequence of Assumption~\ref{ass:energyConsistence} is the control on the total energy per particle of the system, as (\cfr~Remark~\ref{rmk:totalEnergy})
\begin{equation}
    \lim_{\varrho\to\infty}\limsup_{L\to\infty} \abs*{\frac{\mathcal{H}_{\varrho,\ls L}[\ls \varphi^{\ls t}_{\varrho,\ls L}]}{\varrho L^3} -\frac{\FT{V}_\infty(\vec{0})}{2}\!\integrate[\T[3]]{\abs{\Psi(\vec{y})}^4; d\vec{y}}}=0,\qquad\forall t\geq 0.
\end{equation}
To state the remaining two assumptions on the initial datum, write the order parameter in its macroscopically rescaled momentum representation (see Section~\ref{sec:HartreeMomentumFormulation} for additional details):
\begin{subequations}
\begin{gather}
    \Psi_{\!\varrho,\ls L}(\vec{x})=\norm{\Psi_{\!\varrho,\ls L}}[2]\sum_{\mathclap{\vec{n}\ls \in\,\Z^3}}\:  \frac{e^{\frac{2\pi\ls  i}{L}\mspace{2.25mu}\vec{n}\ls \cdot\,\vec{x}}\!\nls}{L^{3/2}} \:\alpha^{\ls 0}_{\varrho,\ls L}(\vec{n}),\qquad\vec{x}\in\Lambda_L,\\
    \alpha^{\ls 0}_{\varrho,\ls L}(\vec{n})=\!\integrate[\T[3]]{e^{-2\pi\ls i\ls\ts\vec{n}\ls \cdot\,\vec{y}}\,\frac{L^{\frac{3}{2}}\ls\Psi_{\!\varrho,\ls L}(L\ls\vec{y})}{\norm{\Psi_{\!\varrho,\ls L}}[2]\!\nls};d\vec{y}},\qquad\vec{n}\nls \in\Z^3.\label{eq:BECmomentum}
\end{gather}
\end{subequations}
At time zero, the tail sum of the Fourier coefficients is required to vanish in the high-density thermodynamic limit.
\begin{assumption}\label{ass:tailCondition}
    Let $\alpha^{\ls 0}_{\varrho,\ls L}\!\in\nls\ell_2(\Z^3)$ be the sequence defined in~\eqref{eq:BECmomentum};
    it must fulfil
    $$\lim_{M\to\infty}\limsup_{\varrho\to\infty}\limsup_{L\to\infty}\; \sum_{\mathclap{\substack{\vec{m}\ls \in\,\Z^3 \ls :\\[1.5pt] \abs{\vec{m}}\ls >M}}}\Ls \abs{\alpha^{\ls 0}_{\varrho,\ls L}(\vec{m})}=0.$$
\end{assumption}
The role of Assumption~\ref{ass:tailCondition} is to strengthen the notion of convergence of the initial order parameter towards its macroscopic counterpart (as pointed out in Proposition~\ref{th:goodInitialDatum}, item~\textit{i)-(b)}).
\begin{assumption}\label{ass:kineticTailCondition}
    Given $\alpha^{\ls 0}_{\varrho,\ls L}\!\in\nls\ell_2(\Z^3)$ introduced in~\eqref{eq:BECmomentum}, a constant $c\nls >\nls 0$ is required to exist such that
    $$\limsup_{\varrho\to\infty}\limsup_{L\to\infty}\;\sum_{\mathclap{\substack{\vec{m}\ls \in\,\Z^3 \ls :\\[1.5pt] \abs{\vec{m}}>\ls  c\ls  L}}} \:\tfrac{\abs{\vec{m}}^2\!\nls }{L^2} \,\abs{\alpha^{\ls 0}_{\varrho,\ls L}(\vec{m})}<\infty.$$
\end{assumption}
This condition provides a direct control on the second derivative of the order parameter (\cfr~Proposition~\ref{th:goodInitialDatum}, item~\textit{ii)}), \ie
$$\limsup_{\varrho\to\infty}\limsup_{L\to\infty}\,\tfrac{1}{\!\nls\sqrt{\varrho\ls}\ls}\norm{\Delta\Psi_{\!\varrho,\ls L}}[\infty]<\infty.$$
\begin{remark}
    A particularly relevant case is condensation into a single momentum mode in the macroscopic picture (see Proposition~\ref{th:BECmomentumCharacterisation} for details).
    The macroscopic counterpart of the corresponding order parameter is
    $$\Psi(\vec{y}) = e^{2\pi \ls i\,\vec{k}_0\ls\cdot\,\vec{y}\,+\,i\ls\vartheta}\Ls\text{for some}\;\vec{k}_0\!\in\nls\Z^3\nls,\ls\vartheta\nts\in\nls [0,2\pi).$$
    In this example, the Fourier coefficients of $\Psi$ are given by $\{\alpha^{\ls 0}(\vec{n})\}_{\vec{n}\ls\in\,\Z^3}$, with $\alpha^{\ls 0}(\vec{n})=e^{i\ls\vartheta}\delta_{\vec{n}, \ls\vec{k}_0}$.\newline
    Assumptions~\ref{ass:tailCondition} and~\ref{ass:kineticTailCondition} do not restrict the choice of the limiting profile of the condensate (apart from selecting a suitable class of regularity); rather, they constrain the admissible approximating double sequences $\Psi_{\!\varrho,\ls L}$ that converge to the profile $\Psi$ prescribed by Assumption~\ref{ass:initialBEC}.
    Specifically, 
    Assumption~\ref{ass:initialBEC} requires that the convergence of $\alpha^{\ls 0}_{\varrho,\ls L}$ towards $\alpha^{\ls 0}$ occurs in a weighted $\ell_2$-norm, and Assumption~\ref{ass:tailCondition} strengthens this convergence to $\ell_1(\Z^3)$.
    On the other hand, Assumption~\ref{ass:kineticTailCondition} restricts how rapidly the momenta of Fourier components carrying a vanishing fraction of the condensate may escape to infinity\footnote{For instance, consider $\alpha^{\ls 0}_{\varrho,\ls L}(\vec{n})=\!\sqrt{\nts\frac{\varrho}{\varrho\ls+1}\ls}\, e^{i\ls \vartheta}\ls\delta_{\vec{n},\ls\vec{k}_0}\!+\frac{1}{\!\nls\sqrt{\varrho\ls+1\ls}\ls}\ls\delta_{\vec{n},\ls (\lceil\kappa(\varrho) L\rceil,\ls 0,\ls 0)}$.
    Assumption~\ref{ass:kineticTailCondition} implies that $\limsup\limits_{\varrho\to\infty}\ls \frac{\:\kappa(\varrho)^2\!\nls}{\!\nls\sqrt{\varrho\ls}}\nls<\infty$.}.
\end{remark}
Technically speaking, Assumptions~\ref{ass:tailCondition} and~\ref{ass:kineticTailCondition} are intended to provide sufficient regularity to prove, within a convenient framework, the global well-posedness of the effective dynamics governing the evolution of the order parameter.
\begin{lemma}\label{th:uniformGWP}
    Taking into account Assumptions~\ref{ass:initialBEC},~\ref{ass:tailCondition}, and~\ref{ass:kineticTailCondition}, assume that the initial order parameter $\Psi_{\!\varrho,\ls L}$ belongs to the Wiener--Sobolev space $\mathfrak{A}^2(\Lambda_L)$ introduced in~\eqref{def:WienerSobolev}.
    Moreover, let $V_L\!\in\nls C^{\ts 0}\nts(\Lambda_L)$ be defined by~\eqref{def:pairwisePotential}; then, the Hartree equation
    \begin{equation}\label{eq:HartreePDE}
    \begin{dcases}
        i\ls  \partial_t\ls  \Phi^{\ls t} \nls = - \Delta \Phi^{\ls t} + \tfrac{1}{\varrho} \big(V_L\!\ast\nls  \abs{\Phi^{\ls t}}^2\big)\, \Phi^{\ls t}\qquad\text{in }\,\Lambda_L,\\
        \Phi^{\ls 0}\nls =\Psi_{\!\varrho,\ls L}
    \end{dcases}
    \end{equation}
    admits a unique solution $t\longmapsto\Psi^{\ls t}_{\!\varrho,\ls L}\!\in C^{\mspace{0.75mu}1}\big(\mspace{0.75mu}[0,\infty),\ls \mathfrak{A}^0(\Lambda_L)\mspace{-0.75mu}\big)\mspace{-0.75mu}\cap C^{\ls 0}\big(\mspace{0.75mu}[0,\infty),\ls  \mathfrak{A}^2(\Lambda_L)\mspace{-0.75mu}\big)$ s.t.
    $$\limsup_{\varrho\to\infty}\limsup_{L\to\infty}\nls\sup_{t\ls\in\ts [0,T]} \ls\tfrac{1}{\!\nls\sqrt{\varrho\ls}\ls}\norm{\Psi^{\ls t}_{\!\varrho,\ls L}}[\mathfrak{A}^2(\Lambda_L)]<\infty,\qquad\forall T>0.$$
\end{lemma}
By controlling the $\mathfrak{A}^2$-norm of the order parameter in the high-density thermodynamic limit, uniformly on compact time intervals, one proves the following.
\begin{lemma}\label{th:fluctuationsNumber}
    Let $\xi_{\varrho,\ls L}\!\in\nls \fdom{\mathcal{H}_{\varrho,\ls L}}\cap\dom{\mathcal{N}}$ be a quasi-vacuum state with respect to $\Psi_{\!\varrho,\ls L}\!\in\nls \mathfrak{A}^2(\Lambda_L)$ such that Assumptions~\ref{ass:initialBEC},~\ref{ass:energyConsistence},~\ref{ass:tailCondition}, and~\ref{ass:kineticTailCondition} are fulfilled.
    Moreover, consider the following quantities that vanish in the iterated limit:
    \begin{gather*}
        \mathfrak{n}_{\varrho,\ls L}\vcentcolon=\frac{\mathbb{E}_{\,\xi_{\varrho, L}}[\ls \mathcal{N}\ls ]}{\norm{\Psi_{\!\varrho,\ls L}}[2]^2\!\nls}\,,\\
        \mathfrak{e}_{\varrho,\ls L}\vcentcolon=\frac{1}{\varrho L^3}\abs*{\mathcal{H}_{\varrho,\ls L}\big[\mathcal{W}(\Psi_{\!\varrho,\ls L})\ls \xi_{\varrho,\ls L}\big]\nls -\mathscr{E}_{\varrho,\ls L}[\Psi_{\!\varrho,\ls L}]},
    \end{gather*}
    where $\mathscr{E}_{\varrho,\ls L}$ is the Hartree functional~\eqref{def:HartreeFunctional}.
    Then, for any fixed $\varrho, L, T > 0$ there exist $c_{\varrho,\ls L},\,\omega_{\varrho,\ls L}(T) \nls >\nls 0$ s.t.
    \begin{gather}
        \limsup_{\varrho\to\infty}\limsup_{L\to\infty} \,c_{\varrho,\ls L}<\infty,\qquad \limsup_{\varrho\to\infty}\limsup_{L\to\infty} \,\omega_{\varrho,\ls L}(T)<\infty,\nonumber\\
        \frac{1}{\varrho L^3}\,\mathbb{E}_{\,\mathcal{U}_{\varrho, L}(t)\ls \xi_{\varrho, L}}[\ls \mathcal{N}\ls ]\leq c_{\varrho,\ls L} \,e^{\omega_{\varrho, L}(T)\, t}\!\left(\!\sqrt{\mathfrak{n}_{\varrho,\ls L}\ls }+\mathfrak{n}_{\varrho,\ls L}+\mathfrak{e}_{\varrho,\ls L}+\frac{1}{\varrho}\right)\!,\qquad \forall t\in[0,T],\label{eq:excitationsControl}
    \end{gather}
    provided $\mathcal{U}_{\varrho,\ls L}(t)$ defined by~\eqref{def:fluctuationDynamics1}, with $t\longmapsto\Psi_{\!\varrho,\ls L}^{\ls t}\!\in\nls  C^{\mspace{0.75mu}1}\big(\mspace{0.75mu}[0,\infty),\mathfrak{A}^0(\Lambda_L)\mspace{-0.75mu}\big)\mspace{-0.75mu}\cap C^{\ls 0}\big(\mspace{0.75mu}[0,\infty), \mathfrak{A}^2(\Lambda_L)\mspace{-0.75mu}\big)$ solving the Hartree equation~\eqref{eq:HartreePDE}.
\end{lemma}
Such an upper bound on the growth of the fluctuation number allows one to prove the convergence of the one-particle reduced density matrix.
\begin{theo}\label{th:gamma1Convergence}
    Under the hypotheses of Lemma~\ref{th:fluctuationsNumber}, let $\varphi^{\ls t}_{\nts\varrho,\ls L}\!\in\nls \fdom{\mathcal{H}_{\varrho,\ls L}}\cap\dom{\mathcal{N}}$ be the quasi-coherent state defined by~\eqref{def:evolutionQ-CCS}.
    Then, given $\gamma^{(1)}_{\varphi^{\ls t}_{\nls\varrho, L}}\nLs\in\nls \schatten{1}\big(L^2(\Lambda_L)\nls \big)$ the integral operator whose kernel is provided by~\eqref{def:gamma1Kernel},
    \begin{equation}\label{wts:HS-Convergence}
        \lim_{\varrho\to\infty}\limsup_{L\to\infty}\nls\sup_{t\ls\in\ts [0,T]}\norm*{\gamma^{(1)}_{\varphi^{\ls t}_{\!\varrho, L}}\ns -\:\tfrac{\lvert\Psi^{\ls t}_{\!\nls\varrho, L}\rangle\langle\Psi^{\ls t}_{\!\nls\varrho, L}\rvert}{\vphantom{|^|}\norm{\Psi^{\ls t}_{\!\nls\varrho, L}}[2]^2}\,}[\mathrm{Tr}]\!=\ls  0,\qquad\forall T>0.
    \end{equation}
\end{theo}
\begin{remark}\label{rmk:notProvingTD}
    One cannot expect to show the convergence of the one-particle reduced density matrix already when $L\to\infty$, that is, regardless of the value of $\varrho$, since this would imply solving the full thermodynamic problem.\newline
    Additionally, observe that~\eqref{wts:HS-Convergence} implies the convergence of the trace norm in the iterated high-density thermodynamic limit for all fixed $t>0$.    
\end{remark}
\begin{remark}\label{rmk:rateOfConvergence}
    The upper bound~\eqref{eq:excitationsControl} permits evaluating the rate of convergence of the one-particle reduced density matrix.
    Specifically, for all $T>0$ there exist $c_{\varrho,\ls L}$ and $\omega_{\varrho,\ls L}(T)$ as in Lemma~\ref{th:fluctuationsNumber}.
    Then, setting
    $$c=\limsup_{\varrho\to\infty}\limsup_{L\to\infty} \,c_{\varrho,\ls L},\qquad\omega(T)=\limsup_{\varrho\to\infty}\limsup_{L\to\infty} \,\omega_{\varrho,\ls L}(T),$$
    the trace-norm distance $\norm*{\gamma^{(1)}_{\varphi^{\ls t}_{\!\varrho, L}}\ns -\:\tfrac{\lvert\Psi^{\ls t}_{\!\nls\varrho, L}\rangle\langle\Psi^{\ls t}_{\!\nls\varrho, L}\rvert}{\vphantom{|^|}\norm{\Psi^{\ls t}_{\!\nls\varrho, L}}[2]^2}\,}[\mathrm{Tr}]\!$ is controlled from above by a quantity that, in the iterated limit, vanishes as
    $$4\sqrt{\mathfrak{n}_{\varrho,\ls L}}+\sqrt{24\ls c\ls }\ls e^{\omega(T)\ls t/2} \sqrt{\sqrt{\mathfrak{n}_{\varrho,\ls L}}+\mathfrak{e}_{\varrho,L}+\tfrac{1}{\varrho}\ls }\ls ,\qquad \forall t\in[0,T].$$
\end{remark}
\begin{remark}
    Due to~\cite[Lemmata 2.1, 2.3]{KnPi10}, the trace-norm convergence of the normalised one-particle reduced density matrix $\gamma^{(1)}_{\varphi^{\ls t}_{\!\varrho, L}}$ towards the rank-one projection $\tfrac{\lvert\Psi^{\ls t}_{\!\varrho, L}\rangle\langle\Psi^{\ls t}_{\!\varrho, L}\rvert}{\vphantom{|^|}\norm{\Psi^{\ls t}_{\!\varrho, L}}[2]^2}$ implies that of the normalised $k$-particle reduced density matrix $\gamma^{(k)}_{\varphi^{\ls t}_{\!\varrho, L}}\ns\in\nls\schatten*{1}[L^2_{\mathrm{s}}(\Lambda_L^k)]$ towards $\tfrac{\big(\lvert\Psi^{\ls t}_{\!\nls\varrho, L}\rangle\langle\Psi^{\ls t}_{\!\nls\varrho, L}\rvert\big)^{\mathrlap{\nls\otimes\ls k}}}{\vphantom{|^|}\norm{\Psi^{\ls t}_{\!\nls\varrho, L}}[2]^{2k}}\Ls$ for all $k>1$, as
    $$\norm*{\gamma^{(k)}_{\varphi^{\ls t}_{\!\varrho, L}}\ns -\:\tfrac{\big(\lvert\Psi^{\ls t}_{\!\nls\varrho, L}\rangle\langle\Psi^{\ls t}_{\!\nls\varrho, L}\rvert\big)^{\mathrlap{\nls\otimes\ls k}}}{\vphantom{|^|}\norm{\Psi^{\ls t}_{\!\nls\varrho, L}}[2]^{2k}}\mspace{15.75mu}}[\mathrm{Tr}]^2\!\leq\, 8\ls k\ls\norm*{\gamma^{(1)}_{\varphi^{\ls t}_{\!\varrho, L}}\ns -\:\tfrac{\lvert\Psi^{\ls t}_{\!\nls\varrho, L}\rangle\langle\Psi^{\ls t}_{\!\nls\varrho, L}\rvert}{\vphantom{|^|}\norm{\Psi^{\ls t}_{\!\nls\varrho, L}}[2]^2}\,}[\mathrm{Tr}]\!.$$
    This means that for any \emph{intensive} $k$-particle observable $J_{\varrho,\ls L}\!\in\nls \bounded*{L^2_{\mathrm{s}}(\Lambda_L^k)\nts}$ -- that is, $\norm{J_{\varrho,\ls L}}[\linear{L^2_{\mathrm{s}}(\Lambda_L^k)}]$ does not depend on $L$ -- whose operator norm does not grow too rapidly with $\varrho\ls$, the expectation in the state $\varphi^{\ls t}_{\nls\varrho,\ls L}$ can be approximated by replacing the $k$-particle reduced density matrix with $\tfrac{\big(\lvert\Psi^{\ls t}_{\!\nls\varrho, L}\rangle\langle\Psi^{\ls t}_{\!\nls\varrho, L}\rvert\big)^{\mathrlap{\nls\otimes\ls k}}}{\vphantom{|^|}\norm{\Psi^{\ls t}_{\!\nls\varrho, L}}[2]^{2k}}$, since
    $$\tr\abs*{\ls J_{\varrho,\ls L}\nls\left[\nls\gamma^{(k)}_{\varphi^{\ls t}_{\nls\varrho, L}}\ns -\:\tfrac{\big(\lvert\Psi^{\ls t}_{\!\nls\varrho, L}\rangle\langle\Psi^{\ls t}_{\!\nls\varrho, L}\rvert\big)^{\mathrlap{\nls\otimes\ls k}}}{\vphantom{|^{|}}\norm{\Psi^{\ls t}_{\!\nls\varrho, L}}[2]^{2k}}\mspace{15.75mu}\right]\nls}\leq\ls  \sqrt{8\ts k\ls}\ls \norm{J_{\varrho,\ls L}}[\linear{L^2_{\mathrm{s}}(\Lambda_L^k)}]\norm*{\gamma^{(1)}_{\varphi^{\ls t}_{\nls\varrho, L}}\ns -\:\tfrac{\lvert\Psi^{\ls t}_{\!\nls\varrho, L}\rangle\langle\Psi^{\ls t}_{\!\nls\varrho, L}\rvert}{\vphantom{|^{|}}\norm{\Psi^{\ls t}_{\!\nls\varrho, L}}[2]^2}\,}[\mathrm{Tr}]^{\infrac{1}{2}}\!.$$
\end{remark}
Finally, the propagation of the macroscopic picture is addressed in the following result.
\begin{theo}\label{th:propagationExistenceBECgeneral}
    Take into account Assumptions~\ref{ass:initialBEC},~\ref{ass:tailCondition}, and~\ref{ass:kineticTailCondition}, and let $\Psi\nls\in \mathfrak{A}^2(\T[3])$
    be the vector satisfying
    $$\lim_{\varrho\to\infty}\limsup_{L\to\infty}\,\norm*{\tfrac{\Psi_{\!\varrho, L}}{\norm{\Psi_{\!\varrho, L}}[2]\!\nls} -\tfrac{1}{L^{3/2}} \Psi\nls \big(\mspace{-0.75mu}\tfrac{\vec{\cdot}}{L}\mspace{-0.75mu}\big)\nls }[H^1(\Lambda_L)]^2\nls =0.$$
    Then,
    $$\lim_{\varrho\to\infty}\limsup_{L\to\infty}\nls\sup_{t\ls\in\ts[0,T]}\norm*{\tfrac{\Psi^{\ls t}_{\!\nls\varrho,\mspace{0.75mu} L}}{\vphantom{|^|}\norm{\Psi^{\ls t}_{\!\nls\varrho,\mspace{0.75mu} L}}[2]\!\nls} -\tfrac{1}{L^{3/2}} \Psi^{\ls t}\nls \big(\mspace{-0.75mu}\tfrac{\vec{\cdot}}{L}\mspace{-0.75mu}\big)\nls }[H^1(\Lambda_L)]\! =0,\qquad\forall T>0,$$
    where, given $\mathfrak{b}=\FT{V}_\infty(\vec{0})$,
    $$\Psi^{\ls t}: \,\vec{y}\:\longmapsto e^{-\ls i\ls \mathfrak{b}\ls\abs{\Psi(\vec{y})}^2\ls t}\,\Psi(\vec{y})\in \mathfrak{A}^2(\T[3]),\qquad t\in\R.$$
\end{theo}
\begin{cor}\label{th:propertiesPreservation}
    As a consequence of Lemma~\ref{th:fluctuationsNumber} and Theorem~\ref{th:propagationExistenceBECgeneral}, one has that $\mathcal{U}_{\varrho,\ls L}(t)\ls \xi_{\varrho,\ls L}\nls\in\fdom{\mathcal{H}_{\nls\varrho,\ls L}}\cap\dom{\mathcal{N}}$ is a quasi-vacuum state with respect to the quasi-complete Bose--Einstein condensate $\Psi^{\ls t}_{\!\varrho,\ls L}\!\in\mathfrak{A}^2(\Lambda_L)$ exhibited by the quasi-canonical coherent state $\varphi^{\ls t}_{\varrho,\ls L}\!=e^{-i\ls\mathcal{H}_{\varrho, L}\ls t}\,\mathcal{W}(\Psi_{\!\varrho,\ls L})\ls \xi_{\varrho,\ls L}\!\in\nts\fdom{\mathcal{H}_{\nls\varrho,\ls L}}\cap\dom{\mathcal{N}}$ for all fixed $t>0$.
\end{cor}

\subsection{Strategy of the Proof}

The analysis of the many-body dynamics follows the strategy adopted in~\cite{FeKo25}, where the methods developed in~\cite{RoSc09, BeOlSc15} were adapted to the present setting.
The details of this part of the argument are therefore not repeated here, and the reader is referred to~\cite[Section 1.3]{FeKo25}.

\medskip

\noindent The main novelty is the locally uniform-in-time control of the $\mathfrak{A}^2$-norm of the finite-volume Hartree evolution in the iterated high-density thermodynamic limit, established in Lemma~\ref{th:uniformGWP}.
The mechanism underlying this estimate is based on the presence of two asymptotically separated length scales, which allow two complementary descriptions of the evolution:
\begin{itemize}
    \item at the microscopic level, the finite-volume Hartree equation provides an effective description of the many-body dynamics, as ultimately established in Theorem~\ref{th:gamma1Convergence};
    \item at the macroscopic level, the rescaled order parameter is instead described by a limiting nonlinear evolution, whose validity is established in Theorem~\ref{th:propagationExistenceBECgeneral}.
\end{itemize}
In particular, the limiting dynamics associated with the macroscopic picture serves as an anchor for the finite-volume Hartree evolution.\newline
Indeed, when formulated in momentum space, the nonlinearity of the Hartree equation is governed by the autocorrelation of the (rescaled) Fourier coefficients of the order parameter (\cfr~Remark~\ref{rmk:uselessPotential}).
The macroscopic counterpart of the order parameter, in turn, evolves according to a limiting, explicitly solvable nonlinear ODE (Lemma~\ref{th:globalWPlimitSolution}).
Crucially, this limiting evolution preserves the modulus of the initial datum.
Consequently, the autocorrelation associated with the macroscopic evolution is constant in time (\cfr~Remark~\ref{rmk:autocorrelationDensityFT}).
The key step is then provided by Lemma~\ref{th:convergenceOfSolutions}, which establishes the convergence of the normalised, macroscopically rescaled finite-volume Hartree evolution towards this limiting dynamics in the $\mathfrak{A}^0$-topology, uniformly on compact time intervals.
Since the autocorrelation depends continuously on the Fourier coefficients in the $\ell_1$-topology, this convergence allows the time-independent macroscopic control to be transferred to the finite-volume autocorrelation up to corrections vanishing in the high-density thermodynamic limit.
Together with the initial control provided by Proposition~\ref{th:goodInitialDatum}, this yields the locally uniform-in-time bound in~\eqref{eq:betaConvergence}, which is the key estimate needed to control the nonlinearity in the Hartree equation.
Finally, the Duhamel formula and Gr\"onwall's inequality turn this information into the desired $\mathfrak{A}^2$-bound.\newline
Once this control is established, the analysis of the many-body problem proceeds along the lines of~\cite{FeKo25}.
In particular, the uniform bound on the Hartree evolution enters the estimate proved in Lemma~\ref{th:numberPlusGeneratorGronwall} for the combination of the expected fluctuation number and the expectation value of the generator in the fluctuation dynamics, ultimately leading to the convergence of the one-particle reduced density matrix in Theorem~\ref{th:gamma1Convergence}.\newline
The same limiting dynamics also determines the evolution of the macroscopic condensate profile in the $H^1$-topology\footnote{Observe that $\mathfrak{A}^0(\Lambda_L)\nls\smallsetminus H^1(\Lambda_L)\neq\{0\}$, and $H^1(\Lambda_L)\nls\smallsetminus \mathfrak{A}^0(\Lambda_L)\neq\{0\}$ as well.}: this is established by comparing the actual Hartree evolution with an auxiliary finite-volume Hartree flow starting from the rescaled macroscopic initial datum (Lemma~\ref{th:NLSconvergence}), and then exploiting the stability of the Hartree flow with respect to its initial condition.

%---------------------------------------------
%  ######  ########  ######          #######  
% ##    ## ##       ##    ##        ##     ## 
% ##       ##       ##                     ## 
%  ######  ######   ##               #######  
%       ## ##       ##                     ## 
% ##    ## ##       ##    ## ###    ##     ## 
%  ######  ########  ######  ###     #######  
%---------------------------------------------

\section{Global Well-Posedness in the Iterated Limit}\label{sec:UniformWellPosedness}

First, recall the definition of the \emph{Wiener} algebra
\begin{subequations}\label{def:WienerSpaces}
\begin{equation}\label{def:Wiener}
    \begin{split}
    \mathfrak{A}^0(\Lambda_L)\vcentcolon=\Big\{\Phi\in L^\infty(\Lambda_L) \,\Big|\: \norm{\Phi}[\mathfrak{A}^0(\Lambda_L)]\nls \vcentcolon=\sum_{\mathclap{\vec{m}\ls \in\,\Z^3}}\:\abs{\FT{\Phi}_{\vec{m}}}<\infty\Big\},\\
    \text{with}\quad\FT{\Phi}_{\vec{m}}=\frac{1}{L^3}\!\integrate[\Lambda_L]{e^{-i\ls \frac{2\pi}{L} \vec{x}\,\cdot\ls \vec{m}}\,\Phi(\vec{x}); d\vec{x}}.
    \end{split}
\end{equation}
On top of that, introduce the \emph{Wiener--Sobolev algebra}
\begin{equation}\label{def:WienerSobolev}
    \mathfrak{A}^r(\Lambda_L)\vcentcolon=\Big\{\Phi\in \mathfrak{A}^0(\Lambda_L) \,\Big|\: \norm{\Phi}[\mathfrak{A}^r(\Lambda_L)]\nls \vcentcolon=\norm{\Phi}[\mathfrak{A}^0(\Lambda_L)]\nls +\norm{(-\Delta)^{r/2}\ls\Phi}[\mathfrak{A}^0(\Lambda_L)]<\infty\Big\},\qquad r> 0.
\end{equation}
\end{subequations}
\begin{remark}\label{rmk:derivativeLowerWienerOrder}
    Let $\alpha$ be a three-dimensional multi-index and $\Phi\nls \in\nls \mathfrak{A}^{|\alpha|\nls}(\Lambda_L)$; then, one has
    $$\norm{\partial^\alpha\Phi}[\mathfrak{A}^0(\Lambda_L)]\nls \leq \norm{\Phi}[\mathfrak{A}^{|\alpha|\nls}(\Lambda_L)].$$
    This implies that $\mathfrak{A}^r(\Lambda_L)\subset C^{\lfloor r\rfloor\nls}(\Lambda_L)$, since the Wiener algebra $\mathfrak{A}^0(\Lambda_L)$ is a subset of $C^{\ls 0\nts}(\Lambda_L)$, due to the uniform convergence in $\Lambda_L$ of the Fourier series.
    In general, one can prove the following chain of continuous embeddings
    $$H^{\mspace{0.75mu} r\ls +\frac{3}{2}+\ls\epsilon}(\Lambda_L)\hookrightarrow \mathfrak{A}^r(\Lambda_L)\hookrightarrow W^{\ts r,\ls \infty}(\Lambda_L),\qquad \forall \epsilon>0.$$
\end{remark}
\begin{prop}\label{th:WienerBanachAlgebra}
    Consider the Banach space $\mathfrak{A}^r(\Lambda_L)$ introduced by equations~\eqref{def:WienerSpaces} for some $r\geq 0$.
    Then,
    $$\exists c_r>0\hs\text{s.t.}\qquad\norm{\Phi \Psi}[\mathfrak{A}^r(\Lambda_L)]\leq c_r \norm{\Phi}[\mathfrak{A}^r(\Lambda_L)]\norm{\Psi}[\mathfrak{A}^r(\Lambda_L)],\qquad \forall\Phi,\Psi\in\mathfrak{A}^r(\Lambda_L).$$
    In particular, $c_0=1$ and $c_2=\frac{4}{3}$ are optimal constants.
    \begin{proof}
        See \eg~\cite[Proposition 5.1]{FeKo25}.

    \end{proof}
\end{prop}
The Hartree equation is globally well-posed in the Banach space $\mathfrak{A}^2(\Lambda_L)$ for each fixed $\varrho, L>0$.
\begin{lemma}\label{th:GWP}
    Let $V_L\nls\in C^{\ts 0}\nts(\Lambda_L)$ be defined by~\eqref{def:pairwisePotential}.
    Then, the Cauchy problem
    \begin{equation}
    \begin{dcases}
        i\ls  \partial_t\ls  \Phi^{\ls t} \nls = - \Delta \Phi^{\ls t} + \tfrac{1}{\varrho} \big(V_L\!\ast\nls  \abs{\Phi^{\ls t}}^2\big)\, \Phi^{\ls t}\qquad\text{in }\,\Lambda_L,\\
        \Phi^{\ls 0}\nls =\Psi_{\!\varrho,\ls L}\!\in\nts\mathfrak{A}^2(\Lambda_L)
    \end{dcases}
    \end{equation}
    admits a unique solution $t\longmapsto\Psi^{\ls t}_{\!\varrho,\ls L}\!\in C^{\mspace{0.75mu}1}\big(\mspace{0.75mu}[0,\infty),\ls \mathfrak{A}^0(\Lambda_L)\mspace{-0.75mu}\big)\mspace{-0.75mu}\cap C^{\ls 0}\big(\mspace{0.75mu}[0,\infty),\ls  \mathfrak{A}^2(\Lambda_L)\mspace{-0.75mu}\big)$ for each fixed $\varrho, L \nls >\nls 0$.
    \begin{proof}
        In~\cite[Lemma~2.1]{FeKo25}, the proof is provided for nonnegative $\hat{V}_\infty$ with polynomial decay $\delta_2>4$ (\cfr~the decay condition~\eqref{eq:potentialDecay}).
        Here, the result is generalised by dropping the nonnegativity of $\FT{V}_\infty$ and by allowing all $\delta_2>0$.\newline
        Let $t\nls \in\nls [0,T_{\mathrm{max}})$, with $T_{\mathrm{max}}$ defined by
        \begin{equation}\label{def:maxT}
            T_{\mathrm{max}}\vcentcolon=\sup\big\{T\nls >\nls 0 \, \big|\: \exists* \,t\longmapsto\Psi^{\ls t}_{\!\varrho,\ls L}\!\in\nls  C^{\mspace{0.75mu}1}\big(\mspace{0.75mu}[0,T],\ls \mathfrak{A}^0(\Lambda_L)\mspace{-0.75mu}\big)\mspace{-0.75mu}\cap C^{\ls 0}\big(\mspace{0.75mu}[0,T],\ls  \mathfrak{A}^2(\Lambda_L)\mspace{-0.75mu}\big) \text{ solving \eqref{eq:HartreePDE}}\big\}.
        \end{equation}
        The local well-posedness shown in~\cite[Corollary 5.3]{FeKo25} ensures that $T_{\mathrm{max}}>0$.
        Then, by exploiting the Duhamel formula and the fact that $e^{i\ls t\ls\Delta}$ is an isometry for $\mathfrak{A}^2(\Lambda_L)$,
        \begin{align*}
            &\norm{\Psi^{\ls t}_{\!\varrho,\ls L}}[\mathfrak{A}^2(\Lambda_L)]\!\leq \norm{\Psi_{\!\varrho,\ls L}}[\mathfrak{A}^2(\Lambda_L)]+\frac{1}{\varrho}\integrate[0;t]{\norm{\big(V_L\!\ast\nls \abs{\Psi^{\ls s}_{\!\varrho,\ls L}}^2\big)\ls \Psi^{\ls s}_{\!\varrho,\ls L}}[\mathfrak{A}^2(\Lambda_L)]; ds}\\
            &\mspace{36mu}\leq \norm{\Psi_{\!\varrho,\ls L}}[\mathfrak{A}^2(\Lambda_L)]+\frac{4}{3\varrho}\integrate[0;t]{\norm{V_L\!\ast\nls \abs{\Psi^{\ls s}_{\!\varrho,\ls L}}^2}[\mathfrak{A}^2(\Lambda_L)]\,\norm{\Psi^{\ls s}_{\!\varrho,\ls L}}[\mathfrak{A}^2(\Lambda_L)]; ds}.
        \end{align*}
        Next, estimate the quantity $\norm{V_L\!\ast\nls \abs{\Phi^{\ls s}}^2}[\mathfrak{A}^2(\Lambda_L)]$ for $\Phi^{\ls s}\!\in\nls \mathfrak{A}^2(\Lambda_L)$.
        Computing the Fourier coefficients, one has (\cfr~(\ref{eq:nonlinearityFourierCoefficients},~\ref{def:autocorrelation}) below)
        \begin{align*}
            \norm{V_L\!\ast\nls \abs{\Phi^{\ls s}}^2}[\mathfrak{A}^2(\Lambda_L)]&= \sum_{\mathclap{\vec{m}\ls \in\,\Z^3}}\:\big(1\nls +\nts\tfrac{4\pi^2\!}{L^2}\,\abs{\vec{m}}^2\big)\ls \abs*{\FT{V}_\infty\nls \big(\tfrac{2\pi}{L}\ls \vec{m}\big)}\bigg\lvert\;\sum_{\mathclap{\vec{n}\ls \in\,\Z^3}}\:\conj*{\FT{\Phi}^{\ls s}_{\vec{n}}}\,\FT{\Phi}^{\ls s}_{\vec{n}+\vec{m}}\bigg\rvert\\
            &\leq\sqrt{\Ls\sum_{\mathclap{\vec{m}\ls \in\,\Z^3}}\:\big(1\nls +\mspace{-0.75mu}\tfrac{4\pi^2\!}{L^2}\,\abs{\vec{m}}^2\big)^{\nts\frac{3}{2}}\abs*{\FT{V}_\infty\nls \big(\tfrac{2\pi}{L}\ls \vec{m}\big)\nls }^2\ls }\ls \sqrt{\sum_{\vec{m}\ls \in\,\Z^3}\!\big(1\nls +\mspace{-0.75mu}\tfrac{4\pi^2\!}{L^2}\,\abs{\vec{m}}^2\big)^{\!\frac{1}{2}}\,\bigg\lvert\mspace{-2.25mu}\sum_{\vec{n}\ls \in\,\Z^3}\! \conj*{\FT{\Phi}^{\ls s}_{\vec{n}}}\,\FT{\Phi}^{\ls s}_{\vec{n}+\vec{m}}\bigg\rvert^2}\\
            &\leq C\ls\sqrt{\sum_{\vec{m}\ls \in\,\Z^3}\frac{\vphantom{|^1}1}{\big(1\nls+\nts\frac{2\pi}{L}\abs{\vec{m}}\big)^{3\ls +\ls 2\ts\delta_2}\nLs}\;}\;\norm*{\ls\abs{\Phi^{\ls s}}^2}[H^{\infrac{1}{2}}\nls(\Lambda_L)].
        \end{align*}
        The first factor is finite for all $\delta_2>0$.
        Concerning the second factor, the following \emph{fractional Leibniz rule} is proven in~\cite[Proposition 1]{BeOhZh25}:
        \begin{equation}\label{eq:fracLeibniz}
            \norm{f\ls g}[H^\sigma(\T[3])]\lesssim\norm{f}[W^{\sigma, 3}(\T[3])]\norm{g}[L^6(\T[3])]\nls+\ls\norm{f}[L^6(\T[3])]\norm{g}[W^{\sigma, 3}(\T[3])],\qquad \forall\sigma>0,\,f,g\in C^\infty(\T[3]).
        \end{equation}
        Moreover, by~\cite[Corollary 1.2]{BeOh13},
        $$H^{\frac{1}{2}}(\Lambda_L)\hookrightarrow L^3(\Lambda_L),\qquad H^{1}(\Lambda_L)\hookrightarrow L^6(\Lambda_L).$$
        As a consequence,
        \begin{align*}
            \norm{f}[W^{\infrac{1}{2}\nts,\ls 3}(\Lambda_L)]\lesssim\norm{(1-\Delta)^{1/4} f}[L^3(\Lambda_L)]\lesssim\norm{(1-\Delta)^{1/4} f}[H^{\infrac{1}{2}}\nls(\Lambda_L)]\lesssim\norm{f}[H^1(\Lambda_L)].
        \end{align*}
        In other words,
        \begin{equation}
            H^1(\Lambda_L)\hookrightarrow W^{\frac{1}{2},\, 3}(\Lambda_L).
        \end{equation}
        Combining these results, one has
        $$\norm*{\ls\abs{\Phi^{\ls s}}^2}[H^{\infrac{1}{2}}\nls(\Lambda_L)]\lesssim \norm{\Phi^{\ls s}}[H^1(\Lambda_L)]^2.$$
        Hence, there exists a positive constant $c_L$ s.t.
       \begin{equation*}
            \norm{V_L\!\ast\nls \abs{\Psi^{\ls s}_{\!\varrho,\ls L}}^2}[\mathfrak{A}^r(\Lambda_L)]\leq c_L \ls\norm{\Psi^{\ls s}_{\!\varrho,\ls L}}[H^1(\Lambda_L)]^2\leq c_L\big(\norm{\Psi_{\!\varrho,\ls L}}[2]^2+\mathscr{E}_{\varrho,\ls L}[\Psi_{\!\varrho,\ls L}]\big),
        \end{equation*}     
        where $\mathscr{E}_{\varrho,\ls L}[\Psi^{\ls s}_{\!\varrho,\ls L}]$ denotes the Hartree energy~\eqref{def:HartreeFunctional}, which is a conserved quantity.
        Making use of this bound, for all $t\nls \in\nls [0,T_{\mathrm{max}})$
        \begin{equation*}
            \norm{\Psi^{\ls t}_{\!\varrho,\ls L}}[\mathfrak{A}^2(\Lambda_L)]\leq \norm{\Psi_{\!\varrho,\ls L}}[\mathfrak{A}^2(\Lambda_L)]+\frac{4\ls c_L}{3\ls\varrho} \big(\norm{\Psi_{\!\varrho,\ls L}}[2]^2+\mathscr{E}_{\varrho,\ls L}[\Psi_{\!\varrho,\ls L}]\big)\!\integrate[0;t]{\norm{\Psi^{\ls s}_{\!\varrho,\ls L}}[\mathfrak{A}^2(\Lambda_L)]; ds}.
        \end{equation*}
        By Gr\"onwall's inequality,
        $$\norm{\Psi^{\ls t}_{\!\varrho,\ls L}}[\mathfrak{A}^2(\Lambda_L)]\leq \norm{\Psi_{\!\varrho,\ls L}}[\mathfrak{A}^2(\Lambda_L)]\, e^{\ls \frac{4 c_L}{3 \varrho} \big(\norm{\Psi_{\!\varrho, L}}[2]^2\ls +\,\mathscr{E}_{\varrho,\ls L}[\Psi_{\!\varrho, L}]\big)\ls t},$$
        which proves the result by means of the blow-up alternative principle proven in~\cite[Proposition 5.4]{FeKo25}, since
        $$T_{\mathrm{max}}<\infty\quad\implies\quad\sup_{t\ls \in\ls [0,\ls T_{\mathrm{max}})} \norm{\Psi^{\ls t}_{\!\varrho,\ls L}}[\mathfrak{A}^2(\Lambda_L)]<\infty,$$
        which is a contradiction.
        Hence, $T_{\mathrm{max}}=\infty$ for any fixed $\varrho, L >0$.
        
    \end{proof}
\end{lemma}
Despite the fact that for all fixed $\varrho, L>0$
$$\tfrac{1}{\!\nls\sqrt{\varrho\ls}\ls}\norm{\Psi^{\ls 0}_{\!\varrho,\ls L}}[\mathfrak{A}^2(\Lambda_L)]<\infty\hs\implies\hs\tfrac{1}{\!\nls\sqrt{\varrho\ls}\ls}\norm{\Psi^{\ls t}_{\!\varrho,\ls L}}[\mathfrak{A}^2(\Lambda_L)]<\infty,\qquad \forall t>0,$$
one cannot ensure that 
$$\limsup\limits_{\varrho\to\infty}\limsup\limits_{L\to\infty}\,\tfrac{1}{\!\nls\sqrt{\varrho\ls}\ls}\norm{\Psi^{\ls 0}_{\!\varrho,\ls L}}[\mathfrak{A}^2(\Lambda_L)]<\infty\hs\implies\hs\limsup_{\varrho\to\infty}\limsup_{L\to\infty}\,\tfrac{1}{\!\nls\sqrt{\varrho\ls}\ls}\norm{\Psi^{\ls t}_{\!\varrho,\ls L}}[\mathfrak{A}^2(\Lambda_L)]<\infty,\qquad \forall t>0.$$
Such a control has only been proved for $t$ in a specific finite interval (\cite[Propositions 5.9, 5.10]{FeKo25}).
In this section, such a gap with the previous results is bridged.

\subsection{Formulation of the Hartree Equation in Momentum Space}\label{sec:HartreeMomentumFormulation}

Let $\{\mathrm{f}_{L;\,\vec{n}}\}_{\vec{n}\ls \in\,\Z^3}\nls \subset\nls L^2(\Lambda_L)$ be the Fourier basis and decompose the time-dependent order parameter: 
\begin{gather}\label{def:FourierBasis}
    \mathrm{f}_{L;\,\vec{n}}:\: \vec{x}\,\longmapsto\;\tfrac{1}{\!\nls \sqrt{L^3\ls }\ls }\,e^{\frac{2\pi\ls  i}{L} \mspace{2.25mu}\vec{n}\ls \cdot\,\vec{x}},\qquad \vec{x}\in\Lambda_L,\\
    \Psi^{\ls t}_{\!\varrho,\ls L}=\norm{\Psi_{\!\varrho,\ls L}}[2]\,\sum_{\mathclap{\vec{n}\ls \in\,\Z^3}} \:\alpha^{\ls t}_{\varrho,\ls L}(\vec{n})\,\mathrm{f}_{L;\,\vec{n}}.\label{eq:decompositionBEC}
\end{gather}
Here, the Fourier coefficients $\alpha^{\ls t}_{\varrho,\ls L}\nls :\, \vec{n}\:\longmapsto\frac{1}{\norm{\Psi_{\!\nls\varrho, L}}[2]\!\nls}\,\scalar{\mathrm{f}_{L;\,\vec{n}}}{\Psi^{\ls t}_{\!\varrho,\ls L}}[2]\in\ell_2(\Z^3)$ are normalised, as
\begin{equation}\label{eq:FourierCoefficientsNormalization}
    \sum_{\mathclap{\vec{n}\ls \in\,\Z^3}}\: \abs{\alpha^{\ls t}_{\varrho,\ls L}(\vec{n})}^2=1,\qquad \forall t\geq 0,\, \varrho,L \nls >\nls 0.
\end{equation}
\begin{remark}\label{rmk:unitTorusFourierCoefficients}
    By rescaling,
    $$\alpha^{\ls t}_{\varrho,\ls L}(\vec{n})=\scalar{\mathrm{f}_{1;\,\vec{n}}}{\tfrac{L^{3/2}}{\norm{\Psi_{\!\nls\varrho, L}}[2]\!\nls}\,\Psi^{\ls t}_{\!\varrho,\ls L}(L\,\vec{\cdot}\ls )}[L^2(\T[3])].$$
    This means that these Fourier coefficients correspond to those associated with the normalised macroscopic order parameter rescaled on the unit torus.
\end{remark}
Additionally, the following lower bound holds:
\begin{equation}\label{eq:SumLowerBound}
    1=\norm{\alpha^{\ls t}_{\varrho,\ls L}}[\ell_2(\Z^3)]\leq \norm{\alpha^{\ls t}_{\varrho,\ls L}}[\ell_1(\Z^3)]=\tfrac{L^{3/2}}{\norm{\Psi_{\!\varrho, L}}[2]\!\nls}\,\norm{\Psi^{\ls t}_{\!\varrho,\ls L}}[\mathfrak{A}^0(\Lambda_L)].
\end{equation}
In the following, $\beta^{\ls t}_{\nls\varrho,\ls L}\!\in\nls \ell_\infty(\Z^3)$ denotes the quantity
\begin{equation}\label{def:autocorrelation}
    \beta^{\ls t}_{\nls\varrho,\ls L}(\vec{k})\vcentcolon=\sum_{\mathclap{\vec{m}\ls \in\,\Z^3}}\:\conj*{\alpha^{\ls t}_{\varrho,\ls L}(\vec{m})}\ls \alpha^{\ls t}_{\varrho,\ls L}(\vec{m}\nls +\nts\vec{k}),
\end{equation}
and it shall be referred to as the \emph{autocorrelation} of $\alpha^{\ls t}_{\varrho,\ls L}$.
\begin{remark}\label{rmk:autocorrelationDensityFT}
    The autocorrelation of $\alpha^{\ls t}_{\varrho,\ls L}$ is proportional to the Fourier transform of the density function of the condensate:
    \begin{align*}
        \beta^{\ls t}_{\nls\varrho,\ls L}(\vec{k})&=\sum_{\mathclap{\vec{m}\ls \in\,\Z^3}}\:\conj*{\alpha^{\ls t}_{\varrho,\ls L}(\vec{m})}\ls\alpha^{\ls t}_{\varrho,\ls L}(\vec{m}\nls +\vec{k})=\tfrac{1}{\norm{\Psi_{\!\nls\varrho, L}}[2]^2}\sum_{\mathclap{\vec{m}\ls \in\,\Z^3}}\: \scalar{\Psi^{\ls t}_{\!\varrho,\ls L}}{\mathrm{f}_{L;\,\vec{m}}}[2]\,\scalar{\mathrm{f}_{L;\,\vec{m}+\ts\vec{k}}}{\Psi^{\ls t}_{\!\varrho,\ls L}}[2]\\[-2.5pt]
        &=\tfrac{1}{\norm{\Psi_{\!\nls\varrho, L}}[2]^2}\!\integrate[\Lambda_L]{\abs{\Psi^{\ls t}_{\!\varrho,\ls L}(\vec{x})}^2\, e^{-\frac{2\pi\ls  i}{L} \mspace{2.25mu}\vec{k}\ls \cdot\,\vec{x}}; d\vec{x}}.
    \end{align*}
    From this identity, one can easily deduce the following identities for all $t\nls \geq\nls 0$ and $\varrho, L\nls >\nls 0$:
    \begin{enumerate}[label=\roman*), itemsep=4pt]
        \item $\beta^{\ls t}_{\nls\varrho,\ls L}(\vec{0})=1$;
        \item $\conj*{\beta^{\ls t}_{\nls\varrho,\ls L}(\vec{k})}=\beta^{\ls t}_{\nls\varrho,\ls L}(-\vec{k})$, for all $\vec{k}\in\Z^3$;
        \item $\norm{\beta^{\ls t}_{\nls\varrho,\ls L}}[\ell_\infty(\Z^3)] = 1$.
        \item $\norm{\beta^{\ls t}_{\nls\varrho,\ls L}}[\ell_2(\Z^3)]^2\nls =\frac{L^3}{\norm{\Psi_{\!\varrho, L}}[2]^4}\ls\norm{\Psi^{\ls t}_{\!\varrho,\ls L}}[4]^4\ls $.
    \end{enumerate}
\end{remark}
\begin{remark}
    The autocorrelation plays a crucial role in the discussion, as it explicitly appears in the nonlinearity.
    To make this transparent, compute
    \begin{align*}
        \big(V_L\!\ast\nls \abs{\Psi^{\ls t}_{\!\varrho,\ls L}}^2\big)\nls (\vec{x})\nls &=\! \integrate[\Lambda_L]{V_L(\vec{x}\nls -\nls \vec{y})\abs{\Psi^{\ls t}_{\!\varrho,\ls L}(\vec{y})}^2; d\vec{y}}\\
        &=\!\nls\integrate[\Lambda_L]{\frac{1}{L^3} \sum_{\mathclap{\vec{k}\ls \in\,\Z^3}}\,e^{i\ls \frac{2\pi}{L} \vec{k}\,\cdot\ls (\vec{x}-\vec{y})}\,\FT{V}_\infty\nls \big(\tfrac{2\pi}{L}\ls \vec{k}\big)\: \tfrac{\norm{\Psi_{\!\varrho, L}}[2]^2\!}{L^3} \,\sum_{\mathclap{\vec{m},\ls \vec{n}\ls \in\,\Z^3}}\, e^{-i\ls \frac{2\pi}{L} \vec{y}\,\cdot\ls (\vec{m}-\vec{n})}\,\conj*{\alpha^{\ls t}_{\varrho,\ls L}(\vec{m})}\ls \alpha^{\ls t}_{\varrho,\ls L}(\vec{n}); d\vec{y}}.
    \end{align*}
    The well-posedness for each fixed $\varrho,L\nls >\nls 0$ ensures that $\alpha^t_{\varrho,\ls L}\!\in\nls \ell_1(\Z^3)$, while the sequence $\big\{\FT{V}_\infty\nls\big(\frac{2\pi}{L}\ls\vec{k}\big)\!\big\}_{\vec{k}\ls\in\,\Z^3}$ is summable, owing to the decay~\eqref{eq:potentialDecay}.
    Thus, by Fubini's theorem
    \begin{equation*}
        \big(V_L\!\ast\nls \abs{\Psi^{\ls t}_{\!\varrho,\ls L}}^2\big)\nls (\vec{x})=\tfrac{\norm{\Psi_{\mspace{-3.75mu}\varrho, L}}[2]^2\!}{L^3}\,\sum_{\mathclap{\vec{k}\ls \in\,\Z^3}}\,e^{i\ls \frac{2\pi}{L} \vec{k}\,\cdot\,\vec{x}}\,\FT{V}_\infty\nls \big(\tfrac{2\pi}{L}\ls \vec{k}\big)\sum_{\mathclap{\vec{m},\ls \vec{n}\ls \in\,\Z^3}}\:\conj*{\alpha^{\ls t}_{\varrho,\ls L}(\vec{m})}\ls \alpha^{\ls t}_{\varrho,\ls L}(\vec{n})\nls \integrate[\Lambda_L]{\frac{e^{-i\ls \frac{2\pi}{L} \vec{y}\,\cdot\ls (\vec{m}-\vec{n}+\vec{k})}}{L^3}; d\vec{y}}.
    \end{equation*}
    Therefore,
    \begin{equation}\label{eq:nonlinearityFourierCoefficients}
        \big(V_L\!\ast\nls \abs{\Psi^{\ls t}_{\!\varrho,\ls L}}^2\big)\nls (\vec{x})=\tfrac{\norm{\Psi_{\mspace{-3.75mu}\varrho, L}}[2]^2\!}{L^3}\,\sum_{\mathclap{\vec{k}\ls \in\,\Z^3}}\, e^{i\ls \frac{2\pi}{L} \vec{k}\,\cdot\,\vec{x}}\,\FT{V}_\infty\nls \big(\tfrac{2\pi}{L}\ls \vec{k}\big)\ls \beta^{\ls t}_{\nls\varrho,\ls L}(\vec{k}).
    \end{equation}
\end{remark}
The class of solutions to the Hartree equation~\eqref{eq:HartreePDE} under investigation is sufficiently regular to work in momentum space.
\begin{prop}\label{th:HartreeInMomentaRepresentaion}
    Given $t\longmapsto\Psi^{\ls t}_{\!\varrho,\ls L}\!\in C^{\mspace{0.75mu}1\nls}\big(\mspace{0.75mu}[0,\infty),\ls \mathfrak{A}^0(\Lambda_L)\mspace{-0.75mu}\big)\mspace{-0.75mu}\cap C^{\ls 0\nts}\big(\mspace{0.75mu}[0,\infty),\ls  \mathfrak{A}^2(\Lambda_L)\mspace{-0.75mu}\big)$ solving the Hartree equation~\eqref{eq:HartreePDE}, the corresponding Fourier coefficients $\alpha^{\ls t}_{\varrho,\ls L}\!\in\nls \ell_1(\Z^3)$ defined by~\eqref{eq:decompositionBEC} fulfil
    \begin{equation}\label{eq:HartreeMomenta}
        \begin{dcases}
            i\ls \partial_t\ls \alpha^{\ls t}_{\varrho,\ls L}(\vec{n})\nls=\tfrac{4\pi^2\abs{\ls\vec{n}\ls}^2\!\nls }{L^2}\,\alpha^{\ls t}_{\varrho,\ls L}(\vec{n})+\tfrac{\norm{\Psi_{\!\varrho, L}}[2]^2}{\varrho L^3}\sum_{\mathclap{\vec{k}\ls \in\,\Z^3}}\ls\FT{V}_\infty\nls \big(\tfrac{2\pi}{L}\ls \vec{k}\big)\,\alpha^{\ls t}_{\varrho,\ls L}(\vec{n}\nls-\nls \vec{k})\ls \beta^{\ls t}_{\nls\varrho,\ls L}(\vec{k}),\qquad\vec{n}\in\Z^3,\\[-5pt]
            \alpha^{\ls 0}_{\varrho,\ls L}(\vec{n})\nls=\scalar{\mathrm{f}_{L;\:\vec{n}}}{\tfrac{\Psi_{\!\varrho,\ls L}}{\norm{\Psi_{\!\nls\varrho, L}}[2]\!}\ls}[2],
        \end{dcases}
    \end{equation}
    where $\beta^{\ls t}_{\nls\varrho,\ls L}\!\in\nls \ell_1(\Z^3)$ is the autocorrelation of $\alpha^{\ls t}_{\varrho,\ls L}$ introduced in~\eqref{def:autocorrelation}.
    Moreover, given the Hartree energy functional $\mathscr{E}_{\varrho,\ls L}$ introduced in~\eqref{def:HartreeFunctional}, one has
   \begin{equation}\label{eq:energyFourierCoefficients}
        \mathscr{E}_{\varrho,\ls L}[\Psi^{\ls t}_{\!\varrho,\ls L}]=\norm{\Psi_{\!\varrho,\ls L}}[2]^2\sum_{\mathclap{\vec{n}\ls \in\,\Z^3}}\:\left[\tfrac{4\pi^2\abs{\vec{n}}^2\!\nls }{L^2}\,\abs{\alpha^{\ls t}_{\varrho,\ls L}(\vec{n})}^2\nls +\tfrac{\norm{\Psi_{\!\varrho, L}}[2]^2}{2\ls\varrho L^3}\ls \FT{V}_\infty\big(\tfrac{2\pi}{L}\ls \vec{n}\big)\abs{\beta^{\ls t}_{\nls\varrho,\ls L}(\vec{n})}^2\right]\!.
    \end{equation}
    \begin{proof}
        The proof can be found in~\cite[Propositions 5.6, 5.7]{FeKo25}.

    \end{proof}
\end{prop}
\begin{remark}\label{rmk:uselessPotential}
    In this formulation of the Hartree equation, the role of the nonlinearity becomes manifest: even if the initial datum consists solely of low momenta, transfer to arbitrarily high momenta is permitted.
    The decay of the potential cannot play a significant role since it can suppress only transfer to momenta far above the macroscopic scale $L$.
    This means that the following upper bound is the effective key quantity to be controlled over time in the high-density thermodynamic limit (\cfr~\eqref{eq:nonlinearityFourierCoefficients}):
    \begin{equation}\label{eq:goalSumInequality}
        \limsup_{\varrho\to\infty}\limsup_{L\to\infty}\ls\tfrac{1}{\varrho}\ls\norm{V_L\!\ast\nls \abs{\Psi^{\ls t}_{\!\varrho,\ls L}}^2}[\infty]\leq \mathfrak{b}\ls\limsup_{\varrho\to\infty}\limsup_{L\to\infty}\,\norm{\beta^{\ls t}_{\nls\varrho,\ls L}}[\ell_1(\Z^3)].
    \end{equation}
\end{remark}
Before investigating the locally uniform-in-time control of the nonlinearity in the high-density thermodynamic limit, the following proposition summarises the main properties of the initial datum.
\begin{prop}\label{th:goodInitialDatum}
    The following implications hold true:
    \begin{enumerate}[label=\roman*), itemsep=5pt]
        \item taking account of Assumptions~\ref{ass:initialBEC} and~\ref{ass:tailCondition}, with\footnote{Observe that $W^{\ts 2,\ls\infty}\nts(\Lambda_L)\hookrightarrow \mathfrak{A}^0(\Lambda_L)\cap H^1(\Lambda_L)\hookrightarrow H^1(\Lambda_L)\cap C^{\ls 0\nts}(\Lambda_L)$.} $\Psi\!\nls\in\nts \mathfrak{A}^0(\T[3])\cap H^1(\T[3])$,
        \begin{enumerate}[topsep=2.5pt, itemsep=2.5pt]
            \item $\limsup\limits_{\varrho\to\infty}\limsup\limits_{L\to\infty}\, \tfrac{1}{\!\nls\sqrt{\varrho\ls}\ls}\norm{\Psi_{\!\varrho,\ls L}}[\mathfrak{A}^0(\Lambda_L)]\leq \norm{\Psi}[\mathfrak{A}^0(\T[3])];$
            \item $\lim\limits_{\varrho\to\infty}\limsup\limits_{L\to\infty}\,\norm*{\tfrac{L^{3/2}}{\norm{\Psi_{\!\varrho,\mspace{0.75mu} L}}[2]\!\nls}\,\Psi_{\!\varrho,\mspace{0.75mu} L}(\vec{\cdot})-\Psi\nls \big(\mspace{-0.75mu}\tfrac{\vec{\cdot}}{L}\mspace{-0.75mu}\big)\nls }[\mathfrak{A}^0(\Lambda_L)]\!=0;$
        \end{enumerate} 
        \item Assumptions~\ref{ass:tailCondition} and~\ref{ass:kineticTailCondition} imply
        \begin{itemize}
            \item[] $\limsup\limits_{\varrho\to\infty}\limsup\limits_{L\to\infty}\, \tfrac{1}{\!\nls\sqrt{\varrho\ls}\ls}\norm{\Psi_{\!\varrho,\ls L}}[\mathfrak{A}^2(\Lambda_L)]<\infty;$
        \end{itemize}
        \item as a consequence of Assumption~\ref{ass:initialBEC}, or Assumptions~\ref{ass:tailCondition} and~\ref{ass:kineticTailCondition}, one has
        \begin{itemize}
            \item[] $\lim\limits_{\varrho\to\infty}\limsup\limits_{L\to\infty}\,\frac{1}{\norm{\Psi_{\!\nls\varrho, L}}[2]\!\nls}\,\norm{\nabla\Psi_{\!\varrho,\ls L}}[2]=0.$
        \end{itemize}
    \end{enumerate}
    
    \begin{proof}
        Assumption~\ref{ass:initialBEC} can be equivalently rewritten in momentum space:
        \begin{equation}
            \lim_{\varrho\to\infty}\limsup_{L\to\infty} \,\sum_{\mathclap{\vec{n}\ls \in\,\Z^3}}\Big(1+\tfrac{4\pi^2\abs{\vec{n}}^2\!\nls}{L^2}\,\Big)\nls\abs*{\alpha^{\ls 0}_{\varrho,\ls L}(\vec{n})\nls -\FT{\Psi}_{\vec{n}}}^2\! =0.
        \end{equation}
        Set, for short, $\ls\overline{\nls S}^{\, 0}\nls\vcentcolon=\limsup\limits_{\varrho\to\infty}\limsup\limits_{L\to\infty}\,\norm{\alpha^{\ls 0}_{\nls \varrho,\ls L}}[\ell_1(\Z^3)]$, and observe that
        $$\norm{\Psi_{\!\varrho,\ls L}}[\mathfrak{A}^0(\Lambda_L)]\nls =\tfrac{\norm{\Psi_{\!\nls\varrho, L}}[2]\!\nls}{L^{3/2}} \,\sum_{\mathclap{\vec{n}\ls\in\,\Z^3}}\:\abs{\alpha^{\ls 0}_{\varrho,\ls L}(\vec{n})}.$$
        In particular, $\limsup\limits_{\varrho\to\infty}\limsup\limits_{L\to\infty}\,\frac{1}{\!\nls\sqrt{\varrho\ls}\ls}\norm{\Psi_{\!\varrho,\ls L}}[\mathfrak{A}^0(\Lambda_L)]\leq\ls\overline{\nls S}^{\, 0}\nls$.
        Then, for any $M>0$,
        \begin{align*}
            \overline{\nls S}^{\, 0}\!&\leq\limsup_{\varrho\to\infty}\limsup_{L\to\infty}\Bigg[\hs\sum_{\mathclap{\substack{\vec{m}\ls \in\,\Z^3 \ls :\\[1.5pt] \abs{\vec{m}}\leq M}}}\:\abs{\alpha^{\ls 0}_{\varrho,\ls L}(\vec{m})\nls -\FT{\Psi}_{\vec{m}}}\,+\sum_{\mathclap{\substack{\vec{m}\ls \in\,\Z^3 \ls :\\[1.5pt] \abs{\vec{m}}\leq M}}}\:\abs{\FT{\Psi}_{\vec{m}}}\,+\sum_{\mathclap{\substack{\vec{m}\ls \in\,\Z^3 \ls :\\[1.5pt] \abs{\vec{m}}>\ls  M}}}\:\abs{\alpha^{\ls 0}_{\varrho,\ls L}(\vec{m})}\Bigg]\\[-5pt]
            &\leq\sum_{\mathclap{\substack{\vec{m}\ls \in\,\Z^3 \ls :\\[1.5pt] \abs{\vec{m}}\leq M}}}\:\abs{\FT{\Psi}_{\vec{m}}}\,+\,\limsup_{\varrho\to\infty}\limsup_{L\to\infty}\Bigg[\ls\big\lvert\{\vec{m}\!\in\nls\Z^3 \,\big\vert\: \abs{\vec{m}}\nls\leq\nls M\}\big\rvert^{\frac{1}{2}}\norm{\alpha^{\ls 0}_{\varrho,\ls L}\!-\FT{\Psi}}[\ell_2(\Z^3)]+\sum_{\mathclap{\substack{\vec{m}\ls \in\,\Z^3 \ls :\\[1.5pt] \abs{\vec{m}}>\ls  M}}}\:\abs{\alpha^{\ls 0}_{\varrho,\ls L}(\vec{m})}\Bigg].
        \end{align*}
        In the previous step, a Cauchy--Schwarz inequality has been adopted.
        Hence, Assumption~\ref{ass:initialBEC} yields
        $$\overline{\nls S}^{\, 0}\!\leq \sum_{\mathclap{\substack{\vec{m}\ls \in\,\Z^3 \ls :\\[1.5pt] \abs{\vec{m}}\leq M}}}\:\abs{\FT{\Psi}_{\vec{m}}}\,+\,\limsup_{\varrho\to\infty}\limsup_{L\to\infty}\,\sum_{\mathclap{\substack{\vec{m}\ls \in\,\Z^3 \ls :\\[1.5pt] \abs{\vec{m}}>\ls  M}}}\:\abs{\alpha^{\ls 0}_{\varrho,\ls L}(\vec{m})}.$$
        By taking the limit $M\to\infty$ in the previous inequality, Assumption~\ref{ass:tailCondition} yields \textit{i)-(a)}:
        \begin{equation}
            \overline{\nls S}^{\, 0}\!\leq \norm{\FT{\Psi}}[\ell_1(\Z^3)]=\norm{\Psi}[\mathfrak{A}^0(\T[3])].
        \end{equation}
        The same argument can be used to strengthen the notion of convergence of Assumption~\ref{ass:initialBEC}:
        \begin{align*}
            \limsup_{\varrho\to\infty}&\limsup_{L\to\infty}\,\norm*{\tfrac{L^{3/2}}{\norm{\Psi_{\!\varrho,\mspace{0.75mu} L}}[2]\!\nls}\,\Psi_{\!\varrho,\mspace{0.75mu} L}(\vec{\cdot})-\Psi\nls \big(\mspace{-0.75mu}\tfrac{\vec{\cdot}}{L}\mspace{-0.75mu}\big)\nls }[\mathfrak{A}^0(\Lambda_L)]\!=\;\limsup_{\varrho\to\infty}\limsup_{L\to\infty}\,\sum_{\mathclap{\vec{n}\ls\in\,\Z^3}}\:\abs{\alpha^{\ls 0}_{\varrho,\ls L}(\vec{n}) -\FT{\Psi}_{\vec{n}}}\\
            \leq & \,\sum_{\mathclap{\substack{\vec{m}\ls \in\,\Z^3 \ls :\\[1.5pt] \abs{\vec{m}}>\ls M}}}\:\abs{\FT{\Psi}_{\vec{m}}}\,+\,\limsup_{\varrho\to\infty}\limsup_{L\to\infty}\Bigg[\ls\big\lvert\{\vec{m}\!\in\nls\Z^3 \,\big\vert\: \abs{\vec{m}}\nls\leq\nls M\}\big\rvert^{\frac{1}{2}}\norm{\alpha^{\ls 0}_{\varrho,\ls L}\!-\FT{\Psi}}[\ell_2(\Z^3)]+\sum_{\mathclap{\substack{\vec{m}\ls \in\,\Z^3 \ls :\\[1.5pt] \abs{\vec{m}}>\ls  M}}}\:\abs{\alpha^{\ls 0}_{\varrho,\ls L}(\vec{m})}\Bigg].
        \end{align*}
        Thus, \textit{i)-(b)} is proven by taking the limit $M\to\infty$:
        \begin{equation}
            \lim_{\varrho\to\infty}\limsup_{L\to\infty}\,\norm*{\tfrac{L^{3/2}}{\norm{\Psi_{\!\varrho,\mspace{0.75mu} L}}[2]\!\nls}\,\Psi_{\!\varrho,\mspace{0.75mu} L}(\vec{\cdot})-\Psi\nls \big(\mspace{-0.75mu}\tfrac{\vec{\cdot}}{L}\mspace{-0.75mu}\big)\nls }[\mathfrak{A}^0(\Lambda_L)]\!=0.
        \end{equation}
        Next, introduce the shortcut $\displaystyle\overline{T}^{\ls 0}\!\vcentcolon=\limsup\limits_{\varrho\to\infty}\limsup\limits_{L\to\infty}\,\sum\limits_{\mathclap{\vec{n}\ls\in\,\Z^3}}\tfrac{4\pi^2\abs{\vec{n}}^2\!\nls}{L^2}\,\abs{\alpha^{\ls 0}_{\varrho,\ls L}(\vec{n})}$.
        Note that
        $$\norm{\Delta\nts\Psi_{\!\varrho,\ls L}}[\mathfrak{A}^0(\Lambda_L)]=\tfrac{\norm{\Psi_{\!\nls\varrho, L}}[2]\!\nls}{L^{3/2}} \,\sum_{\mathclap{\vec{n}\ls\in\,\Z^3}}\tfrac{4\pi^2\abs{\vec{n}}^2\!\nls}{L^2}\,\abs{\alpha^{\ls 0}_{\varrho,\ls L}(\vec{n})}.$$
        Consequently, $\limsup\limits_{\varrho\to\infty}\limsup\limits_{L\to\infty}\,\frac{1}{\!\nls\sqrt{\varrho\ls}\ls}\norm{\Psi_{\!\varrho,\ls L}}[\mathfrak{A}^2(\Lambda_L)]\leq\ls\overline{\nls S}^{\, 0}\!+\ls\overline{T}^{\ls 0}\nls$.
        First, $\overline{\nls S}^{\, 0}$ needs to be finite only by means of Assumption~\ref{ass:tailCondition}: for all $M>0$
        \begin{align*}
            \overline{\nls S}^{\, 0}\!&\leq\limsup_{\varrho\to\infty}\limsup_{L\to\infty}\Bigg[\hs\sum_{\mathclap{\substack{\vec{m}\ls \in\,\Z^3 \ls :\\[1.5pt] \abs{\vec{m}}\leq M}}}\:\abs{\alpha^{\ls 0}_{\varrho,\ls L}(\vec{m})}\,+\sum_{\mathclap{\substack{\vec{m}\ls \in\,\Z^3 \ls :\\[1.5pt] \abs{\vec{m}}>\ls  M}}}\:\abs{\alpha^{\ls 0}_{\varrho,\ls L}(\vec{m})}\Bigg]\\
            &\leq\big\lvert\{\vec{m}\!\in\nls\Z^3 \,\big\vert\: \abs{\vec{m}}\nls\leq\nls M\}\big\rvert^{\frac{1}{2}}\nls+\,\limsup_{\varrho\to\infty}\limsup_{L\to\infty}\:\sum_{\mathclap{\substack{\vec{m}\ls \in\,\Z^3 \ls :\\[1.5pt] \abs{\vec{m}}>\ls  M}}}\:\abs{\alpha^{\ls 0}_{\varrho,\ls L}(\vec{m})}.
        \end{align*}
        Since $M$ is arbitrary, fix it sufficiently large to make the second term on the r.h.s. of the previous inequality as small as desired (by virtue of Assumption~\ref{ass:tailCondition}).
        This shows $\overline{\nls S}^{\, 0}\!<\infty$.
        Then, split $\overline{T}^{\ls 0}$ into three terms:
        \begin{align*}
            \overline{T}^{\ls 0}\!&=\limsup_{\varrho\to\infty}\limsup_{L\to\infty}\Bigg[\hs\sum_{\mathclap{\substack{\vec{m}\ls \in\,\Z^3 \ls :\\[1.5pt] \abs{\vec{m}}\leq M}}}\,\tfrac{4\pi^2\abs{\vec{m}}^2\!\nls }{L^2}\,\abs{\alpha^{\ls 0}_{\varrho,\ls L}(\vec{m})}\,+\,\sum_{\mathclap{\substack{\vec{m}\ls \in\,\Z^3 \ls :\\[1.5pt] M<\abs{\vec{m}}\leq \,c\ls L}}}\,\tfrac{4\pi^2\abs{\vec{m}}^2\!\nls }{L^2}\,\abs{\alpha^{\ls 0}_{\varrho,\ls L}(\vec{m})}\,+\,\sum_{\mathclap{\substack{\vec{m}\ls \in\,\Z^3 \ls :\\[1.5pt] \abs{\vec{m}}>\ls  c\ls L}}}\,\tfrac{4\pi^2\abs{\vec{m}}^2\!\nls }{L^2}\,\abs{\alpha^{\ls 0}_{\varrho,\ls L}(\vec{m})}\Bigg]\\[-5pt]
            &\leq\limsup_{\varrho\to\infty}\limsup_{L\to\infty}\Bigg[\ls\tfrac{4\pi^2 M^2\!\nls }{L^2}\,\norm{\alpha^{\ls 0}_{\varrho,\ls L}}[\ell_1(\Z^3)]\!+\,4\pi^2 c^2\,\sum_{\mathclap{\substack{\vec{m}\ls \in\,\Z^3 \ls :\\[1.5pt] M<\abs{\vec{m}}\leq \,c\ls L}}}\: \abs{\alpha^{\ls 0}_{\varrho,\ls L}(\vec{m})}\,+\,\sum_{\mathclap{\substack{\vec{m}\ls \in\,\Z^3 \ls :\\[1.5pt] \abs{\vec{m}}>\ls  c\ls L}}}\,\tfrac{4\pi^2\abs{\vec{m}}^2\!\nls }{L^2}\,\abs{\alpha^{\ls 0}_{\varrho,\ls L}(\vec{m})}\Bigg]\\
            &\leq\limsup_{\varrho\to\infty}\limsup_{L\to\infty}\Bigg[4\pi^2 c^2\,\sum_{\mathclap{\substack{\vec{m}\ls \in\,\Z^3 \ls :\\[1.5pt] \abs{\vec{m}}>\ls M}}}\: \abs{\alpha^{\ls 0}_{\varrho,\ls L}(\vec{m})}\,+\,\sum_{\mathclap{\substack{\vec{m}\ls \in\,\Z^3 \ls :\\[1.5pt] \abs{\vec{m}}>\ls  c\ls L}}}\,\tfrac{4\pi^2\abs{\vec{m}}^2\!\nls }{L^2}\,\abs{\alpha^{\ls 0}_{\varrho,\ls L}(\vec{m})}\Bigg].
        \end{align*}
        By taking $M\to\infty$, Assumption~\ref{ass:kineticTailCondition} entails the boundedness of $\overline{T}^{\ls 0}$, which in turn proves \textit{ii)}.\newline
        Finally, Assumptions~\ref{ass:tailCondition} and~\ref{ass:kineticTailCondition} force the kinetic energy per particle of the initial quasi-complete BEC to vanish in the iterated high-density thermodynamic limit.
        Indeed,
        \begin{align*}
            \tfrac{1}{\norm{\Psi_{\!\nls\varrho, L}}[2]\!\nls}\,\norm{\nabla\Psi_{\!\varrho,\ls L}}[2]&=\sum_{\mathclap{\vec{m}\ls \in\,\Z^3}}\:\tfrac{4\pi^2\abs{\vec{m}}^2\!\nls }{L^2} \,\abs{\alpha^{\ls 0}_{\varrho,\ls L}(\vec{m})}^2=\;\sum_{\mathclap{\substack{\vec{m}\ls \in\,\Z^3 \ls :\\[1.5pt] \abs{\vec{m}}\leq M}}}\: \tfrac{4\pi^2\abs{\vec{m}}^2\!\nls }{L^2} \,\abs{\alpha^{\ls 0}_{\varrho,\ls L}(\vec{m})}^2+\,\sum_{\mathclap{\substack{\vec{m}\ls \in\,\Z^3 \ls :\\[1.5pt] \abs{\vec{m}}>\ls  M}}}\:\tfrac{4\pi^2\abs{\vec{m}}^2\!\nls }{L^2} \,\abs{\alpha^{\ls 0}_{\varrho,\ls L}(\vec{m})}^2\\
            &\leq \tfrac{4\pi^2 M^2\!\nls }{L^2} +\max_{\vec{n}\ls \in\,\Z^3}\nls \left\{\tfrac{4\pi^2\abs{\vec{n}}^2\!\nls }{L^2} \,\abs{\alpha^{\ls 0}_{\varrho,\ls L}(\vec{n})}\right\}\,\sum_{\mathclap{\substack{\vec{m}\ls \in\,\Z^3 \ls :\\[1.5pt] \abs{\vec{m}}>\ls  M}}}\:\abs{\alpha^{\ls 0}_{\varrho,\ls L}(\vec{m})}.
        \end{align*}
        In the first term of the previous step, the normalisation $\norm{\alpha^{\ls t}_{\varrho,\ls L}}[\ell_2(\Z^3)]=1$ has been used.
        Due to $\overline{T}^{\ls 0}\!<\infty$, the sequence $\big\{\tfrac{\abs{\vec{n}}^2\!\nls }{L^2} \,\abs{\alpha^{\ls 0}_{\varrho,\ls L}(\vec{n})}\big\}_{\vec{n}\ls \in\,\Z^3}$ is bounded in the iterated limit.
        Hence,
        $$\limsup_{\varrho\to\infty}\limsup_{L\to\infty}\,\tfrac{1}{\norm{\Psi_{\!\nls\varrho, L}}[2]\!\nls}\,\norm{\nabla\Psi_{\!\varrho,\ls L}}[2]\ls\leq\, \overline{T}^{\ls 0}\limsup_{\varrho\to\infty}\limsup_{L\to\infty}\;\sum_{\mathclap{\substack{\vec{m}\ls \in\,\Z^3 \ls :\\[1.5pt] \abs{\vec{m}}>\ls  M}}}\:\abs{\alpha^{\ls 0}_{\varrho,\ls L}(\vec{m})},$$
        and \textit{iii)} is consequently shown.
        Alternatively, the sole Assumption~\ref{ass:initialBEC} yields the same result, since
        \begin{align*}
            \sum_{\mathclap{\vec{m}\ls \in\,\Z^3}}\:\tfrac{4\pi^2\abs{\vec{m}}^2\!\nls }{L^2} \,\abs{\alpha^{\ls 0}_{\varrho,\ls L}(\vec{m})}^2\leq\tfrac{2}{L^2}\norm{\nabla\Psi}[L^2(\T[3])]^2+2\sum_{\mathclap{\vec{n}\ls \in\,\Z^3}}\Big(1+\tfrac{4\pi^2\abs{\vec{n}}^2\!\nls}{L^2}\,\Big)\nls\abs*{\alpha^{\ls 0}_{\varrho,\ls L}(\vec{n})\nls -\FT{\Psi}_{\vec{n}}}^2\!,
        \end{align*}
        and the r.h.s. vanishes in the iterated limit.

    \end{proof}
\end{prop}

\subsection{Locally Uniform-in-Time Control of the Nonlinearity}

The aim is to show that the Hartree equation can be simplified by considering its limiting macroscopic version, and that all the relevant quantities associated with the actual Hartree evolution converge to those associated with this simplified equation in the iterated high-density thermodynamic limit.
Accordingly, the macroscopic counterpart of the evolution is presented first.
\begin{lemma}\label{th:globalWPlimitSolution}
    Let $b>0$ and take into account the nonlinear ODE
    \begin{equation*}
    \begin{dcases}
        i\ls \tfrac{d}{d\ts t} \Phi^{\ls t}\nls =b\ls\abs{\Phi^{\ls t}}^2\ls\Phi^{\ls t},\qquad\text{in }\,\T[3],\\
        \Phi^{\ls 0}\nls =\Psi\in H^1(\T[3])\cap L^\infty(\T[3]).
    \end{dcases}
    \end{equation*}
    Then, there exists a unique solution $t\longmapsto \Psi^{\ls t} \nls\in C^{\ts\infty\nts}\big([0,\infty),\, H^1(\T[3])\cap L^\infty(\T[3])\nls\big)$.
    More precisely,
    $$\Psi^{\ls t}\nls =e^{-i\ls\mathfrak{b}\ls\abs{\Psi}^2\ls t}\,\Psi.$$
    \begin{proof}
        To show uniqueness, note that
        \begin{align*}
            \tfrac{d}{d\ts t} \abs{\Phi^{\ls t}}^2=2\ls\Re\big(\conj{\Phi}^{\ls t}\tfrac{d}{d\ts t} \Phi^{\ls t}\big)=2\ls\Re\big(\!-\!i\ls b\ls \abs{\Phi^{\ls t}}^4\big)=0.
        \end{align*}
        Hence, $\abs{\Phi^{\ls t}}=\abs{\Phi^{\ls 0}}$ for all $t\geq 0$.
        This means that the first-order nonlinear ODE under consideration is actually linear, and $\Psi^{\ls t}$ is manifestly the only solution.\newline
        To prove global well-posedness, $\Psi^{\ls t}$ must be verified to preserve regularity.
        To this end, it is helpful to observe that the Banach space $(B, \norm{\ls\cdot\ls}[B])\vcentcolon=\big(H^1(\T[3])\cap L^\infty(\T[3]),\, \norm{\ls\cdot\ls}[H^1(\T[3])]\nls+\norm{\ls\cdot\ls}[L^\infty(\T[3])]\big)$ endowed with the pointwise product is a Banach algebra.
        For all $\Phi_1,\Phi_2\in B$
        \begin{gather}
            \norm{\Phi_1 \Phi_2}[B]\nls \leq\norm{\Phi_1}[L^\infty(\T[3])]\norm{\Phi_2}[L^\infty(\T[3])]\nls +\norm{\Phi_2}[L^\infty(\T[3])]\norm{\Phi_1}[H^1(\T[3])]\nls +\norm{\Phi_1}[L^\infty(\T[3])]\norm{\Phi_2}[H^1(\T[3])]\nonumber\\
            \implies\norm{\Phi_1 \Phi_2}[B]\nls\leq \norm{\Phi_1}[B]\norm{\Phi_2}[B].\label{eq:A0H1algebra}
        \end{gather}
        This means that
        \begin{equation*}
            \norm{\Psi^{\ls t}}[B]\leq \,\sum_{\mathclap{k\ls\in\,\No}}\: \frac{(b\ls t)^k\!\nls}{k!} \,\norm{\Psi}[B]^{2k+1}=e^{b\ls\norm{\Psi}[B]^2\ls t}\,\norm{\Psi}[B].
        \end{equation*}
        Analogously,
        $$\norm*{\tfrac{d^{\ts n}\!\nls}{d\ts t^n\!\nls}\ls \Psi^{\ls t}}[B]\leq b^n\ls e^{b\ls\norm{\Psi}[B]^2\ls t}\,\norm{\Psi}[B]^{2n+1}.$$
        This implies
        \begin{equation}
            \sup_{t\ls\in\ls [0,\, T]}\nls\norm*{\tfrac{d^{\ts n}\!\nls}{d\ts t^n\!\nls}\ls \Psi^{\ls t}}[B]<\infty,\qquad \forall T >0,\, n\in\No.
        \end{equation}
        In other words, $t\longmapsto \Psi^{\ls t} \nls\in C^{\ts\infty\nts}\big([0,\infty),\, B\nls\big)$, that proves the result.

    \end{proof}
\end{lemma}
\begin{remark}\label{rmk:macroscopicDynamicsOnBanachAlgebras}
    The global well-posedness discussed in Lemma~\ref{th:globalWPlimitSolution} holds for the more regular class $\mathfrak{A}^0(\T[3])\cap H^1(\T[3])$ as well, since inequality~\eqref{eq:A0H1algebra} is still valid in light of Proposition~\ref{th:WienerBanachAlgebra} and the continuous embedding $\mathfrak{A}^0(\T[3])\hookrightarrow L^\infty(\T[3])$.\newline
    The same holds if the initial datum $\Psi$ lies in any Banach space of functions $(B, \norm{\ls\cdot\ls}[B])$ that is a Banach algebra under pointwise multiplication: given $\norm{\Phi_1\Phi_2}[B]\leq c_B\ts\norm{\Phi_1}[B]\norm{\Phi_2}[B]$, for all $\Phi_1,\Phi_2\in B$, one has $$\norm*{\tfrac{d^{\ts n}\!\nls}{d\ts t^n\!\nls}\ls \Psi^{\ls t}}[B]\leq c_B^{2n} \ls b^n\ls e^{c_B^2\ls b\ls\norm{\Psi}[B]^2\ls t}\,\norm{\Psi}[B]^{2n+1}.$$
\end{remark}
Considering any $\Psi^{\ls 0}\!\in\nts\mathfrak{A}^0(\Lambda_L)$ as the initial datum of the nonlinear ODE of Lemma~\ref{th:globalWPlimitSolution}, one has $\abs{\Psi^{\ls t}}=\abs{\Psi^{\ls 0}}$ for all $t\geq 0$.
In particular, from Assumption~\ref{ass:initialBEC} and Remark~\ref{rmk:unitTorusFourierCoefficients}
\begin{gather*}
    \alpha^{\ls t}(\vec{n})=\!\integrate[\T[3]]{\Psi^{\ls t}(\vec{y})\, e^{-2\pi\ls i\ls\ts\vec{n}\ls\cdot\ls\vec{y}}; d\vec{y}},\\[-2.5pt]
    \beta^{\ls t}(\vec{k})=\!\integrate[\T[3]]{\abs{\Psi^{\ls t}(\vec{y})}^2\ls e^{-2\pi\ls i\ls\ts\vec{k}\ls\cdot\ls\vec{y}}; d\vec{y}}=\beta^{\ls 0}(\vec{k}).
\end{gather*}
Therefore, for all $t\geq 0$
\begin{align*}
    \norm{\beta^{\ls t}_{\nls \varrho,\ls L}}[\ell_1(\Z^3)]\leq\norm{\beta^{\ls t}_{\nls \varrho,\ls L}\nls -\beta^{\ls t}}[\ell_1(\Z^3)]\nls +\norm{\beta^{\ls t}}[\ell_1(\Z^3)]=\norm{\beta^{\ls t}_{\nls \varrho,\ls L}\nls -\beta^{\ls 0}}[\ell_1(\Z^3)]\nls +\norm{\beta^{\ls 0}}[\ell_1(\Z^3)].
\end{align*}
Thus, a straightforward control is provided
\begin{equation}\label{eq:betaLimitBoundedUniformlyOnCompacts}
    \limsup_{\varrho\to\infty}\limsup_{L\to\infty}\nls\sup_{t\ls\in\ts [0,T]}\norm{\beta^{\ls t}_{\nls \varrho,\ls L}}[\ell_1(\Z^3)]\leq\norm{\beta^{\ls 0}}[\ell_1(\Z^3)]\nls + \limsup_{\varrho\to\infty}\limsup_{L\to\infty}\nls\sup_{t\ls\in\ts [0,T]}\norm{\beta^{\ls t}_{\nls \varrho,\ls L}\nls -\beta^{\ls 0}}[\ell_1(\Z^3)],
\end{equation}
for any $T>0$.
Additionally, one has
\begin{align*}
    \norm{\beta^{\ls t}_{\nls\varrho,\ls L}-\beta^{\ls t}}[\ell_1(\Z^3)]=&\,\sum_{\mathclap{\vec{k}\ls\in\,\Z^3}}\:\abs*{\Ls\sum_{\mathclap{\vec{m}\ls\in\,\Z^3}}\:\conj*{\alpha^{\ls t}_{\varrho,\ls L}(\vec{m})}\ls\alpha^{\ls t}_{\varrho,\ls L}(\vec{m}\nls +\nts\vec{k})\nls -\conj*{\alpha^{\ls t}(\vec{m})}\ls\alpha^{\ls t}(\vec{m}\nls+\nts\vec{k})}\\
    \leq &\,\sum_{\mathclap{\vec{k}\ls\in\,\Z^3}}\hs\sum_{\mathclap{\vec{m}\ls\in\,\Z^3}}\:\abs{\alpha^{\ls t}_{\varrho,\ls L}(\vec{m})}\ls\abs*{\alpha^{\ls t}_{\varrho,\ls L}(\vec{m}\nls +\nts\vec{k})\nls -\alpha^{\ls t}(\vec{m}\nls+\nts\vec{k})}+\\
    &+\sum_{\mathclap{\vec{k}\ls\in\,\Z^3}}\hs\sum_{\mathclap{\vec{m}\ls\in\,\Z^3}}\:\abs*{\alpha^{\ls t}_{\varrho,\ls L}(\vec{m})\nls -\alpha^{\ls t}(\vec{m})}\ls\abs{\alpha^{\ls t}(\vec{m}\nls+\nts\vec{k})}\\
    =&\,\Big(\norm{\alpha^{\ls t}_{\varrho,\ls L}}[\ell_1(\Z^3)]\nls+\norm{\alpha^{\ls t}}[\ell_1(\Z^3)]\nls\Big)\nls\norm*{\alpha^{\ls t}_{\varrho,\ls L}\nls -\alpha^{\ls t}}[\ell_1(\Z^3)]\\
    \leq &\,\Big(\norm{\alpha^{\ls t}_{\varrho,\ls L}\nls-\alpha^{\ls t}}[\ell_1(\Z^3)]\nls+2\ls\norm{\alpha^{\ls t}}[\ell_1(\Z^3)]\nls\Big)\nls\norm*{\alpha^{\ls t}_{\varrho,\ls L}\nls -\alpha^{\ls t}}[\ell_1(\Z^3)]\\
    \leq &\,\Big(\norm{\alpha^{\ls t}_{\varrho,\ls L}\nls-\alpha^{\ls t}}[\ell_1(\Z^3)]\nls+2\ls e^{\mathfrak{b}\ls t\,\norm{\Psi}[\mathfrak{A}^0(\T[3])]^2}\norm{\Psi}[\mathfrak{A}^0(\T[3])]\nls\Big)\nls\norm*{\alpha^{\ls t}_{\varrho,\ls L}\nls -\alpha^{\ls t}}[\ell_1(\Z^3)]\nls .
\end{align*}
This means that the l.h.s. of~\eqref{eq:betaLimitBoundedUniformlyOnCompacts} is proven to be finite as soon as one shows
$$\lim_{\varrho\to\infty}\limsup_{L\to\infty}\nls\sup_{t\ls\in\ts [0,T]}\nls\norm*{\alpha^{\ls t}_{\varrho,\ls L}\nls -\alpha^{\ls t}}[\ell_1(\Z^3)]=0,$$
or, equivalently,
$$\lim_{\varrho\to\infty}\limsup_{L\to\infty}\nls\sup_{t\ls\in\ts [0,T]}\nls\norm*{\tfrac{L^{3/2}}{\norm{\Psi_{\!\varrho,\mspace{0.75mu} L}}[2]\!\nls}\,\Psi^{\ls t}_{\!\varrho,\mspace{0.75mu} L}(\vec{\cdot})-\Psi^{\ls t}\nls \big(\mspace{-0.75mu}\tfrac{\vec{\cdot}}{L}\mspace{-0.75mu}\big)\nls }[\mathfrak{A}^0(\Lambda_L)]\!=0.$$
Therefore, next it will be shown that the solution $\Psi^{\ls t}_{\!\varrho,\ls L}$ to the Hartree equation~\eqref{eq:HartreePDE} converges towards the solution to the nonlinear ODE discussed in Lemma~\ref{th:globalWPlimitSolution} with $b=\FT{V}_\infty(\vec{0})$, whenever the initial datum converges accordingly.
\begin{lemma}\label{th:convergenceOfSolutions}
    Let $\Psi^{\ls t}_{\!\varrho,\ls L}$ be the solution to the Hartree equation~\eqref{eq:HartreePDE} with initial datum $\Psi_{\!\varrho,\ls L}\!\in\nts\mathfrak{A}^2(\Lambda_L)$ satisfying
    $$\lim_{\varrho\to\infty}\limsup_{L\to\infty} \abs*{1-\tfrac{\norm{\Psi_{\!\varrho, L}}[2]^2\!\nls}{\varrho  L^3}\,}=0.$$
    Assuming that there exists $\Psi\nls\in\nts\mathfrak{A}^0(\T[3])$ s.t. $\norm{\Psi}[L^2(\T[3])]=1$ and
    $$\lim_{\varrho\to\infty}\limsup_{L\to\infty}\norm*{\tfrac{L^{3/2}}{\norm{\Psi_{\!\varrho,\mspace{0.75mu} L}}[2]\!\nls}\,\Psi_{\!\varrho,\mspace{0.75mu} L}(\vec{\cdot})-\Psi\nls \big(\mspace{-0.75mu}\tfrac{\vec{\cdot}}{L}\mspace{-0.75mu}\big)\nls }[\mathfrak{A}^0(\Lambda_L)]\!=0,$$
    one obtains
    $$\lim_{\varrho\to\infty}\limsup_{L\to\infty}\nls\sup_{t\ls\in\ts [0,T]}\nls\norm*{\tfrac{L^{3/2}}{\norm{\Psi_{\!\varrho,\mspace{0.75mu} L}}[2]\!\nls}\,\Psi^{\ls t}_{\!\varrho,\mspace{0.75mu} L}(\vec{\cdot})-\Psi^{\ls t}\nls \big(\mspace{-0.75mu}\tfrac{\vec{\cdot}}{L}\mspace{-0.75mu}\big)\nls }[\mathfrak{A}^0(\Lambda_L)]\!=0,\qquad\forall T>0,$$
    where $\Psi^{\ls t}=e^{-i\ls\mathfrak{b}\ls\abs{\Psi}^2\ls t}\,\Psi\in\mathfrak{A}^0(\T[3])$, with $\mathfrak{b}=\FT{V}_\infty(\vec{0})$.
    \begin{remark}
        Assumptions~\ref{ass:initialBEC},~\ref{ass:tailCondition}, and~\ref{ass:kineticTailCondition} meet the hypothesis of Lemma~\ref{th:convergenceOfSolutions}, according to Proposition~\ref{th:goodInitialDatum}.
    \end{remark}
    \begin{proof}[Proof of Lemma~\ref{th:convergenceOfSolutions}]
        One can verify that the Duhamel formula associated with equation~\eqref{eq:HartreeMomenta} is
        \begin{equation}\label{eq:DuhamelFourierCoefficients}
            \alpha^{\ls t}_{\varrho,\ls L}(\vec{n})=e^{-i \ls \frac{4\pi^2\abs{\vec{n}}^2\!\nls }{L^2}\,t}\,\alpha^{\ls 0}_{\varrho,\ls L}(\vec{n})-i\ls\tfrac{\norm{\Psi_{\!\varrho, L}}[2]^2\nls}{\varrho L^3}\!\integrate[0;t]{e^{-i\ls \frac{4\pi^2\abs{\vec{n}}^2\!\nls }{L^2}\ls (t-s)}\sum_{\mathclap{\vec{k}\ls \in\,\Z^3}}\:\alpha^{\ls s}_{\varrho,\ls L}(\vec{n}\nls -\nls \vec{k})\,\FT{V}_\infty\nls \big(\tfrac{2\pi}{L}\ls \vec{k}\big)\ls \beta^{\ls s}_{\nls\varrho,\ls L}(\vec{k}); ds}.
        \end{equation}
        On the other hand,
        \begin{align*}
            \alpha^{\ls t}(\vec{n})&=\alpha^{\ls 0}(\vec{n})-i\ls\mathfrak{b}\!\integrate[0;t]{\nLs\integrate[\T[3]]{\Psi^{\ls s}(\vec{y})\ls\abs{\Psi^{\ls s}(\vec{y})}^2\, e^{-2\pi\ls i\ls\ts\vec{n}\ls\cdot\ls\vec{y}}; d\vec{y}}; ds}\\
            &=\alpha^{\ls 0}(\vec{n})-i\ls\mathfrak{b}\!\integrate[0;t]{\sum_{\mathclap{\vec{m},\ls\vec{k}\ls\in\,\Z^3}}\:\alpha^{\ls s}(\vec{m})\,\conj*{\alpha}^{\ls s}(\vec{k})\ls\alpha^{\ls s}(\vec{k}\nts +\nts\vec{n}\nls -\nls\vec{m}); ds},
        \end{align*}
        since
        $$\Psi^{\ls t}(\vec{y})=\sum_{\mathclap{\vec{m}\ls\in\,\Z^3}}\:\alpha^{\ls t}(\vec{m}) \, e^{2\pi\ls i\ls\ts\vec{m}\ls\cdot\ls\vec{y}}.$$
        Therefore,
        \begin{equation}\label{eq:NLSDuhamelFCoefficients}
            \alpha^{\ls t}(\vec{n})=\alpha^{\ls 0}(\vec{n})-i\ls\mathfrak{b}\!\integrate[0;t]{\sum_{\mathclap{\vec{m}\ls\in\,\Z^3}}\: \alpha^{\ls s}(\vec{n}\nls-\nls\vec{m})\,\beta^{\ls s}(\vec{m}); ds}.
        \end{equation}
        By subtracting,
        \begin{align*}
            \alpha^{\ls t}_{\varrho,\ls L}(\vec{n})\nls-\alpha^{\ls t}(\vec{n})=\qquad &\nqquad\, e^{-i \ls \frac{4\pi^2\abs{\vec{n}}^2\!\nls }{L^2}\,t}\Big(\alpha^{\ls 0}_{\varrho,\ls L}(\vec{n})\nls-\alpha^{\ls 0}(\vec{n})\nls\Big)+\Big(e^{-i \ls \frac{4\pi^2\abs{\vec{n}}^2\!\nls }{L^2}\,t}\!-\nls 1\Big)\ls\alpha^{\ls 0}(\vec{n})+\\[2.5pt]
            -i\ls\mathfrak{b}\!&\integrate[0;t]{\Big[e^{-i \ls \frac{4\pi^2\abs{\vec{n}}^2\!\nls }{L^2}\,(t-s)}\!-\nls 1\Big]\,\sum_{\mathclap{\vec{k}\ls\in\,\Z^3}}\: \alpha^{\ls s}(\vec{n}\nls-\nls\vec{k})\,\beta^{\ls s}(\vec{k}); ds}+\\[-2.5pt]
            -i\ls\tfrac{\norm{\Psi_{\!\varrho, L}}[2]^2\nls}{\varrho L^3}\!&\integrate[0;t]{e^{-i \ls \frac{4\pi^2\abs{\vec{n}}^2\!\nls }{L^2}\,(t-s)} \sum_{\mathclap{\vec{k}\ls \in\,\Z^3}}\:\FT{V}_\infty\nls \big(\tfrac{2\pi}{L}\ls \vec{k}\big)\Big[\alpha^{\ls s}_{\varrho,\ls L}(\vec{n}\nls -\nls \vec{k})\, \beta^{\ls s}_{\nls\varrho,\ls L}(\vec{k})-\alpha^{\ls s}(\vec{n}\nls -\nls \vec{k})\, \beta^{\ls s}(\vec{k})\Big]; ds}+\\
            -i\!&\integrate[0;t]{e^{-i \ls \frac{4\pi^2\abs{\vec{n}}^2\!\nls }{L^2}\,(t-s)} \sum_{\mathclap{\vec{k}\ls \in\,\Z^3}}\:\Big[\tfrac{\vphantom{|_{p_1}}\norm{\Psi_{\!\varrho, L}}[2]^2\nls}{\varrho L^3}\,\FT{V}_\infty\nls \big(\tfrac{2\pi}{L}\ls \vec{k}\big)\nls-\mathfrak{b}\Big]\alpha^{\ls s}(\vec{n}\nls -\nls \vec{k})\, \beta^{\ls s}(\vec{k}); ds}.
        \end{align*}
        By taking the $\ell_1$-norm,
        \begin{align*}
            \norm{\alpha^{\ls t}_{\varrho,\ls L}\!-\nls\alpha^{\ls t}}[\ell_1(\Z^3)]\leq\qquad &\nqquad\: \norm{\alpha^{\ls 0}_{\varrho,\ls L}\!-\nls\alpha^{\ls 0}}[\ell_1(\Z^3)]+\sum_{\mathclap{\vec{n}\ls\in\,\Z^3}}\;\abs*{\,e^{-i \ls \frac{4\pi^2\abs{\vec{n}}^2\!\nls }{L^2}\,t}\!-\nls 1}\abs{\alpha^{\ls 0}(\vec{n})}\ls +\\[-2.5pt]
            +\ls\mathfrak{b}\!&\integrate[0;t]{\sum_{\mathclap{\vec{n}\ls\in\,\Z^3}}\;\abs*{\,e^{-i \ls \frac{4\pi^2\abs{\vec{n}}^2\!\nls }{L^2}\,(t-s)}\!-\nls 1}\abs*{\Ls\sum_{\mathclap{\vec{k}\ls\in\,\Z^3}}\: \alpha^{\ls s}(\vec{n}\nls-\nls\vec{k})\,\beta^{\ls 0}(\vec{k})}; ds}+\\
            +\mathfrak{b}\,\tfrac{\vphantom{|_{p_1}}\norm{\Psi_{\!\varrho, L}}[2]^2\nls}{\varrho L^3}\!&\integrate[0;t]{ \sum_{\mathclap{\vec{k}\ls \in\,\Z^3}}\:\Big[\norm{\alpha^{\ls s}_{\varrho,\ls L}\!-\nls\alpha^{\ls s}}[\ell_1(\Z^3)] \abs{\beta^{\ls s}_{\nls\varrho,\ls L}(\vec{k})}+\norm{\alpha^{\ls s}}[\ell_1(\Z^3)]\abs{\beta^{\ls s}_{\nls\varrho,\ls L}(\vec{k})-\beta^{\ls s}(\vec{k})}\Big]; ds}+\\[-2.5pt]
            +&\sum_{\mathclap{\vec{k}\ls \in\,\Z^3}}\:\abs*{\tfrac{\vphantom{|_{p_1}}\norm{\Psi_{\!\varrho, L}}[2]^2\nls}{\varrho L^3}\,\FT{V}_\infty\nls \big(\tfrac{2\pi}{L}\ls \vec{k}\big)\nls-\mathfrak{b}}\abs{\beta^{\ls 0}(\vec{k})}\nls\integrate[0;t]{\norm{\alpha^{\ls s}}[\ell_1(\Z^3)]; ds}.
        \end{align*}
        \hide{In particular, 
        \begin{equation}
            \sum_{\mathclap{\vec{n}\ls\in\,\Z^3}}\;\abs*{\,e^{-i \ls \frac{4\pi^2\abs{\vec{n}}^2\!\nls }{L^2}\,(t-s)}\!-\nls 1}\abs*{\Ls\sum_{\mathclap{\vec{k}\ls\in\,\Z^3}}\: \alpha^{\ls s}(\vec{n}\nls-\nls\vec{k})\,\beta^{\ls s}(\vec{k})}=\norm*{\Big(e^{-i\ls \frac{\Delta}{L^2}(t-s)}\!-\nls 1\Big) \Psi^{\ls s}\ls\abs{\Psi}^2}[\mathfrak{A}^0(\T[3])]\!.
        \end{equation}
        }
        By taking into account the inequality
        $$\norm{\beta^{\ls t}_{\nls\varrho,\ls L}\!-\nls\beta^{\ls t}}[\ell_1(\Z^3)]\leq \Big(\norm{\alpha^{\ls t}_{\varrho,\ls L}}[\ell_1(\Z^3)]\nls+\norm{\alpha^{\ls t}}[\ell_1(\Z^3)]\nls\Big)\nls\norm*{\alpha^{\ls t}_{\varrho,\ls L}\nls\nts -\nts\alpha^{\ls t}}[\ell_1(\Z^3)],$$
        one gets
        \begin{align*}
            \norm{\alpha^{\ls t}_{\varrho,\ls L}\!-\nls\alpha^{\ls t}}[\ell_1(\Z^3)]\leq\qquad &\nqquad\: \norm{\alpha^{\ls 0}_{\varrho,\ls L}\!-\nls\alpha^{\ls 0}}[\ell_1(\Z^3)]+2\sum_{\mathclap{\vec{n}\ls\in\,\Z^3}}\;\max_{s\ls\in\ls[0,\ls t]}\abs*{\ls\sin\!\big(\tfrac{2\pi^2\ts s}{L^2}\,\abs{\vec{n}}^2\big)\nts}\abs{\alpha^{\ls 0}(\vec{n})} \ls +\\[-5pt]
            +2\mathfrak{b}\ls t\nls\max_{s\ls\in\ls [0,t]}\,&\sum_{\mathclap{\vec{n}\ls\in\,\Z^3}}\;\max_{s'\ts\in\ls [0,\ls t]}\abs*{\ls\sin\!\big(\tfrac{2\pi^2\ts s'}{L^2}\,\abs{\vec{n}}^2\big)\nts}\abs*{\Ls\sum_{\mathclap{\vec{k}\ls\in\,\Z^3}}\: \alpha^{\ls s}(\vec{n}\nls-\nls\vec{k})\,\beta^{\ls 0}(\vec{k})}+\\[1.25pt]
            +\mathfrak{b}\,\tfrac{\vphantom{|_{p_1}}\norm{\Psi_{\!\varrho, L}}[2]^2\nls}{\varrho L^3}\!&\integrate[0;t]{ \Big( \norm{\alpha^{\ls s}_{\varrho,\ls L}}[\ell_1(\Z^3)]^2\nls+\norm{\alpha^{\ls s}}[\ell_1(\Z^3)]\norm{\alpha^{\ls s}_{\varrho,\ls L}}[\ell_1(\Z^3)]\nls+\norm{\alpha^{\ls s}}[\ell_1(\Z^3)]^2\Big)\ls\norm{\alpha^{\ls s}_{\varrho,\ls L}\!-\nls\alpha^{\ls s}}[\ell_1(\Z^3)]; ds}+\\[5pt]
            +&\tfrac{1}{\mathfrak{b}}\ls\norm{\Psi}[\mathfrak{A}^0(\T[3])]^{-1}\Big(e^{\mathfrak{b}\ls t\ls\norm{\Psi}[\mathfrak{A}^0(\T[3])]^2}\!-\nls 1\Big)\sum_{\mathclap{\vec{k}\ls \in\,\Z^3}}\:\abs*{\tfrac{\vphantom{|_{p_1}}\norm{\Psi_{\!\varrho, L}}[2]^2\nls}{\varrho L^3}\,\FT{V}_\infty\nls \big(\tfrac{2\pi}{L}\ls \vec{k}\big)\nls-\mathfrak{b}}\abs{\beta^{\ls 0}(\vec{k})}\\[-5pt]
            =\vcentcolon &\;\varepsilon_{\varrho,\ls L}(t)+\integrate[0;t]{f_{\varrho, L}(s)\ls\norm{\alpha^{\ls s}_{\varrho,\ls L}\!-\nls\alpha^{\ls s}}[\ell_1(\Z^3)]; ds}.
        \end{align*}
        Since $t\longmapsto\varepsilon_{\varrho,\ls L}(t)$ is nondecreasing, Gr\"onwall's inequality reads
        \begin{equation}\label{eq:crucialGronwall}
            \norm{\alpha^{\ls t}_{\varrho,\ls L}\!-\nls\alpha^{\ls t}}[\ell_1(\Z^3)]\leq \varepsilon_{\varrho,\ls L}(t) \ls\exp\nls\left[\ls\integrate[0;t]{f_{\varrho,\ls L}(s); ds}\right]\nls.
        \end{equation}
        First, one needs to verify that $\varepsilon_{\varrho,\ls L}$ vanishes in the high-density thermodynamic limit uniformly on every compact time interval.
        To this end, observe that
        \hide{\begin{equation}
            \sup_{t\ls\in\ts[0,T]}\sum_{\vec{m}\ls\in\,\Z^3}\abs*{\,e^{-i \ls \frac{4\pi^2\abs{\vec{m}}^2\!\nls }{L^2}\,t}\!-\nls 1}\abs{\FT{\Phi}_{\vec{m}}}\leq 2\!\sum_{\vec{m}\ls\in\,\Z^3}\max_{t\ls\in\ts[0,T]}\abs*{\ls\sin\!\big(\tfrac{2\pi^2\ls t}{L^2}\,\abs{\vec{m}}^2\big)\nts}\abs{\FT{\Phi}_{\vec{m}}},\qquad\forall \Phi\in\mathfrak{A}^0(\T[3]).
        \end{equation}
        Moreover,} for all $a>0$
        \begin{equation}\label{eq:sin&sup}
            \sup_{0\ls <\ls y\ls <\ls x} \abs{\sin(a\ls y)} = \begin{cases}
            \abs{\sin(a\ls x)} \quad & \text{if } x<\frac{\pi}{2a};\\
            1, & \text{if } x\geq \frac{\pi}{2a}.
        \end{cases}
        \end{equation}
        Therefore,
        \begin{equation}\label{eq:sin&supLimit}
            \lim_{L\to\infty}\, \max_{t\ls\in\ts[0,T]}\,\abs*{\ls\sin\!\big(\tfrac{2\pi^2\ls t}{L^2}\,\abs{\vec{m}}^2\big)\nts}=0,\qquad\forall \vec{m}\nls\in\nls\Z^3,\, T>0.
        \end{equation}
        This implies that for all $\Phi\in\mathfrak{A}^0(\T[3])$
        \begin{equation*}
            \lim_{L\to\infty}\sup_{t\ls\in\ts[0,T]}\sum_{\vec{m}\ls\in\,\Z^3}\abs*{\,e^{-i \ls \frac{4\pi^2\abs{\vec{m}}^2\!\nls }{L^2}\,t}\!-\nls 1}\abs{\FT{\Phi}_{\vec{m}}}\leq 2\lim_{L\to\infty}\sum_{\vec{m}\ls\in\,\Z^3}\max_{t\ls\in\ts[0,T]}\abs*{\ls\sin\!\big(\tfrac{2\pi^2\ls t}{L^2}\,\abs{\vec{m}}^2\big)\nts}\abs{\FT{\Phi}_{\vec{m}}} =0,
        \end{equation*}
        as dominated convergence theorem applies.
        Moreover, in~\eqref{eq:NLSDuhamelFCoefficients} it was used that
        $$(\FT*{\ts\Psi^{\ls s}\ls\abs{\Psi^{\ls s}}^2})_{\vec{m}}=\sum_{\mathclap{\vec{k}\ls\in\,\Z^3}}\:\alpha^{\ls s}(\vec{m}\nls -\nls \vec{k})\ls\beta^{\ls s}(\vec{k})=(\FT*{\ts\Psi^{\ls s}\ls\abs{\Psi}^2})_{\vec{m}}\ls;$$
        thus, there is a uniform majorant also in this case, and the dominated convergence theorem can be used here as well:
        \begin{align*}
            \max_{s\ls\in\ls [0,T]}\;\sum_{\mathclap{\vec{n}\ls\in\,\Z^3}}\;\max_{s'\ts\in\ls [0,\ls T]}\abs*{\ls\sin\!\big(\tfrac{2\pi^2\ts s'}{L^2}\,\abs{\vec{n}}^2\big)\nts}\abs*{\Ls\sum_{\mathclap{\vec{k}\ls\in\,\Z^3}}\,\alpha^{\ls s}(\vec{n}\nls-\nls\vec{k})\,\beta^{\ls 0}(\vec{k})}\,&\leq\! \max_{s\ls\in\ls [0,T]}\norm{\Psi^{\ls s}\ls\abs{\Psi}^2}[\mathfrak{A}^0(\T[3])]\\
            &\leq e^{\mathfrak{b}\ls T\ls\norm{\Psi}[\mathfrak{A}^0(\T[3])]^2}\norm{\Psi}[\mathfrak{A}^0(\T[3])]^3.
        \end{align*}
        Next, consider the following manipulations:
        \begin{align*}
            \limsup_{\varrho\to\infty}\limsup_{L\to\infty}\nls &\sup_{t\ls\in\ts[0,T]} \varepsilon_{\varrho,\ls L}(t)=\limsup_{\varrho\to\infty}\limsup_{L\to\infty}\,\varepsilon_{\varrho,\ls L}(T)\\
            =&\,\tfrac{1}{\mathfrak{b}}\ls\norm{\Psi}[\mathfrak{A}^0(\T[3])]^{-1}\Big(e^{\mathfrak{b}\ls T\ls\norm{\Psi}[\mathfrak{A}^0(\T[3])]^2}\!-\nls 1\Big)\limsup_{\varrho\to\infty}\limsup_{L\to\infty}\,\sum_{\mathclap{\vec{k}\ls \in\,\Z^3}}\:\abs*{\tfrac{\vphantom{|_{p_1}}\norm{\Psi_{\!\varrho, L}}[2]^2\nls}{\varrho L^3}\,\FT{V}_\infty\nls \big(\tfrac{2\pi}{L}\ls \vec{k}\big)\nls-\mathfrak{b}}\abs{\beta^{\ls 0}(\vec{k})}\\
            \leq &\: \norm{\Psi}[\mathfrak{A}^0(\T[3])]^{-1}\Big(e^{\mathfrak{b}\ls T\ls\norm{\Psi}[\mathfrak{A}^0(\T[3])]^2}\!-\nls 1\Big)\norm{\beta^{\ls 0}}[\ell_1(\Z^3)]\lim_{\varrho\to\infty}\limsup_{L\to\infty}\abs*{\tfrac{\vphantom{|_{p_1}}\norm{\Psi_{\!\varrho, L}}[2]^2\nls}{\varrho L^3}-\nls 1}+\\
            & +\tfrac{1}{\mathfrak{b}}\ls\norm{\Psi}[\mathfrak{A}^0(\T[3])]^{-1}\Big(e^{\mathfrak{b}\ls T\ls\norm{\Psi}[\mathfrak{A}^0(\T[3])]^2}\!-\nls 1\Big)\limsup_{L\to\infty}\,\sum_{\mathclap{\vec{k}\ls \in\,\Z^3}}\:\abs*{\FT{V}_\infty\nls \big(\tfrac{2\pi}{L}\ls \vec{k}\big)\nls-\mathfrak{b}}\abs{\beta^{\ls 0}(\vec{k})}.
        \end{align*}
        This yields, by hypothesis,
        $$\limsup_{\varrho\to\infty}\limsup_{L\to\infty}\nls \sup_{t\ls\in\ts[0,T]} \varepsilon_{\varrho,\ls L}(t)\leq \tfrac{1}{\mathfrak{b}}\ls\norm{\Psi}[\mathfrak{A}^0(\T[3])]^{-1}\Big(e^{\mathfrak{b}\ls T\ls\norm{\Psi}[\mathfrak{A}^0(\T[3])]^2}\!-\nls 1\Big)\limsup_{L\to\infty}\,\sum_{\mathclap{\vec{k}\ls \in\,\Z^3}}\:\abs*{\FT{V}_\infty\nls \big(\tfrac{2\pi}{L}\ls \vec{k}\big)\nls-\mathfrak{b}}\abs{\beta^{\ls 0}(\vec{k})}.$$
        Since $\abs*{\FT{V}_\infty\nls \big(\tfrac{2\pi}{L}\ls \vec{k}\big)-\mathfrak{b}}\leq 2\mathfrak{b}$ and $\beta^{\ls 0}\in\ell_1(\Z^3)$, dominated convergence theorem applies:
        $$\lim_{\varrho\to\infty}\limsup_{L\to\infty}\nls \sup_{t\ls\in\ts[0,T]} \varepsilon_{\varrho,\ls L}(t)=0,\qquad\forall T>0.$$
        The rest of the proof follows from a bootstrap argument.\newline
        Whenever
        \begin{equation}\label{eq:bootstrapHypothesis}
            \sup_{t\ls\in\ts[0,T]}\norm{\alpha^{\ls t}_{\varrho,\ls L}\!-\nls\alpha^{\ls t}}[\ell_1(\Z^3)]\leq 1
        \end{equation}
        holds, one has
        $$\sup_{t\ls\in\ts[0,T]}\norm{\alpha^{\ls t}_{\varrho,\ls L}}[\ell_1(\Z^3)]\leq 1\nls+\sup_{t\ls\in\ts[0,T]}\norm{\alpha^{\ls t}}[\ell_1(\Z^3)]\leq 1\nls +e^{\mathfrak{b}\ls T\ls \norm{\Psi}[\mathfrak{A}^0(\T[3])]^2}\norm{\Psi}[\mathfrak{A}^0(\T[3])].$$
        Therefore, there exists a positive constant $C_T$ (nondecreasing in $T$ and independent of $\varrho, L$) such that
        $$\integrate[0;T]{f_{\varrho,L}(s); ds}\leq \tfrac{\vphantom{|_{p_1}}\norm{\Psi_{\!\varrho, L}}[2]^2\nls}{\varrho L^3}\,C_T.$$
        The preceding estimate and Grönwall's inequality~\eqref{eq:crucialGronwall} yield
        \begin{equation}\label{eq:almostThereInequality}
            \sup_{t\ls\in\ts[0,T]}\norm{\alpha^{\ls t}_{\varrho,\ls L}\!-\nls\alpha^{\ls t}}[\ell_1(\Z^3)]\leq \varepsilon_{\varrho,\ls L}(T) \, e^{\frac{\vphantom{|_{p_1}}\norm{\Psi_{\!\varrho, L}}[2]^2\nls}{\varrho L^3}\,C_T},\qquad\forall T>0,
        \end{equation}
        whenever the bootstrap condition~\eqref{eq:bootstrapHypothesis} is satisfied.
        On the other hand, since
        $$\lim_{\varrho\to\infty}\limsup_{L\to\infty}\varepsilon_{\varrho,\ls L}(T)=0,\qquad \lim_{\varrho\to\infty}\limsup_{L\to\infty}\abs*{\tfrac{\vphantom{|_{p_1}}\norm{\Psi_{\!\varrho, L}}[2]^2\nls}{\varrho L^3}-\nls1}=0,$$
        for every fixed $T\nls>\nls 0$
        one can choose proper thresholds $\varrho_0(T)$ and $L_0(\varrho, T)$ such that
        $$\varepsilon_{\varrho,\ls L}(T) \, e^{\frac{\vphantom{|_{p_1}}\norm{\Psi_{\!\varrho, L}}[2]^2\nls}{\varrho L^3}\,C_T}<1,\qquad\forall \varrho>\varrho_0(T),\, L>L_0(\varrho, T).$$
        Therefore, for each fixed $T>0$, choose a pair $(\varrho, L)$ so that $\varrho>\varrho_0(T)$ and $L>L_0(\varrho, T)$, and suppose, by contradiction, that
        $$\sup_{t\ls\in\ts [0,\ls T]}\norm{\alpha^{\ls t}_{\varrho,\ls L}\!-\nls\alpha^{\ls t}}[\ell_1(\Z^3)]\geq 1.$$
        Next, define $T^{\ls\star}_{\!\varrho,\ls L}$ as the first hitting time
        $$T^{\ls\star}_{\!\varrho,\ls L}\vcentcolon=
            \inf\Big\{t \in [0,T]\,\Big\vert\: \sup_{s\ls\in\ts [0,\ls t]}\norm{\alpha^{\ls s}_{\varrho,\ls L}\!-\nls\alpha^{\ls s}}[\ell_1(\Z^3)]\geq 1\Big\}.$$
        By definition of $T^{\ls\star}_{\!\varrho,\ls L}$, one has
        $$\sup_{s\ls\in\ts[0,\ls t]}\norm{\alpha^{\ls s}_{\varrho,\ls L}\!-\nls\alpha^{\ls s}}[\ell_1(\Z^3)] < 1,\qquad \forall t\in[0,\ls T^{\ls\star}_{\!\varrho,\ls L}),\qquad\text{whenever }T^{\ls\star}_{\!\varrho,\ls L}>0.$$
        In particular, $T^{\ls\star}_{\!\varrho,\ls L}>0$ by hypothesis, since
        $$\norm{\alpha^{\ls 0}_{\varrho,\ls L}\!-\nls\alpha^{\ls 0}}[\ell_1(\Z^3)]\leq\varepsilon_{\varrho,\ls L}(T)<1.$$
        More precisely, due to the monotonicity of the function $t\longmapsto\sup\limits_{s\ls\in\ts[0,t]}\norm{\alpha^{\ls s}_{\varrho,\ls L}\!-\nls\alpha^{\ls s}}[\ell_1(\Z^3)]$ and its continuity\footnote{Recall that both $t\longmapsto \alpha^{\ls t}_{\varrho,\ls L}$ and $t\longmapsto \alpha^{\ls t}$ belong, in particular, to $C^{\ts 0}\nts\big(\ts[0,\infty),\ls \ell_1(\Z^3)\nts\big)$.},
        one has
        $$\sup_{s\ls\in\ts[0,T^{\ts\star}_{\!\varrho, L}]}\norm{\alpha^{\ls s}_{\varrho,\ls L}\!-\nls\alpha^{\ls s}}[\ell_1(\Z^3)]=1.$$
        This means that the conditional estimate~\eqref{eq:almostThereInequality} applies here.
        Consequently,
        $$1= \ns\sup_{s\ls\in\ts[0,T^{\ts\star}_{\!\varrho, L}]}\norm{\alpha^{\ls s}_{\varrho,\ls L}\!-\nls\alpha^{\ls s}}[\ell_1(\Z^3)]\leq \varepsilon_{\varrho,\ls L}(T^{\ls\star}_{\!\varrho,\ls L}) \, e^{\frac{\vphantom{|_{p_1}}\norm{\Psi_{\!\varrho, L}}[2]^2\nls}{\varrho L^3}\,C_{T^{\ts \star}_{\!\varrho, L}}}\leq \varepsilon_{\varrho,\ls L}(T) \, e^{\frac{\vphantom{|_{p_1}}\norm{\Psi_{\!\varrho, L}}[2]^2\nls}{\varrho L^3}\,C_T}<1,$$
        which is a contradiction.
        Hence, for any fixed $T>0$ there exist thresholds $\varrho_0(T)$ and $L_0(\varrho, T)$ such that
        $$\sup_{t\ls\in\ts [0,\ls T]}\norm{\alpha^{\ls t}_{\varrho,\ls L}\!-\nls\alpha^{\ls t}}[\ell_1(\Z^3)]< 1,\qquad\forall \varrho>\varrho_0(T), L>L_0(\varrho, T),$$
        and~\eqref{eq:almostThereInequality} holds true unconditionally.
        The proof is concluded by taking the iterated limit.

    \end{proof}
\end{lemma}
\begin{remark}\label{rmk:totalEnergy}
    A first consequence of Lemma~\ref{th:convergenceOfSolutions} is the evaluation of the Hartree energy functional~\eqref{def:HartreeFunctional} in the high-density thermodynamic limit.
    Indeed, by~\eqref{eq:energyFourierCoefficients}, a solution $\Psi^{\ls t}_{\!\varrho,\ls L}$ to the Hartree equation in $\mathfrak{A}^2(\Lambda_L)$ satisfies
    \begin{align*}
        \mathscr{E}_{\varrho,\ls L}[\ls\Psi^{\ls t}_{\!\varrho,\ls L}\ls]=\mathscr{E}_{\varrho,\ls L}[\ls\Psi_{\!\varrho,\ls L}\ls]=\norm{\Psi_{\!\varrho,\ls L}}[2]^2\sum_{\mathclap{\vec{n}\ls \in\,\Z^3}}\:\left[\tfrac{4\pi^2\abs{\vec{n}}^2\!\nls }{L^2}\,\abs{\alpha^{\ls 0}_{\varrho,\ls L}(\vec{n})}^2\nls +\tfrac{\norm{\Psi_{\!\varrho, L}}[2]^2}{2\ls\varrho L^3}\ls \FT{V}_\infty\big(\tfrac{2\pi}{L}\ls \vec{n}\big)\abs{\beta^{\ls 0}_{\nls\varrho,\ls L}(\vec{n})}^2\right]\!.
    \end{align*}
    By virtue of Proposition~\ref{th:goodInitialDatum}, item~\textit{iii)}, the kinetic energy vanishes in the limit (as the quasi-complete BEC becomes complete when $\varrho\to\infty$); thus, only the potential energy carries a nonzero contribution.
    In particular,
    \begin{align*}
        \abs*{\Ls\sum_{\mathclap{\vec{n}\ls \in\,\Z^3}}\,\FT{V}_\infty\big(\tfrac{2\pi}{L}\ls \vec{n}\big)\abs{\beta^{\ls 0}_{\nls\varrho,\ls L}(\vec{n})}^2\nls -\mathfrak{b}\norm{\beta^{\ls 0}}[\ell_2(\Z^3)]^2}\leq &\,\sum_{\mathclap{\vec{n}\ls \in\,\Z^3}}\,\abs*{\FT{V}_\infty\big(\tfrac{2\pi}{L}\ls \vec{n}\big)}\abs*{\abs{\beta^{\ls 0}_{\nls\varrho,\ls L}(\vec{n})}^2\nls -\abs{\beta^{\ls 0}(\vec{n})}^2}+\\
        &+\sum_{\mathclap{\vec{n}\ls \in\,\Z^3}}\,\abs*{\FT{V}_\infty\big(\tfrac{2\pi}{L}\ls \vec{n}\big)-\mathfrak{b}}\abs{\beta^{\ls 0}(\vec{n})}^2.
    \end{align*}
    Taking account of the identity $\abs{w}^2\nls -\abs{z}^2=(w-z)\conj{w}+\conj*{(w-z)}z\,$ for all $w,z\in\C$ and $\norm{\beta^{\ls 0}}[\ell_\infty(\Z^3)]=1$,
    \begin{align*}
        \abs*{\Ls\sum_{\mathclap{\vec{n}\ls \in\,\Z^3}}\,\FT{V}_\infty\big(\tfrac{2\pi}{L}\ls \vec{n}\big)\abs{\beta^{\ls 0}_{\nls\varrho,\ls L}(\vec{n})}^2\nls -\mathfrak{b}\norm{\beta^{\ls 0}}[\ell_2(\Z^3)]^2}\leq &\,2\mathfrak{b}\ts\norm{\beta^{\ls 0}_{\nls\varrho,\ls L}\nls-\beta^{\ls 0}}[\ell_1(\Z^3)]+\sum_{\mathclap{\vec{n}\ls \in\,\Z^3}}\,\abs*{\FT{V}_\infty\big(\tfrac{2\pi}{L}\ls \vec{n}\big)-\mathfrak{b}}\abs{\beta^{\ls 0}(\vec{n})}^2,
    \end{align*}
    which vanish in the high-density thermodynamic limit.
    Therefore,
    $$\lim_{\varrho\to\infty}\limsup_{L\to\infty}\abs*{\tfrac{\mathscr{E}_{\varrho, L}\nts[\Psi^{\ls t}_{\!\nls\varrho, L}]}{\varrho L^3}-\tfrac{\mathfrak{b}}{2}\ts\norm{\beta^{\ls 0}}[\ell_2(\Z^3)]^2}=0.$$
    
\end{remark}
All the ingredients needed to show global well-posedness in the high-density thermodynamic limit are in place.
\begin{proof}[Proof of Lemma~\ref{th:uniformGWP}]
    Existence and uniqueness of the solution to the Hartree equation have been already discussed in Lemma~\ref{th:GWP}.
    The proof of the uniform control of its $\mathfrak{A}^2$-norm over compact time intervals follows.\newline
    The result concerning the $\mathfrak{A}^0$-norm is a straightforward consequence of Lemma~\ref{th:convergenceOfSolutions}:
    \begin{gather}
        S^{\ls t}_{\nls\varrho,\ls L}\vcentcolon=\tfrac{1}{\!\nls\sqrt{\varrho\ls}\ls}\norm{\Psi^{\ls t}_{\!\varrho,\ls L}}[\mathfrak{A}^0(\Lambda_L)]= \tfrac{\norm{\Psi_{\!\varrho, L}}[2]\nls}{\!\nls\sqrt{\varrho L^3\ls}\ls}\,\norm{\alpha^{\ls t}_{\varrho,\ls L}}[\ell_1(\Z^3)]\leq \tfrac{\norm{\Psi_{\!\varrho, L}}[2]\nls}{\!\nls\sqrt{\varrho L^3\ls}\ls}\big(\norm{\Psi^{\ls t}}[\mathfrak{A}^0(\T[3])]\nls +\norm{\alpha^{\ls t}_{\varrho,\ls L}\nls -\alpha^{\ls t}}[\ell_1(\Z^3)]\big)\nonumber\\
        \implies S^{\ls t}_{\nls\varrho,\ls L}\leq\tfrac{\norm{\Psi_{\!\varrho, L}}[2]\nls}{\!\nls\sqrt{\varrho L^3\ls}\ls}\Big(\norm{\Psi}[\mathfrak{A}^0(\T[3])]\, e^{\mathfrak{b}\ls t\,\norm{\Psi}[\mathfrak{A}^0(\T[3])]^2}\nls +\norm{\alpha^{\ls t}_{\varrho,\ls L}\nls -\alpha^{\ls t}}[\ell_1(\Z^3)]\nls\Big);\nonumber\\[-5pt]
        \intertext{hence,}
        \limsup_{\varrho\to\infty}\limsup_{L\to\infty}\nls\sup_{t\ls\in\ts [0,T]} S^{\ls t}_{\nls\varrho,\ls L}\leq \norm{\Psi}[\mathfrak{A}^0(\T[3])]\, e^{\mathfrak{b}\ls T\,\norm{\Psi}[\mathfrak{A}^0(\T[3])]^2},\qquad\forall T>0.\label{eq:SuniformlyBounded}
    \end{gather}
    Additionally, one can get a pointwise bound by considering the Duhamel formula~\eqref{eq:DuhamelFourierCoefficients}: by taking the $\ell_1$-norm in~\eqref{eq:DuhamelFourierCoefficients},
    \begin{equation*}
        S^{\ls t}_{\nls\varrho,\ls L}\leq S^{\ls 0}_{\nls\varrho,\ls L}\nls +\mathfrak{b}\ls\tfrac{\norm{\Psi_{\!\varrho, L}}[2]^2\nls}{\varrho L^3}\!\sup_{s\ls\in\ts[0,\ls t]}\norm{\beta^{\ls s}_{\nls\varrho,\ls L}}[\ell_1(\Z^3)]\!\integrate[0;t]{ S^{\ls s}_{\nls\varrho,\ls L}; ds},
    \end{equation*}
    therefore, Gr\"onwall's lemma yields
    \begin{equation}\label{eq:pointwiseSBound}
        S^{\ls t}_{\nls\varrho,\ls L}\leq S^{\ls 0}_{\nls\varrho,\ls L}\, e^{\mathfrak{b}\ls t\ls\tfrac{\norm{\Psi_{\!\varrho, L}}[2]^2\nls}{\varrho L^3}\ns\sup\limits_{s\ls\in\ts[0,\ls t]}\norm{\beta^{\ls s}_{\nls\varrho,\ls L}}[\ell_1(\Z^3)]}\!.
    \end{equation}    
    Then, let
    $$T^{\ls t}_{\nls\varrho,\ls L}\vcentcolon=\tfrac{1}{\!\nls\sqrt{\varrho\ls}\ls}\norm{\Delta \Psi^{\ls t}_{\!\varrho,\ls L}}[\mathfrak{A}^0(\Lambda_L)]=\tfrac{\norm{\Psi_{\!\varrho, L}}[2]\nls}{\!\nls\sqrt{\varrho L^3\ls}\ls}\sum_{\mathclap{\vec{n}\ls \in\,\Z^3}}\: \tfrac{4\pi^2\abs{\vec{n}}^2\!\nls }{L^2}\,\abs{\alpha^{\ls t}_{\varrho,\ls L}(\vec{n})}.$$
    Multiply both sides of equation~\eqref{eq:DuhamelFourierCoefficients} by the factor $\frac{4\pi^2\abs{\vec{n}}^2\!\nls }{L^2}\ls\frac{\norm{\Psi_{\!\varrho, L}}[2]\!}{\!\nls\sqrt{\varrho L^3\ls}\ls}$ and then take the $\ell_1$-norm, to obtain
    \begin{align*}
        T^{\ls t}_{\nls \varrho,\ls L}\leq T^{\ls 0}_{\nls \varrho,\ls L}\, +&\:\tfrac{\norm{\Psi_{\!\varrho, L}}[2]^3}{(\varrho L^3)^{3/2}}\!\integrate[0;t]{\sum_{\mathclap{\vec{k}\ls \in\,\Z^3}}\:\abs*{\FT{V}_\infty\nls \big(\tfrac{2\pi}{L}\ls \vec{k}\big)\nls }\ls \abs{\beta^{\ls s}_{\nls\varrho,\ls L}(\vec{k})}\;\sum_{\mathclap{\vec{n}\ls \in\,\Z^3}}\:\tfrac{4\pi^2\abs{\vec{n}-\vec{k}\ls +\vec{k}}^2\!\nls }{L^2}\,\abs{\alpha^{\ls s}_{\varrho,\ls L}(\vec{n}\nls -\nls \vec{k})}; ds}\\
        \leq T^{\ls 0}_{\nls \varrho,\ls L}\,+&\:2\ls\tfrac{\norm{\Psi_{\!\varrho, L}}[2]^2\nls}{\varrho L^3}\! \integrate[0;t]{\sum_{\mathclap{\vec{k}\ls \in\,\Z^3}}\:\abs*{\FT{V}_\infty\nls \big(\tfrac{2\pi}{L}\ls \vec{k}\big)\nls }\ls \abs{\beta^{\ls s}_{\nls\varrho,\ls L}(\vec{k})}\,T^{\ls s}_{\nls \varrho,\ls L}; ds}\,+\\
        +&\:2\ls\tfrac{\norm{\Psi_{\!\varrho, L}}[2]^2\nls}{\varrho L^3}\! \integrate[0;t]{\sum_{\mathclap{\vec{k}\ls \in\,\Z^3}}\:\tfrac{4\pi^2\abs{\vec{k}}^2\!\nls }{L^2}\ls \abs*{\FT{V}_\infty\nls \big(\tfrac{2\pi}{L}\ls \vec{k}\big)\nls }\ls \abs{\beta^{\ls s}_{\nls\varrho,\ls L}(\vec{k})}\,S^{\ls s}_{\nls \varrho,\ls L}; ds}\\
        \leq T^{\ls 0}_{\nls \varrho,\ls L}\,+&\:2\ls\tfrac{\norm{\Psi_{\!\varrho, L}}[2]^2\nls}{\varrho L^3}\!\sup_{s\ls\in\ts [0,\ls t]}\norm{\beta^{\ls s}_{\nls\varrho,\ls L}}[\ell_1(\Z^3)]\nls\left[\ls\mathfrak{b}\!\integrate[0;t]{T^{\ls s}_{\nls \varrho,\ls L}; ds}+\sup_{\vec{k}\ls \in\,\Z^3} \!\Big[\tfrac{4\pi^2\abs{\vec{k}}^2\!}{L^2} \abs*{\FT{V}_\infty\nls \big(\tfrac{2\pi}{L}\ls \vec{k}\big)\nls }\nls \Big]\nls \integrate[0;t]{S^{\ls s}_{\nls \varrho,\ls L}; ds}\right]\nls.
    \end{align*}
    The decay of the potential~\eqref{eq:potentialDecay} allows one to compute the maximum of
    $$p\:\longmapsto \,\frac{4\pi^2 p^2\!\nls }{L^2}\,\frac{C}{\big(1+\tfrac{2\pi}{L}\ls p\big)^{\mathrlap{3\ls +\ls \delta_2}}}\qquad,\qquad p\in[0,\infty).$$
    This function is nonnegative and vanishes both at $0$ and infinity; the unique critical point $p_c=\frac{L}{\pi(1+\delta_2)}$ is thereby where the supremum is attained.
    Thus,
    \begin{equation}
        \sup_{\vec{k}\ls \in\,\Z^3} \!\Big[\tfrac{4\pi^2\abs{\vec{k}}^2\!}{L^2}\ls \abs*{\FT{V}_\infty\nls \big(\tfrac{2\pi}{L}\ls \vec{k}\big)\nls }\nls \Big]\leq 4\ls C\,\frac{\;(1+\ls \delta_2)^{\mathrlap{1\ls +\ls \delta_2}}}{\;(3+\ls \delta_2)^{\mathrlap{\ls 3\ls +\ls \delta_2}}}\qquad < \frac{4}{27} \ls  C.
    \end{equation}
    Accordingly, making use of~\eqref{eq:pointwiseSBound} for all $t\in[0,T]$
    \begin{equation*}
        T^{\ls t}_{\nls \varrho,\ls L}\leq T^{\ls 0}_{\nls \varrho,\ls L}\nls+\tfrac{8}{27\ts\mathfrak{b}}\ls C\,S^{\ls 0}_{\nls\varrho,\ls L}\ls\Big(\ls e^{\mathfrak{b}\ls t\ls\tfrac{\norm{\Psi_{\!\varrho, L}}[2]^2\nls}{\varrho L^3}\ns\sup\limits_{s\ls\in\ts[0,\ls T]}\norm{\beta^{\ls s}_{\nls\varrho,\ls L}}[\ell_1(\Z^3)]}\!-1\Big) +2\ls\mathfrak{b}\ls\tfrac{\norm{\Psi_{\!\varrho, L}}[2]^2\nls}{\varrho L^3}\!\sup_{s\ls\in\ts [0, T]}\norm{\beta^{\ls s}_{\nls\varrho,\ls L}}[\ell_1(\Z^3)]\!\integrate[0;t]{T^{\ls s}_{\nls \varrho,\ls L}; ds}.
    \end{equation*}
    By Gr\"onwall's lemma,
    \begin{equation*}
        T^{\ls t}_{\nls \varrho,\ls L}\leq\bigg[\ls T^{\ls 0}_{\nls \varrho,\ls L}\nls + \tfrac{8}{27\ts\mathfrak{b}}\ls C\,S^{\ls 0}_{\nls\varrho,\ls L}\ls\Big(\ls e^{\mathfrak{b}\ls t\ls\tfrac{\norm{\Psi_{\!\varrho, L}}[2]^2\nls}{\varrho L^3}\ns\sup\limits_{s\ls\in\ts[0,\ls T]}\norm{\beta^{\ls s}_{\nls\varrho,\ls L}}[\ell_1(\Z^3)]}\!-1\Big)\bigg]\, e^{2\ls\mathfrak{b}\, t\ls\frac{\norm{\Psi_{\!\varrho, L}}[2]^2\nls}{\varrho L^3}\nLs\sup\limits_{s\ls\in\ts [0, T]}\norm{\beta^{\ls s}_{\nls\varrho,\ls L}}[\ell_1(\Z^3)]},\qquad t\in[0,T].
    \end{equation*}
    Due to
    \begin{equation}\label{eq:betaConvergence}
        \limsup_{\varrho\to\infty}\limsup_{L\to\infty}\nls\sup_{t\ls\in\ts [0,T]}\norm{\beta^{\ls t}_{\nls \varrho,\ls L}}[\ell_1(\Z^3)]\leq\norm{\beta^{\ls 0}}[\ell_1(\Z^3)],\qquad\forall T>0,
    \end{equation}
    and $\limsup\limits_{\varrho\to\infty}\limsup\limits_{L\to\infty} S^{\ls 0}_{\nls\varrho,\ls L}\leq \norm{\Psi}[\mathfrak{A}^0(\T[3])]$ (\cfr~Proposition~\ref{th:goodInitialDatum}, item~\textit{i)-(a)}), one has, for every $T>0$,
    \begin{equation}
        \limsup_{\varrho\to\infty}\limsup_{L\to\infty} \sup_{t\ls\in\ts[0,T]} T^{\ls t}_{\nls \varrho,\ls L}\leq\left[\,\overline{T}^{\ls 0} \!+\ls\tfrac{8}{27\ts\mathfrak{b}}\ls C\,\norm{\Psi}[\mathfrak{A}^0(\T[3])]\ls\Big(\ls e^{\mathfrak{b}\ls T\ls\norm{\beta^{\ls 0}}[\ell_1(\Z^3)]}\!-1\Big)\right] e^{2\ls\mathfrak{b}\, T\ls\norm{\beta^{\ls 0}}[\ell_1(\Z^3)]}.
    \end{equation}
    Here, the shortcut $\displaystyle\overline{T}^{\ls 0}\!\vcentcolon=\limsup\limits_{\varrho\to\infty}\limsup\limits_{L\to\infty}\,T^{\ls 0}_{\varrho,\ls L}$ has been used\footnote{Recall that Proposition~\ref{th:goodInitialDatum}, item~\textit{ii)} shows $\overline{T}^{\ls 0}\!<\infty$.}.
    Since $\norm{\beta^{\ls 0}}[\ell_1(\Z^3)]\leq\norm{\Psi}[\mathfrak{A}^0(\T[3])]^2$, the proof is concluded:
    $$\limsup_{\varrho\to\infty}\limsup_{L\to\infty}\nls\sup_{t\ls\in\ts[0,T]} \,\tfrac{1}{\!\nls\sqrt{\varrho\ls}\ls}\ts\norm{\Psi^{\ls t}_{\!\varrho,\ls L}}[\mathfrak{A}^2(\Lambda_L)]=\limsup_{\varrho\to\infty}\limsup_{L\to\infty}\nls\sup_{t\ls\in\ts[0,T]}\!\big(S^{\ls t}_{\nls\varrho,\ls L}\nls +\ls T^{\ls t}_{\nls\varrho,\ls L}\big)<\infty,\qquad\forall T>0.$$

\end{proof}

\subsection{Evolution of the Macroscopic Counterpart}

In this section, the propagation of the macroscopic picture assumed at $t=0$ via Assumption~\ref{ass:initialBEC} is investigated.
In particular, the macroscopic counterpart of the order parameter is shown to evolve according to a limiting nonlinear equation obtained by taking the thermodynamic limit of the finite-volume Hartree dynamics.
The solutions to the corresponding nonlinear differential equations are proved to converge accordingly.\newline
The proof is split into two steps: 
first, the finite-volume Hartree flow is shown to remain sufficiently close to its macroscopic limiting flow over time when starting from the same initial datum; second, the stability of the finite-volume Hartree flow with respect to its initial datum is established to accommodate the discrepancy between the actual initial datum and its macroscopic counterpart.
\begin{lemma}\label{th:NLSconvergence}
    Let $\mathfrak{b}=\FT{V}_\infty(\vec{0})$, and consider
    $$t\longmapsto \Psi^{\ls t}=e^{-\ls i\ls \mathfrak{b}\ls\abs{\Psi}^2\ls t}\,\Psi \in C^{\infty}\mspace{-0.75mu}\big(\R,\ls \mathfrak{A}^2(\T[3])\mspace{-0.75mu}\big),\qquad \Psi\nls\in \mathfrak{A}^{2}(\T[3])\quad\text{s.t.}\hs\norm{\Psi}[L^2(\T[3])]=1.$$
    Moreover, let $\Phi^{\ls t}_{\!\varrho,\ls L}$ be the solution to the Hartree equation~\eqref{eq:HartreePDE} with initial datum $\Phi^{\, 0}_{\!\varrho,\ls L}\!=\nls\sqrt{\varrho\ls}\ls \Psi\big(\tfrac{\vec{\cdot}}{L}\big)\mspace{-2.25mu}\in\mspace{-0.75mu}\mathfrak{A}^2(\Lambda_L)$.
    Then, for all $T>0$, one has
    $$\lim_{\varrho\to\infty}\limsup_{L\to\infty}\nls\sup_{t\ls\in\ts[0,T]}\,\tfrac{1}{\!\nls\sqrt{\varrho L^3\ls}\ls}\!\norm*{\Phi^{\ls t}_{\!\varrho,\ls L}\nls -\sqrt{\varrho\ls }\ls\Psi^{\ls t}\nls \big(\mspace{-0.75mu}\tfrac{\vec{\cdot}}{L}\mspace{-0.75mu}\big)\nls }[H^1(\Lambda_L)]\nls =0.$$
    \begin{proof}
        This is an improved version of~\cite[Lemma 5.12]{FeKo25}, where the locally uniform-in-time control of the nonlinearity in the high-density thermodynamic limit is taken into account.
        The extension of the proof is straightforward, but a full presentation is given for the sake of completeness.\newline
        By rescaling, the problem can be entirely formulated in $\T[3]$.
        The independence of $\frac{1}{\!\nls\sqrt{\varrho\ls}\ls}\ls\Phi^{\ls t}_{\!\varrho,\ls L}\big(L\vec{\cdot}\nls\big)$ from $\varrho$ becomes manifest, as it solves the Hartree equation
        \begin{equation*}
            \begin{dcases}
                i\ls\partial_t\ts\Phi^{\ls t}\nls=-\tfrac{1}{L^2}\Delta\Phi^{\ls t} \nls+\big(W_{\nls L}\nls\ast\abs{\Phi^{\ls t} }^2\ls\big)\ts\Phi^{\ls t} ,\qquad \text{in }\,\T[3],\\
                \Phi^{\, 0}\nls =\Psi,
            \end{dcases}
        \end{equation*}
        where $\displaystyle W_L\,:\:\vec{y}\,\longmapsto\!\sum\limits_{\vec{m}\ls\in\,\Z^3}\ns  e^{2\pi \ls i\, \vec{m}\ls\cdot\ls\vec{y}}\,\FT{V}_{\infty}\big(\tfrac{2\pi}{L}\ls\vec{m}\big)$.
        Therefore, set $\Psi^{\ls t}_{\! L}\vcentcolon=\frac{1}{\!\nls\sqrt{\varrho\ls}\ls}\ls\Phi^{\ls t}_{\!\varrho,\ls L}\big(L\vec{\cdot}\nls\big)$ so that $\norm{\Psi^{\ls t}_{\! L}}[L^2(\T[3])]=1$.
        The result is thereby proven as soon as one shows
        \begin{align*}
            \lim_{L\to\infty}\ls\sup_{t\ls\in\ts[0,T]}\norm{\Psi^{\ls t}_{\! L}\nls -\Psi^{\ls t}}[L^2(\T[3])]=0  \qquad\land\qquad  \lim_{L\to\infty}\ls\sup_{t\ls\in\ts[0,T]}\nls\tfrac{1}{L}\ls\norm{\nabla\Psi^{\ls t}_{\! L}\nls -\nabla\Psi^{\ls t}}[L^2(\T[3])]=0. 
        \end{align*}
        However, $\frac{1}{L}\ls \norm{\nabla \Psi^{\ls t}}[L^2(\T[3])]$ is clearly vanishing in the thermodynamic limit.
        Hence, one has to prove that the kinetic energy of $\Psi^{\ls t}_{\! L}$ converges to zero in the limit as well.
        Since the chosen initial datum has no kinetic energy in the thermodynamic limit, a Gr\"onwall lemma shall be closed.
        \begin{align*}
            \frac{d}{d\ls t}\norm{\nabla \Psi^{\ls t}_{\! L}}[L^2(\T[3])]^2&=-2\ls \Re\,\scalar{\partial_t \Psi^{\ls t}_{\! L}}{\Delta \Psi^{\ls t}_{\! L}}[L^2(\T[3])]=2\ls \Im\,\scalar{-\tfrac{1}{L^2}\Delta \Psi^{\ls t}_{\! L}\nls + \big(W_L\!\ast\nls \abs{\Psi^{\ls t}_{\! L}}^2\big)\ts\Psi^{\ls t}_{\! L}}{\Delta \Psi^{\ls t}_{\! L}}[L^2(\T[3])]\\
            &=2\ls \Im\,\scalar{\big(W_L\!\ast\nls \abs{\Psi^{\ls t}_{\! L}}^2\big)\ts\Psi^{\ls t}_{\! L}}{\Delta \Psi^{\ls t}_{\! L}}[L^2(\T[3])]=-2\ls \Im\,\scalar{\big(\nabla W_L\!\ast\nls \abs{\Psi^{\ls t}_{\! L}}^2\big)\ts\Psi^{\ls t}_{\! L}}{\nabla \Psi^{\ls t}_{\! L}}[L^2(\T[3])]\\
            &=-2\ls \Im\,\scalar{\big(W_L\!\ast\nls \nabla\abs{\Psi^{\ls t}_{\! L}}^2\big)\ts\Psi^{\ls t}_{\! L}}{\nabla \Psi^{\ls t}_{\! L}}[L^2(\T[3])].
        \end{align*}
        By Cauchy--Schwarz and Young's inequality for convolutions,
        \begin{equation*}
            \frac{d}{d\ls t}\norm{\nabla \Psi^{\ls t}_{\! L}}[L^2(\T[3])]^2\leq 2\ls \norm{W_L}[L^1(\T[3])]\ls\norm{\Psi^{\ls t}_{\! L}}[L^\infty(\T[3])]\,\norm{\ls\nabla \abs{\Psi^{\ls t}_{\! L}}^2\ls}[L^2(\T[3])]\ls\norm{\nabla\Psi^{\ls t}_{\! L}}[L^2(\T[3])].
        \end{equation*}
        Since $\nabla\abs{\Psi^{\ls t}_{\! L}}^2=2\ls\Re\, \conj*{\Psi}^{\ls t}_{\! L}\,\nabla \Psi^{\ls t}_{\! L}$, one has\footnote{Note that $\norm{W_{\nls L}}[L^1(\T[3])]\nls =\norm{V_L}[1]\leq\mathfrak{b}$.}
        \begin{equation*}
            \frac{d}{d\ls t}\norm{\nabla \Psi^{\ls t}_{\! L}}[L^2(\T[3])]^2\leq 4\ls \mathfrak{b}\,\norm{\Psi^{\ls t}_{\! L}}[L^\infty(\T[3])]^2\,\norm{\nabla\Psi^{\ls t}_{\! L}}[L^2(\T[3])]^2.%\leq 4\ls \mathfrak{b}\,\big(S^{\ls t}_{\nls\varrho,\ls L}\big)^2\,\norm{\nabla\Psi^{\ls t}_{\! L}}[L^2(\T[3])]^2\ls.
        \end{equation*}
        Therefore,
        $$\tfrac{1}{L}\norm{\nabla \Psi^{\ls t}_{\! L}}[L^2(\T[3])]^2\leq \tfrac{1}{L}\norm{\nabla \Psi}[L^2(\T[3])]^2 \exp\left[4\ls\mathfrak{b}\!\integrate[0;t]{\norm{\Psi^{\ls s}_{\! L}}[L^\infty(\T[3])]^2; ds}\right].$$
        Because of~\eqref{eq:pointwiseSBound},
        \begin{gather*}
            \norm{\Psi^{\ls t}_{\! L}}[L^\infty(\T[3])]=\tfrac{1}{\!\nls\sqrt{\varrho\ls}\ls}\norm{\Phi^{\ls t}_{\nls\varrho,\ls L}}[\infty]\leq\tfrac{1}{\!\nls\sqrt{\varrho\ls}\ls}\norm{\Phi^{\ls t}_{\nls\varrho,\ls L}}[\mathfrak{A}^0(\Lambda_L)]\leq \norm*{\Psi\big(\tfrac{\vec{\cdot}}{L}\big)}[\mathfrak{A}^0(\Lambda_L)]\exp\nls\left[\ts\mathfrak{b}\ls t\!\sup_{s\in [0,t]} \norm{\beta^{\ls s}_{\nls\varrho,\ls L}}[\ell_1(\Z^3)]\right]\\
            \implies \norm{\Psi^{\ls t}_{\! L}}[L^\infty(\T[3])]\leq\norm{\Psi}[\mathfrak{A}^0(\T[3])]\,e^{\mathfrak{b}\ls t\ns\sup\limits_{s\in [0,t]} \norm{\beta^{\ls s}_{\nls\varrho,\ls L}}[\ell_1(\Z^3)]}.
        \end{gather*}
        Then, by Remark~\ref{rmk:autocorrelationDensityFT},
        $$\beta^{\ls t}_{\nls\varrho,\ls L}(\vec{k})=\tfrac{1}{\vphantom{|^|}\norm{\Phi^{\ls t}_{\!\varrho, L}}[2]^2\!\nls}\integrate[\Lambda_L]{\abs{\Phi^{\ls t}_{\nls\varrho, L}(\vec{x})}^2\, e^{-\frac{2\pi\ls  i}{L} \mspace{2.25mu}\vec{k}\ls \cdot\,\vec{x}}; d\vec{x}}=\integrate[\T[3]]{\abs{\Psi^{\ls t}_{\! L}(\vec{y})}^2\,e^{-2\pi\ls i \mspace{2.25mu}\vec{k}\ls \cdot\,\vec{y}}; d\vec{y}}.$$
        Therefore,~\eqref{eq:betaConvergence} reads
        $$\limsup_{L\to\infty}\nls\sup_{t\ls\in\ts[0,T]}\:\sum_{\vec{k}\ls\in\,\Z^3}\abs*{\integrate[\T[3]]{\abs{\Psi^{\ls t}_{\! L}(\vec{y})}^2\,e^{-2\pi\ls i \mspace{2.25mu}\vec{k}\ls \cdot\,\vec{y}}; d\vec{y}}}\leq\sum_{\vec{k}\ls\in\,\Z^3}\abs*{\integrate[\T[3]]{\abs{\Psi(\vec{y})}^2\,e^{-2\pi\ls i \mspace{2.25mu}\vec{k}\ls \cdot\,\vec{y}}; d\vec{y}}},\qquad\forall T>0,$$
        implying
        \begin{equation}\label{eq:uniformControl}
            \limsup_{L\to\infty}\sup_{t\ls\in\ts[0,T]}\norm{\Psi^{\ls t}_{\! L}}[L^\infty(\T[3])]<\infty.
        \end{equation}
        This shows that the kinetic energy per particle of the BEC remains negligible in the high-density thermodynamic limit, uniformly on every compact time interval.

        \medskip
        
        \noindent It remains to prove
        $$\lim_{L\to\infty}\ls\sup_{t\ls\in\ts[0,T]}\norm{\Psi^{\ls t}_{\! L}\nls -\Psi^{\ls t}}[L^2(\T[3])]=0.$$
        The Cauchy problems for these two wave functions sharing the same initial datum can be rephrased via the Duhamel formula:
        \begin{gather*}
            \Psi^{\ls t}_{\! L}=e^{i\ls t\ls\Delta/L^2}\Psi-i\!\integrate[0;t]{e^{i\ls (t-s)\Delta/L^2}\nls\big(W_{\nls L}\nls \ast \abs{\Psi^{\ls s}_{\! L}}^2\big)\Psi^{\ls s}_{\! L}; ds},\\
            \Psi^{\ls t}=\Psi-i\ls\mathfrak{b}\!\integrate[0;t]{\abs{\Psi^{\ls s}}^2\ls\Psi^{\ls s}; ds}.
        \end{gather*}
        By subtracting (recall that $\abs{\Psi^{\ls t}}=\abs{\Psi}$)
        \begin{equation}
        \begin{split}
            \Psi^{\ls t}_{\! L}\nls-\nls\Psi^{\ls t}=&\,\big(e^{i\ls t\ls\Delta/L^2}\ns -\Id_{L^2(\T[3])}\big)\Psi-i\ls\mathfrak{b}\!\integrate[0;t]{\big(e^{i\ls (t-s)\ls\Delta/L^2}\ns -\Id_{L^2(\T[3])}\big)\abs{\Psi}^2\ls\Psi^{\ls s}; ds}\,+\\
            &-i\!\integrate[0;t]{e^{i\ls (t-s)\ls\Delta/L^2}\Big[\Big(W_{\nls L}\nls \ast (\ls\abs{\Psi^{\ls s}_{\! L}}^2\nls-\abs{\Psi^{\ls s}}^2\big)\!\Big)\Psi^{\ls s}_{\! L}\,+\\
            &\mspace{159mu}+\big(W_{\nls L}\nls \ast\abs{\Psi}^2\big)\big(\Psi^{\ls s}_{\! L}-\Psi^{\ls s}\big)+\big(W_{\nls L}\nls\ast\abs{\Psi}^2-\mathfrak{b}\abs{\Psi}^2\big)\Psi^{\ls s}\Big]; ds}.
        \end{split}
        \end{equation}
        Thus,
        \begin{align*}
            \norm{\Psi^{\ls t}_{\! L}\nls-\nls\Psi^{\ls t}}[L^2(\T[3])]\leq &\, \norm*{\big(e^{i\ls t\ls\Delta/L^2}\ns -\Id_{L^2(\T[3])}\big)\Psi}[L^2(\T[3])] \ns +\ls \mathfrak{b}\!\integrate[0;t]{\norm*{\big(e^{i\ls (t-s)\ls\Delta/L^2}\ns -\Id_{L^2(\T[3])}\big)\abs{\Psi}^2\Psi^{\ls s}}[L^2(\T[3])];ds}\ns +\\
            &+\integrate[0;t]{\Big[\norm*{\Big(W_{\nls L}\nls \ast (\ls\abs{\Psi^{\ls s}_{\! L}}^2\nls-\abs{\Psi^{\ls s}}^2\big)\!\Big)\Psi^{\ls s}_{\! L}}[L^2(\T[3])]\!+\\
            &\mspace{75mu}+\norm*{\big(W_{\nls L}\nls \ast\abs{\Psi}^2\big)\big(\Psi^{\ls s}_{\! L}-\Psi^{\ls s}\big)}[L^2(\T[3])]\nls+\norm*{\big(W_{\nls L}\nls\ast\abs{\Psi}^2-\mathfrak{b}\abs{\Psi}^2\big)\Psi^{\ls s}}[L^2(\T[3])]\nls\Big];ds}.
        \end{align*}
        By exploiting Young's inequality for convolutions, and the identity $\abs{w}^2\nls -\abs{z}^2=(w-z)\conj{w}+\conj*{(w-z)}z\,$ for all $w,z\in\C$,
        \begin{gather*}
            \norm*{\mspace{-0.75mu}\Big(\nls W_{\nls L}\mspace{-2.25mu} \ast\mspace{-0.75mu} (\ls\abs{\Psi^{\ls s}_{\! L}}^2\mspace{-3.75mu}-\nls\abs{\Psi^{\ls s}}^2\big)\mspace{-3.75mu}\Big)\Psi^{\ls s}_{\! L}}[L^2(\T[3])]\!\leq \norm{\Psi^{\ls s}_{\! L}}[L^\infty(\T[3])]\ls\norm{W_{\nls L}}[L^1(\T[3])]\big(\norm{\Psi^{\ls s}_{\! L}}[L^\infty(\T[3])]\nls+\norm{\Psi}[L^\infty(\T[3])]\big)\norm{\Psi^{\ls s}_{\! L}\nls-\mspace{-0.75mu}\Psi^{\ls s}}[L^2(\T[3])],\\
            \norm*{\big(W_{\nls L}\nls \ast\abs{\Psi}^2\big)\big(\Psi^{\ls s}_{\! L}-\Psi^{\ls s}\big)}[L^2(\T[3])]\leq \norm{W_{\nls L}}[L^1(\T[3])]\ls\norm{\Psi}[L^\infty(\T[3])]^2\ls\norm{\Psi^{\ls s}_{\! L}\nls -\mspace{-0.75mu}\Psi^{\ls s}}[L^2(\T[3])],\\
            \norm*{\big(W_{\nls L}\nls\ast\abs{\Psi}^2\nls-\mathfrak{b}\abs{\Psi}^2\big)\Psi^{\ls s}}[L^2(\T[3])]\leq \norm{\Psi}[L^\infty(\T[3])]\norm*{W_{\nls L}\nls\ast\abs{\Psi}^2\nls -\mathfrak{b}\abs{\Psi}^2}[L^2(\T[3])]\nls .
        \end{gather*}
        Hence,
        \begin{align*}
            \norm{\Psi^{\ls t}_{\! L}\nls-\nls\Psi^{\ls t}}[L^2(\T[3])]\leq & \sup_{0\ls <\ls s \ls <\ls t} \norm*{\big(e^{i\ls s\ls\Delta/L^2}\ns -\Id_{L^2(\T[3])}\big)\Psi}[L^2(\T[3])] \ns +\norm{\Psi}[L^\infty(\T[3])]\norm*{W_{\nls L}\nls\ast\abs{\Psi}^2\nls -\mathfrak{b}\abs{\Psi}^2}[L^2(\T[3])] t \,+\\
            &+\ls \mathfrak{b}\!\integrate[0;t]{\!\sup_{0\ls <\ls s' <\ls t}\norm*{\big(e^{i\ls s' \Delta/L^2}\ns -\Id_{L^2(\T[3])}\big)\abs{\Psi}^2\Psi^{\ls s}}[L^2(\T[3])];ds}\!+\\
            &+\mathfrak{b}\!\integrate[0;t]{\!\left(\norm{\Psi^{\ls s}_{\! L}}[L^\infty(\T[3])]^2\nls +\norm{\Psi}[L^\infty(\T[3])]\ls\norm{\Psi^{\ls s}_{\! L}}[L^\infty(\T[3])]\nls +\norm{\Psi}[L^\infty(\T[3])]^2\right)\nls\norm{\Psi^{\ls s}_{\! L}\nls -\mspace{-0.75mu}\Psi^{\ls s}}[L^2(\T[3])]; ds}.
        \end{align*}
        On the right hand side, there is an increasing function of $t$; hence, the integral form of Gr\"onwall's lemma implies
        $$\norm{\Psi^{\ls t}_{\! L}\nls-\nls\Psi^{\ls t}}[L^2(\T[3])]\nls\leq \big(f_L(t)+g_L(t)\big)\exp{\nls\left[\ts\mathfrak{b}\!\integrate[0;t]{h_L(s); ds}\right]},$$
        where
        \begin{gather*}
            f_L(t)\vcentcolon=\norm{\Psi}[L^\infty(\T[3])]\norm*{W_{\nls L}\nls\ast\abs{\Psi}^2\nls -\mathfrak{b}\abs{\Psi}^2}[L^2(\T[3])] t\ls ,\\
            g_L(t)\vcentcolon=\sup_{0\ls <\ls s \ls <\ls t} \norm*{\big(e^{i\ls s\ls\Delta/L^2}\ns -\Id_{L^2(\T[3])}\big)\Psi}[L^2(\T[3])]\ns +\ls\mathfrak{b}\!\integrate[0;t]{\!\sup_{0\ls <\ls s' <\ls t}\norm*{\big(e^{i\ls s' \Delta/L^2}\ns -\Id_{L^2(\T[3])}\big)\abs{\Psi}^2\Psi^{\ls s}}[L^2(\T[3])];ds}\nls ,\\
            h_L(t)\vcentcolon=\norm{\Psi^{\ls t}_{\! L}}[L^\infty(\T[3])]^2\nls +\norm{\Psi}[L^\infty(\T[3])]\ls\norm{\Psi^{\ls t}_{\! L}}[L^\infty(\T[3])]\nls +\norm{\Psi}[L^\infty(\T[3])]^2.
        \end{gather*}
        First, inequality~\eqref{eq:uniformControl} yields
        $$\limsup_{L\to\infty}\nls\sup_{t\ls\in\ts[0,T]} h_L(t) < \infty,\qquad\forall T>0.$$
        Next, the vanishing of both $f_L$ and $g_L$ will be shown in the thermodynamic limit, uniformly over compact time intervals.
        By Parseval's identity,
        $$\norm*{W_{\nls L}\nls\ast\abs{\Psi}^2\nls-\mathfrak{b}\ls\abs{\Psi}^2}[L^2(\T[3])]^2=\!\sum_{\vec{m}\ls\in\,\Z^3}\big\lvert\widehat{W}_{\!\nls L}(\vec{m})-\mathfrak{b}\big\rvert^2\:\Big\lvert\widehat{\abs{\Psi}^2}(\vec{m})\Big\rvert^2\!,$$
        where $\widehat{W}_{\!\nls L}(\vec{m})=\FT{V}_\infty\big(\tfrac{2\pi}{L}\ls\vec{m}\big)$.
        Since $\abs{\FT{V}_\infty\big(\tfrac{2\pi}{L}\ls\vec{m}\big)}\leq \FT{V}_\infty(\vec{0})=\mathfrak{b}$ for all $m\in\Z^3$, $4\mathfrak{b}^2\Big\lvert\widehat{\abs{\Psi}^2}\Big\rvert^2$ is a uniformly summable majorant, \ie,
        $$\norm*{W_{\nls L}\nls\ast\abs{\Psi}^2\nls-\mathfrak{b}\ls\abs{\Psi}^2}[L^2(\T[3])]^2\leq 4\ls\mathfrak{b}^2\ls \norm{\Psi}[L^4(\T[3])]^4.$$
        By dominated convergence theorem, one has $\lim\limits_{L\to\infty}\sup\limits_{t\ls\in\ts [0,T]} f_L(t)=0$ for all $T>0$.\newline
        Then, for all $\phi\in L^2(\T[3])$
        \begin{align*}
            \sup_{0\ls <\ls s \ls <\ls t} \norm*{\big(e^{i\ls s\ls\Delta/L^2}\ns -\Id_{L^2(\T[3])}\big)\ts\phi\ls}[L^2(\T[3])]^2&\leq \ns \sum_{\vec{m}\ls\in\,\Z^3} \;\sup_{0\ls <\ls s \ls <\ls t}\,\abs*{e^{i\ls \frac{4\pi^2\!\nls}{L^2}\ls s\, \abs{\vec{m}}^2}\ns -1}^2\abs{\FT{\phi}(\vec{m})}^2\\
            &=4\ns \sum_{\vec{m}\ls\in\,\Z^3} \;\sup_{0\ls <\ls s \ls <\ls t}\,\sin^2\!\Big(\mspace{-0.75mu}\tfrac{2\pi^2\ls s\,\abs{\vec{m}}^2\!\nls}{L^2}\,\Big)\ls\abs{\FT{\phi}(\vec{m})}^2.
        \end{align*}
        In the first inequality, Parseval's identity and the sub-additivity of the supremum were adopted.
        Moreover, similarly to~\eqref{eq:sin&supLimit}, one has
        $$\lim_{L\to\infty}\, \sup_{0\ls <\ls s \ls <\ls t}\,\sin^2\!\big(\tfrac{2\pi^2\ts s}{L^2}\,\abs{\vec{m}}^2\big)=0,\qquad\forall \vec{m}\nls\in\nls\Z^3,\, t>0.$$
        Since $\phi\in\nls L^2(\T[3])$ and $\sin^2(\cdot)$ is uniformly bounded, dominated convergence theorem yields
        $$\lim_{L\to\infty}\,\sup_{0\ls < \ls s \ls <\ls T} \norm*{\big(e^{i\ls s\ls\Delta/L^2}\ns -\Id_{L^2(\T[3])}\big)\ls\phi\ls}[L^2(\T[3])]=0,\qquad \forall \phi\in L^2(\T[3]),\, T>0.$$
        Indeed, both $\Psi$ and $\abs{\Psi}^2 \Psi^{\ls s}$ are square integrable functions.
        To finish the proof, apply the dominated convergence theorem once again, as
        $\sup\limits_{0\ls <\ls s'<\ls T}\norm*{\big(e^{i\ls s'\Delta/L^2}\ns -\Id_{L^2(\T[3])}\big)\ls\abs{\Psi}^2\Psi^{\ls s}\ls}[L^2(\T[3])]\nls\!\leq\nls 2\ls \norm{\Psi}[L^6(\T[3])]^3$ implies
        $$\lim_{L\to\infty} \integrate[0;T]{\!\sup\limits_{0\ls <\ls s'<\ls T}\norm*{\big(e^{i\ls s'\Delta/L^2}\ns -\Id_{L^2(\T[3])}\big)\ls\abs{\Psi}^2\Psi^{\ls s}\ls}[L^2(\T[3])]; ds}\!=0,\qquad \forall T>0;$$
        therefore, $\lim\limits_{L\to\infty}\sup\limits_{t\ls\in\ts[0,T]} g_L(t)=\lim\limits_{L\to\infty} g_L(T)=0$, for every fixed $T>0$.
        
    \end{proof}
\end{lemma}
The only missing ingredient is the stability of the Hartree flow in $H^1(\Lambda_L)$.
\begin{proof}[Proof of Theorem~\ref{th:propagationExistenceBECgeneral}]
    This theorem extends~\cite[Proposition 5.13]{FeKo25} for all times in a compact interval.
    The extension is a natural consequence of Lemma~\ref{th:uniformGWP}; nevertheless, the details are given below, for the reader's convenience.\newline
    First, notice that for all $T>0$
    \begin{align*}
        \limsup_{\varrho\to\infty}\limsup_{L\to\infty}&\!\sup_{t\ls\in\ts[0,T]}\norm*{\tfrac{\Psi^{\ls t}_{\!\nls\varrho, L}}{\vphantom{|^|}\norm{\Psi^{\ls t}_{\!\nls\varrho, L}}[2]\!\nls} -\tfrac{1}{L^{3/2}} \Psi^{\ls t}\nls \big(\nts\tfrac{\vec{\cdot}}{L}\nts\big)\nls }[H^1(\Lambda_L)]\nquad\leq\limsup_{\varrho\to\infty}\limsup_{L\to\infty}\nls\nts\sup_{t\ls\in\ts[0,T]}\!\bigg[\norm{\Psi^{\ls t}_{\!\nls\varrho,\ls L}}[H^1(\Lambda_L)]\abs*{\tfrac{1}{\norm{\Psi_{\!\varrho, L}}[2]\!\nls} -\tfrac{1}{\!\nls\sqrt{\varrho L^3\ls}\ls}}+\\
        &\mspace{369mu}+\norm*{\,\tfrac{\Psi^{\ls t}_{\!\nls\varrho, L}}{\!\nls\sqrt{\varrho L^3\ls}\ls} -\tfrac{1}{L^{3/2}} \Psi^{\ls t}\nls \big(\nts\tfrac{\vec{\cdot}}{L}\nts\big)\nls }[H^1(\Lambda_L)]\bigg]\\
        &\leq\limsup_{\varrho\to\infty}\limsup_{L\to\infty}\bigg[\sqrt{\norm{\Psi_{\!\varrho,\ls L}}[2]^2+\mathscr{E}_{\varrho,\ls L}[\Psi_{\!\varrho,\ls L}]\ls}\ls\abs*{\tfrac{1}{\norm{\Psi_{\!\varrho, L}}[2]\!\nls} -\tfrac{1}{\!\nls\sqrt{\varrho L^3\ls}\ls}}+\\
        &\mspace{150mu}+\sup_{t\ls\in\ts[0,T]}\norm*{\,\tfrac{\Psi^{\ls t}_{\!\nls\varrho, L}}{\!\nls\sqrt{\varrho L^3\ls}\ls} -\tfrac{1}{L^{3/2}} \Psi^{\ls t}\nls \big(\nts\tfrac{\vec{\cdot}}{L}\nts\big)\nls }[H^1(\Lambda_L)]\bigg],
    \end{align*}
    where $\mathscr{E}_{\varrho,\ls L}$ is the Hartree energy functional~\eqref{def:HartreeFunctional}.
    Hence,
    \begin{align*}
        \limsup_{\varrho\to\infty}\limsup_{L\to\infty}&\!\sup_{t\ls\in\ts[0,T]}\nls\norm*{\tfrac{\Psi^{\ls t}_{\!\nls\varrho, L}}{\vphantom{|^|}\norm{\Psi^{\ls t}_{\!\nls\varrho, L}}[2]\ns} -\tfrac{1}{\vphantom{\big|} L^{\infrac{3}{2}}\ns} \Psi^{\ts t}\nls\nts \big(\nts\tfrac{\vec{\cdot}}{L}\nts\big)\nls }[H^1\nts (\Lambda_{\nts L}\nls)]\nquad\! \leq\limsup_{\varrho\to\infty}\limsup_{L\to\infty}\!\bigg[\nts\abs*{1\nls -\tfrac{\norm{\Psi_{\!\varrho, L}}[2]\!}{\!\nls\sqrt{\varrho L^3\ls}\ls}}\nts +\nts\sqrt{\tfrac{\mathscr{E}_{\varrho, L}[\Psi_{\!\varrho, L}]}{\varrho L^3}\ls}\abs*{\tfrac{\!\nls\sqrt{\varrho L^3\ls}\ls}{\norm{\Psi_{\!\varrho, L}}[2]\ns}-\nls 1}\nts+\\
        &\mspace{354mu}+\!\sup_{t\ls\in\ts [0,T]}\tfrac{1}{\!\nls\sqrt{\varrho L^3\ls }\ls} \!\norm*{\Psi^{\ls t}_{\!\varrho,\ls L}-\sqrt{\varrho\ls}\ls\Psi^{\ls t}\nls\big(\nts\tfrac{\vec{\cdot}}{L}\nts\big)}[H^1(\Lambda_L)]\!\bigg].
    \end{align*}
    Since the Hartree energy per particle is bounded by construction in the iterated limit, identity~\eqref{eq:becNormalization} entails
    $$\limsup_{\varrho\to\infty}\limsup_{L\to\infty}\nls\sup_{t\ls\in\ts[0,T]}\norm*{\tfrac{\Psi^{\ls t}_{\!\nls\varrho, L}}{\vphantom{|^|}\norm{\Psi^{\ls t}_{\!\nls\varrho, L}}[2]\!\nls} -\tfrac{1}{L^{3/2}} \Psi^{\ls t}\nls \big(\nts\tfrac{\vec{\cdot}}{L}\nts\big)\nls }[H^1(\Lambda_L)]\nquad\leq \limsup_{\varrho\to\infty}\limsup_{L\to\infty}\nls\sup_{t\ls\in\ts[0,T]}\tfrac{1}{\!\nls\sqrt{\varrho L^3\ls }\ls} \norm*{\Psi^{\ls t}_{\!\varrho,\ls L}\nls -\sqrt{\varrho\ls}\ls\Psi^{\ls t}\nls\big(\nts\tfrac{\vec{\cdot}}{L}\nts\big)}[H^1(\Lambda_L)]\nts.$$
    Next, consider the solution $\Phi^{\ls t}_{\!\varrho,\ls L}$ to the Hartree equation~\eqref{eq:HartreePDE} with initial datum $\Phi^{\, 0}_{\!\varrho,\ls L}\nls=\sqrt{\varrho\ls}\ls\Psi\big(\tfrac{\vec{\cdot}}{L}\big)\in\mathfrak{A}^2(\Lambda_L)$.
    By the triangle inequality and Lemma~\ref{th:NLSconvergence},
    \begin{equation}
        \limsup_{\varrho\to\infty}\limsup_{L\to\infty}\nls\sup_{t\ls\in\ts[0,T]}\norm*{\tfrac{\Psi^{\ls t}_{\!\nls\varrho,\mspace{0.75mu} L}}{\vphantom{|^|}\norm{\Psi^{\ls t}_{\!\nls\varrho,\mspace{0.75mu} L}}[2]\!\nls} -\tfrac{1}{L^{3/2}} \Psi^{\ls t}\nls \big(\mspace{-0.75mu}\tfrac{\vec{\cdot}}{L}\mspace{-0.75mu}\big)\nls }[H^1(\Lambda_L)]\nquad \leq \limsup_{\varrho\to\infty}\limsup_{L\to\infty}\nls\sup_{t\ls\in\ts[0,T]}\ls\tfrac{1}{\!\nls\sqrt{\varrho L^3\ls }\ls}\!\norm*{\Psi^{\ls t}_{\!\varrho,\ls L}\!-\Phi^{\ls t}_{\!\varrho,\ls L}}[H^1(\Lambda_L)]\nts.
    \end{equation}
    Observe that both $\Psi^{\ls t}_{\!\varrho,\ls L}$ and $\Phi^{\ls t}_{\!\varrho,\ls L}$ solve the same PDE with different, but close, initial values, by virtue of Assumption~\ref{ass:initialBEC}.
    In the proof of Lemma~\ref{th:NLSconvergence}, the $L^2$-norm of $\nabla\Phi^{\ls t}_{\!\varrho,\ls L}$ was proved to vanish in the thermodynamic limit, and the exact same technique can be applied to $\Psi^{\ls t}_{\!\varrho,\ls L}$, as its associated kinetic energy at $t=0$ vanishes in the high-density thermodynamic limit (\cfr~Proposition~\ref{th:goodInitialDatum}, item~\textit{iii)}).

    \medskip

    \noindent The $L^2$-convergence is addressed in the following.\newline
    Set $u^{\ls t}_{\varrho,\ls L}\nls \vcentcolon=\Psi^{\ls t}_{\!\varrho,\ls L}\!-\Phi^{\ls t}_{\!\varrho,\ls L}$ and $v^{\ls t}_{\varrho,\ls L}\nls \vcentcolon=\abs{u^{\ls t}_{\varrho,\ls L}}^2\nls +2\Re\ls (\conj{\Phi}^{\ls t}_{\!\varrho,\ls L}\ls u^{\ls t}_{\varrho,\ls L})$.
    One can verify that $u^{\ls t}_{\varrho,\ls L}$ solves
    \begin{equation}
        \begin{dcases}
            i\ls \partial_t\ls  u^{\ls t}_{\varrho,\ls L}=(-\Delta + \tfrac{1}{\varrho} V_L\!\ast\nls\abs{\Phi^{\ls t}_{\nls\varrho,\ls L}}^2)\ls\ts u^{\ls t}_{\varrho,\ls L}+\tfrac{1}{\varrho} \Big(V_L\nls\nts\ast v^{\ls t}_{\varrho,\ls L}\Big)(\Phi^{\ls t}_{\!\varrho,\ls L}\nls + u^{\ls t}_{\varrho,\ls L}),\qquad\text{in }\,\Lambda_L\\
            u^{\ls 0}_{\varrho,\ls L}=\Psi_{\!\varrho,\ls L}\nls-\sqrt{\varrho\ls }\ls \Psi^{\ls 0}\big(\tfrac{\vec{\cdot}}{L}\big)\in\mathfrak{A}^2(\Lambda_L).
        \end{dcases}
    \end{equation}
    Therefore,
    \begin{align*}
        \frac{d}{d\ls t}\norm{u^{\ls t}_{\varrho,\ls L}}[2]^2&=2\ls \Re\,\scalar{u^{\ls t}_{\varrho,\ls L}}{\partial_t \ls u^{\ls t}_{\varrho,\ls L}}[2]=2\ls \Im\,\scalar{u^{\ls t}_{\varrho,\ls L}}{(-\Delta+\tfrac{1}{\varrho} V_L\!\ast\nls\abs{\Phi^{\ls t}_{\nls\varrho,\ls L}}^2) \ls u^{\ls t}_{\varrho,\ls L}+\tfrac{1}{\varrho} \big(V_L\nls\nts\ast v^{\ls t}_{\varrho,\ls L}\big)(\Phi^{\ls t}_{\!\varrho,\ls L}\mspace{-2.25mu}+u^{\ls t}_{\varrho,\ls L})}[2]\\
        &=2\ls \Im\,\scalar{u^{\ls t}_{\varrho,\ls L}}{\tfrac{1}{\varrho} \big(V_L\nls\nts\ast v^{\ls t}_{\varrho,\ls L}\big)\ls \Phi^{\ls t}_{\!\varrho,\ls L}}[2].
    \end{align*}
    By means of Cauchy--Schwarz' inequality and Young's inequality for convolutions,
    $$\frac{d}{d\ls t}\norm{u^{\ls t}_{\varrho,\ls L}}[2]^2\leq \tfrac{2}{\varrho}\ls \norm{u^{\ls t}_{\varrho,\ls L}}[2]\,\norm{V_L}[1]\ls \norm{v^{\ls t}_{\varrho,\ls L}}[2]\,\norm{\Phi^{\ls t}_{\!\varrho,\ls L}}[\infty].$$
    On the other hand,
    \begin{equation*}
        \norm{v^{\ls t}_{\varrho,\ls L}}[2]\leq \norm{u^{\ls t}_{\varrho,\ls L}}[4]^2+2\ls \norm{\conj{\Phi}^{\ls t}_{\!\varrho,\ls L}\ls u^{\ls t}_{\varrho,\ls L}}[2]\leq (\norm{\Psi^{\ls t}_{\!\varrho,\ls L}}[\infty]\nls +3\norm{\Phi^{\ls t}_{\!\varrho,\ls L}}[\infty])\ls\norm{u^{\ls t}_{\varrho,\ls L}}[2].
    \end{equation*}
    Consequently,
    \begin{equation}
        \frac{d}{d\ls t}\ls \norm{u^{\ls t}_{\varrho,\ls L}}[2]^2\leq \tfrac{2\ls \mathfrak{b}}{\varrho} \big(\norm{\Psi^{\ls t}_{\!\varrho,\ls L}}[\infty]+3\ls\norm{\Phi^{\ls t}_{\!\varrho,\ls L}}[\infty]\big)\norm{\Phi^{\ls t}_{\!\varrho,\ls L}}[\infty]\ls\norm{u^{\ls t}_{\varrho,\ls L}}[2]^2\ls .
    \end{equation}
    By exploiting Gr\"onwall's lemma,
    \begin{equation}
        \norm{u^{\ls t}_{\varrho,\ls L}}[2]^2\leq \norm{u^{\ls 0}_{\varrho,\ls L}}[2]^2\,\exp \bigg[\tfrac{2\mathfrak{b}}{\varrho}\!\nls\integrate[0; t]{\norm{\Phi^{\ls s}_{\!\varrho,\ls L}}[\infty]\big(\norm{\Psi^{\ls s}_{\!\varrho,\ls L}}[\infty]+3\ls \norm{\Phi^{\ls s}_{\!\varrho,\ls L}}[\infty]\big); ds}\bigg].
    \end{equation}
    Because of~\eqref{eq:uniformControl} and~\eqref{eq:SuniformlyBounded}, the argument of the exponential is bounded in high-density thermodynamic limit whenever $t$ belongs to a given compact interval.
    The theorem is proven by taking account of Assumption~\ref{ass:initialBEC}, as
    \begin{equation}\label{eq:initialMassIsCloseToZero}
        \limsup_{\varrho\to\infty}\limsup_{L\to\infty}\,\tfrac{1}{\!\nls \sqrt{\varrho L^3\ls }\ls }\norm{u^{\ls 0}_{\varrho,\ls L}}[2]\leq \!\lim_{\varrho\to\infty}\limsup_{L\to\infty}\left[\norm*{\tfrac{\Psi_{\!\varrho, L}}{\norm{\Psi_{\!\varrho, L}}[2]\!\nls}-\tfrac{1}{L^{3/2}}\Psi^{\ls 0}\big(\tfrac{\vec{\cdot}}{L}\big)}[2]\!+\abs*{\tfrac{\norm{\Psi_{\!\varrho, L}}[2]}{\!\nls\sqrt{\varrho L^3\ls}\ls}-1}\,\right]\!=0.
    \end{equation}

\end{proof}

%---------------------------------------------
%  ######  ########  ######         ##        
% ##    ## ##       ##    ##        ##    ##  
% ##       ##       ##              ##    ##  
%  ######  ######   ##              ##    ##  
%       ## ##       ##              ######### 
% ##    ## ##       ##    ## ###          ##  
%  ######  ########  ######  ###          ##  
%---------------------------------------------

\section{Growth Control of Fluctuations}\label{sec:growthFluctuationsControl}

Because the expectation of the fluctuation number is central to the analysis, this section is devoted to the fluctuation dynamics and to controlling the growth of these fluctuations over time.

\subsection{Generator of the Fluctuation Dynamics}

The solution to the Hartree equation $t\longmapsto\Psi^{\ls t}_{\!\varrho,\ls L}$ is continuously differentiable, and the fluctuation dynamics introduced in~\eqref{def:fluctuationDynamics1} is strongly continuous in time; this permits one to take a derivative in the strong topology to define its \emph{generator}
\begin{align}
    i\ls \partial_t\,\mathcal{U}_{\varrho,\ls L}(t)&=\left[i\ls \partial_t\adj{\mathcal{W}\ls }\nls (\Psi^{\ls t}_{\!\varrho,\ls L})\right]\nls \mathcal{W}(\Psi^{\ls t}_{\!\varrho,\ls L})\,\mathcal{U}_{\varrho,\ls L}(t)+\adj{\mathcal{W}\ls }\nls (\Psi^{\ls t}_{\!\varrho,\ls L})\ls \mathcal{H}_{\varrho,\ls L} \mathcal{W}(\Psi^{\ls t}_{\!\varrho,\ls L})\,\mathcal{U}_{\varrho,\ls L}(t)\nonumber\\
    &=\vcentcolon \mathcal{L}_{\varrho,\ls L}(t)\,\mathcal{U}_{\varrho,\ls L}(t).\label{def:generator}
\end{align}
The previous identity holds in an appropriate core domain of the Fock space.
The derivation of the expression for such a generator is well known in the literature (see \eg~\cite[Chapter 3, p. 19]{BePoSc16}):
on the one hand, one has
\begin{equation}
    \left[i\ls \partial_t\adj{\mathcal{W}\ls }\nls (\Psi^{\ls t}_{\!\varrho,\ls L})\right]\nls \mathcal{W}(\Psi^{\ls t}_{\!\varrho,\ls L})=-\adj{a}(i\ls \partial_t\Psi^{\ls t}_{\!\varrho,\ls L})-a(i\ls \partial_t\Psi^{\ls t}_{\!\varrho,\ls L})-\Re\ls \scalar{\Psi^{\ls t}_{\!\varrho,\ls L}}{i\ls \partial_t\Psi^{\ls t}_{\!\varrho,\ls L}}[2]\ls \Id;
\end{equation}
on the other hand, for vectors $\psi\in\fdom{\mathcal{H}_{\varrho,\ls L}}$
\begin{equation}\label{eq:HamiltonianWeylSandwich}
    \mathcal{H}_{\varrho,\ls L}\!\left[\mathcal{W}(\Psi^{\ls t}_{\!\varrho,\ls L})\ls \psi\right]\nls =\nls \left(\mathcal{H}_{\varrho,\ls L}\nls+\mathcal{Q}^{(1)}_{\varrho,\ls L}(t)+\mathcal{C}^{(2)}_{\varrho,\ls L}(t)+\mathcal{Q}^{(2)}_{\varrho,\ls L}(t)+\mathcal{Q}^{(3)}_{\varrho,\ls L}(t)\right)\![\psi]+\mathscr{E}_{\varrho,\ls L}[\Psi^{\ls t}_{\!\varrho,\ls L}]\,\norm{\psi}^2,
\end{equation}
where $\mathscr{E}_{\varrho,\ls L}$ is the Hartree functional~\eqref{def:HartreeFunctional}, and the Hermitian quadratic forms introduced here have the following expressions:
\begin{equation}
    \mathcal{Q}^{(1)}_{\varrho,\ls L}(t)[\psi]\vcentcolon=2\ls \Re\integrate[\Lambda_L]{\Big[\nls -\nls \Delta_{\vec{x}}\Psi^{\ls t}_{\!\varrho,\ls L}(\vec{x})+\tfrac{1}{\varrho}\big(V_L\!\ast\nls \abs{\Psi^{\ls t}_{\!\varrho,\ls L}}^2\big)\nls (\vec{x})\,\Psi^{\ls t}_{\!\varrho,\ls L}(\vec{x})\Big]\scalar{a_{\vec{x}}\psi}{\psi}; d\vec{x}},
\end{equation}

\vspace{-0.425cm}

\begin{subequations}\label{eqs:generatorTerms}
    \begin{gather}
        \begin{split}
            \mathcal{C}^{(2)}_{\varrho,\ls L}(t)[\psi]\vcentcolon=&\:\frac{1}{\varrho}\nls \integrate[\Lambda_L]{\big(V_L\!\ast\nls \abs{\Psi^{\ls t}_{\!\varrho,\ls L}}^2\big)\nls (\vec{x})\,\norm{a_{\vec{x}}\psi}^2;d\vec{x}}\,+\\
            &+\frac{1}{\varrho}\nls \integrate[\Lambda^2_L]{V_L(\vec{x}\nls -\nls \vec{y})\,\conj*{\Psi^{\ls t}_{\!\varrho,\ls L}(\vec{x})}\ls \Psi^{\ls t}_{\!\varrho,\ls L}(\vec{y})\,\scalar{a_{\vec{y}}\psi}{a_{\vec{x}}\psi}; d\vec{x}d\vec{y}},\label{def:quadraticGeneratorC}
        \end{split}\\
        \mathcal{Q}^{(2)}_{\varrho,\ls L}(t)[\psi]\vcentcolon=\frac{1}{\varrho}\,\Re\!\integrate[\Lambda^2_L]{V_L(\vec{x}\nls -\nls \vec{y})\,\Psi^{\ls t}_{\!\varrho,\ls L}(\vec{x})\Psi^{\ls t}_{\!\varrho,\ls L}(\vec{y})\,\scalar{a_{\vec{y}}a_{\vec{x}}\psi}{\psi}; d\vec{x}d\vec{y}},\label{def:quadraticGeneratorQ}\\
        \mathcal{Q}^{(3)}_{\varrho,\ls L}(t)[\psi]\vcentcolon=\frac{2}{\varrho}\,\Re\!\integrate[\Lambda^2_L]{V_L(\vec{x}\nls -\nls \vec{y})\,\Psi^{\ls t}_{\!\varrho,\ls L}(\vec{y})\,\scalar{a_{\vec{y}}a_{\vec{x}}\psi}{a_{\vec{x}}\psi}; d\vec{x}d\vec{y}}.\label{def:cubicGeneratorQ}
    \end{gather}
\end{subequations}
%One can verify that $\mathcal{Q}^{(1)}_{\varrho,\ls L}(t)[\psi]$ has the same order as $\mathbb{E}_\psi[\ls\mathcal{N}\ls]+\varrho L^3\norm{\psi}^2$, which is too large to be handled in the high-density thermodynamic limit since the largest affordable constant is $L^3\ls o(\varrho)\ls\norm{\psi}^2$.
Therefore, since $\Psi^{\ls t}_{\!\varrho,\ls L}$ solves the Hartree equation~\eqref{eq:HartreePDE}, one has a simplification by virtue of the identity
\begin{equation}\label{eq:linearTermSimplified}
    \mathcal{Q}^{(1)}_{\varrho,\ls L}(t)[\psi]=\scalar{\psi}{\big(\adj{a}(i\ls \partial_t\Psi^{\ls t}_{\!\varrho,\ls L})+a(i\ls \partial_t\Psi^{\ls t}_{\!\varrho,\ls L})\big)\ls \psi},\qquad\psi\in\fdom{\mathcal{N}}.
\end{equation}
%The term $\mathcal{Q}^{(1)}_{\varrho,\ls L}(t)$ is too large to be controlled in our setting.
%This simplification explains our need to select $\Psi^{\ls t}_{\!\varrho,\ls L}$ as a solution to the Hartree equation~\eqref{eq:HartreePDE}.\newline
Taking account of~\eqref{eq:linearTermSimplified}, the generator of the fluctuation dynamics becomes, for $\psi\in\fdom{\mathcal{H}_{\varrho,\ls L}}$,
\begin{equation}\label{eq:generatorDecomposition}
    \mathcal{L}_{\varrho,\ls L}(t)[\psi]=\left(\mathcal{H}_{\varrho,\ls L}+\mathcal{C}^{(2)}_{\varrho,\ls L}(t)+\mathcal{Q}^{(2)}_{\varrho,\ls L}(t)+\mathcal{Q}^{(3)}_{\varrho,\ls L}(t)\nls \right)\![\psi]-\tfrac{1}{2\varrho}\scalar{V_L\!\ast\nls \abs{\Psi^{\ls t}_{\!\varrho,\ls L}}^2}{\abs{\Psi^{\ls t}_{\!\varrho,\ls L}}^2}[2]\ls \norm{\psi}^2.
\end{equation}
Since the term of the generator proportional to the identity will not play any significant role, let
\begin{equation}\label{def:effectiveGenerator}
    \mathcal{G}_{\varrho,\ls L}(t)[\psi]\vcentcolon=\mathcal{L}_{\varrho,\ls L}(t)[\psi]+\tfrac{1}{2\varrho}\scalar{V_L\!\ast\nls \abs{\Psi^{\ls t}_{\!\varrho,\ls L}}^2}{\abs{\Psi^{\ls t}_{\!\varrho,\ls L}}^2}[2]\ls \norm{\psi}^2,\qquad\psi\in\fdom{\mathcal{G}_{\varrho,\ls L}}=\fdom{\mathcal{H}_{\varrho,\ls L}}.
\end{equation}
The Hermitian quadratic forms~\eqref{eqs:generatorTerms} satisfy the following \emph{a priori} bounds.
\begin{prop}\label{th:generatorTermsAPEstimates}
    Given the Hermitian quadratic forms~\eqref{eqs:generatorTerms}, since $V_L\!\geq\nls 0$, one has that for all $\psi\nls \in\nls \fdom{\mathcal{V}_L}\ts\cap\ls\fdom{\mathcal{N}}$
    \begin{subequations}\label{eqs:generatorTermsEstimates}
        \begin{gather}
            \abs*{\ls \mathcal{C}^{(2)}_{\varrho,\ls L}(t)[\psi]}\leq \tfrac{2}{\varrho}\,\norm{V_L\!\ast\nls \abs{\Psi^{\ls t}_{\!\varrho,\ls L}}^2}[\infty]\,\norm{\mathcal{N}^{\frac{1}{2}}\psi}^2,\label{eq:APestimateQuadraticGeneratorC}\\
            \abs*{\mathcal{Q}^{(2)}_{\varrho,\ls L}(t)[\psi]}\leq \tfrac{1}{\varrho}\,\norm{V_L\!\ast\nls \abs{\Psi^{\ls t}_{\!\varrho,\ls L}}^2}[\infty]\,\norm{\mathcal{N}^{\frac{1}{2}}\psi}^2+\tfrac{\norm{\Psi^{\ls t}_{\!\nls\varrho, L}}[2]\!\nls}{\varrho}\,  \norm{V_L^{\ls 2}\nls \ast\nls \abs{\Psi^{\ls t}_{\!\varrho,\ls L}}^2}[\infty]^{\frac{1}{2}}\, \norm{\mathcal{N}^{\frac{1}{2}}\psi}\,\norm{\psi},\label{eq:APestimateQuadraticGeneratorQ}\\
            \abs*{\ls \mathcal{Q}^{(3)}_{\varrho,\ls L}(t)[\psi]}\leq\tfrac{\sqrt{8}}{\varrho}\ls \norm{V_L\!\ast\nls \abs{\Psi^{\ls t}_{\!\varrho,\ls L}}^2}[\infty]^{\frac{1}{2}} \sqrt{\mathcal{V}_{\nls L}[\psi]\ls }\,\norm{\mathcal{N}^{\frac{1}{2}}\psi},\label{eq:APestimateCubicGeneratorQ}
        \end{gather}
    \end{subequations}
    where $\mathcal{V}_{\nls L}[\ls \cdot\ls ]$ stands for the Hermitian quadratic form associated with the potential of the Hamiltonian~\eqref{eq:formHamiltonianFock}.
    \begin{proof}
        The proof is a consequence of straightforward estimates.
        For a reference, see~\cite[Proposition 3.1]{FeKo25}.

    \end{proof}
\end{prop}
Combining these estimates, one can control the generator in terms of the Hamiltonian.
\begin{cor}\label{th:generatorAPEstimate}
    Let $\mathcal{G}_{\varrho,\ls L}(t)[\ls \cdot\ls ]$ be the Hermitian quadratic form defined in~\eqref{def:effectiveGenerator}.
    Then, for all $\varepsilon, \varsigma\nls >\nls 0$ and $\psi\in\fdom{\mathcal{H}_{\varrho,\ls L}}$, one has
    \begin{equation*}
        \abs*{\mathcal{G}_{\varrho,\ls L}(t)[\psi]\! -\mspace{-2.25mu}\mathcal{H}_{\varrho,\ls L}[\psi]}\nls\leq\mspace{-0.75mu}\varepsilon\ls \mathcal{H}_{\varrho,\ls L}[\psi]\mspace{0.75mu}+\tfrac{1}{\varrho}\Big[\norm{V_L\nls\ast\nls \abs{\Psi^{\ls t}_{\!\varrho,\ls L}}^2}[\infty]\big(3+\mspace{-0.75mu}\tfrac{2}{\varepsilon}\big)\nls +\nls \tfrac{\varsigma}{2}\ls \norm{V^{\ls 2}_L\nls \ast\nls \abs{\Psi^{\ls t}_{\!\varrho,\ls L}}^2}[\infty]\Big] \norm{\mathcal{N}^{\frac{1}{2}}\psi}^2\mspace{-2.25mu} +\mspace{-0.75mu}\tfrac{\,\norm{\Psi_{\!\varrho, L}}[2]^2\!}{2\ls\varsigma \varrho}\, \norm{\psi}^2\!.
    \end{equation*}
    \begin{proof}
        The result follows directly from Proposition~\ref{th:generatorTermsAPEstimates} by simply applying Young's inequality for products.

    \end{proof}
\end{cor}
In Section~\ref{sec:proofMainResults}, the time derivative of $\mathcal{G}_{\varrho,\ls L}(t)[\ls \cdot\ls ]$ will be central to controlling the growth of the fluctuation number.
Hence, let $\dot{\mathcal{G}}_{\varrho,\ls L}(t)[\ls\cdot\ls]$ be given by
\begin{equation}\label{eq:derivativeEffectiveGenerator}
    \dot{\mathcal{G}}_{\varrho,\ls L}(t)[\psi]\vcentcolon=\partial_t\ls \mathcal{G}_{\varrho,\ls L}(t)[\psi]=\!\left(\partial_t\mspace{2.25mu}\mathcal{C}^{(2)}_{\varrho,\ls L}(t)+\partial_t\mspace{0.75mu}\mathcal{Q}^{(2)}_{\varrho,\ls L}(t)+\partial_t\mspace{0.75mu}\mathcal{Q}^{(3)}_{\varrho,\ls L}(t)\nls \right)\![\psi],\quad \psi\in\fdom{\dot{\mathcal{G}}_{\varrho,\ls L}(t)}\supset\dom{\mathcal{N}}.
\end{equation}
In the following proposition, the expressions of these objects are collected.
\begin{prop}\label{th:timeDerivativeIdentities}
    Assume $t\longmapsto\Psi_{\!\varrho,\ls L}^{\ls t}\!\in C^{\mspace{0.75mu}1}\big(\mspace{0.75mu}[0,\infty),\mathfrak{A}^0(\Lambda_L)\mspace{-0.75mu}\big)\mspace{-0.75mu}\cap C^{\ls 0}\big(\mspace{0.75mu}[0,\infty), \mathfrak{A}^2(\Lambda_L)\mspace{-0.75mu}\big)$ solves the Hartree equation~\eqref{eq:HartreePDE}.
    Then, for every $T>0$ one has for all $\psi\in\fdom{\dot{\mathcal{G}}_{\varrho,\ls L}(t)}$ and $t\in[0,T]$
    \begin{subequations}\label{eqs:generatorTermsDerivative}%
    \begin{gather*}%
        \begin{split}%
            &\partial_t\mspace{2.25mu}\mathcal{C}^{(2)}_{\varrho,\ls L}(t)[\psi]=-\frac{2}{\varrho}\nls \integrate[\Lambda_L]{\big(V_L\!\ast\Im\ls (\ls \conj*{\Psi}^{\ls t}_{\!\varrho,\ls L}\ls \Delta\Psi^{\ls t}_{\!\varrho,\ls L})\big)\nls (\vec{x})\,\norm{a_{\vec{x}}\psi}^2;\!d\vec{x}}\,+\\
            &\qquad+\frac{2}{\varrho}\,\Im\!\integrate[\Lambda^2_L]{V_L(\vec{x}\nls -\nls \vec{y})\,\conj*{\Psi^{\ls t}_{\!\varrho,\ls L}(\vec{x})}\!\left[-\Delta_{\vec{y}}\Psi^{\ls t}_{\!\varrho,\ls L}(\vec{y})\nls +\tfrac{1}{\varrho} \big(V_L\!\ast\nls \abs{\Psi^{\ls t}_{\!\varrho,\ls L}}^2\big)(\vec{y})\Psi^{\ls t}_{\!\varrho,\ls L}(\vec{y})\right]\!\scalar{a_{\vec{y}}\psi}{a_{\vec{x}}\psi};\!d\vec{x}d\vec{y}},
        \end{split}\\
        \partial_t\mspace{0.75mu}\mathcal{Q}^{(2)}_{\varrho,\ls L}(t)[\psi]\nls =\frac{2}{\varrho}\,\Im\!\integrate[\Lambda^2_L]{V_L(\vec{x}\nls -\nls \vec{y})\,\Psi^{\ls t}_{\!\varrho,\ls L}(\vec{x})\!\left[-\Delta_{\vec{y}}\Psi^{\ls t}_{\!\varrho,\ls L}(\vec{y})\nls +\tfrac{1}{\varrho} \big(V_L\!\ast\nls \abs{\Psi^{\ls t}_{\!\varrho,\ls L}}^2\big)(\vec{y})\Psi^{\ls t}_{\!\varrho,\ls L}(\vec{y})\right]\!\scalar{a_{\vec{y}}a_{\vec{x}}\psi}{\psi};\!d\vec{x}d\vec{y}},\label{def:quadraticGeneratorQDerivative}\\
        \partial_t\mspace{0.75mu}\mathcal{Q}^{(3)}_{\varrho,\ls L}(t)[\psi]=\frac{2}{\varrho}\,\Im\!\integrate[\Lambda^2_L]{V_L(\vec{x}\nls -\nls \vec{y})\!\left[-\Delta_{\vec{y}}\Psi^{\ls t}_{\!\varrho,\ls L}(\vec{y})\nls +\tfrac{1}{\varrho} \big(V_L\!\ast\nls \abs{\Psi^{\ls t}_{\!\varrho,\ls L}}^2\big)(\vec{y})\Psi^{\ls t}_{\!\varrho,\ls L}(\vec{y})\right]\!\scalar{a_{\vec{y}}a_{\vec{x}}\psi}{a_{\vec{x}}\psi};\!d\vec{x}d\vec{y}}.\label{def:cubicGeneratorQDerivative}
    \end{gather*}
    \end{subequations}
    \begin{proof}
        The result is obtained by differentiating with respect to time inside the integrals appearing in the quantities given by~\eqref{eqs:generatorTerms}, and by recalling that $\Psi^{\ls t}_{\!\varrho,\ls L}$ solves the Hartree equation~\eqref{eq:HartreePDE}.
        For details concerning the justification of these procedures inside the integration symbol, see~\cite[Proposition 3.3]{FeKo25}.

    \end{proof}
\end{prop}
The quantity $\dot{\mathcal{G}}_{\varrho,\ls L}(t)[\ls \cdot\ls ]$ satisfies the following a priori estimates.
\begin{cor}\label{th:generatorDerivativeAPEstimates}
    For every $T\nls >\nls 0$, one has for all $\psi\nls \in\nls \fdom{\mathcal{V}_L}\ts\cap\ls\fdom{\mathcal{N}}$ and $t\in [0,T]$
    \begin{gather*}
        \abs*{\partial_t\mspace{2.25mu}\mathcal{C}^{(2)}_{\varrho,\ls L}(t)[\psi]}\leq \left(\tfrac{4}{\varrho}\sqrt{\norm{V_L\!\ast\nls \abs{\Psi^{\ls t}_{\!\varrho,\ls L}}^2}[\infty]\,\norm{V_L\!\ast\nls \abs{\Delta\Psi^{\ls t}_{\!\varrho,\ls L}}^2}[\infty]\!}\,+\tfrac{2}{\varrho^2}\ls \norm{V_L\!\ast\nls \abs{\Psi^{\ls t}_{\!\varrho,\ls L}}^2}[\infty]^2\right)\nls \norm{\mathcal{N}^{\frac{1}{2}}\psi}^2,\\[5pt]
        \begin{split}
            \abs*{\partial_t\mspace{0.75mu}\mathcal{Q}^{(2)}_{\varrho,\ls L}(t)[\psi]}\leq &\:\left(\tfrac{2}{\varrho}\sqrt{\norm{V_L\!\ast\nls \abs{\Psi^{\ls t}_{\!\varrho,\ls L}}^2}[\infty]\,\norm{V_L\!\ast\nls \abs{\Delta\Psi^{\ls t}_{\!\varrho,\ls L}}^2}[\infty]\!}\,+\tfrac{2}{\varrho^2}\ls \norm{V_L\!\ast\nls \abs{\Psi^{\ls t}_{\!\varrho,\ls L}}^2}[\infty]^2\right)\nls \norm{\mathcal{N}^{\frac{1}{2}}\psi}^2+\\
            &+2\ls\tfrac{\norm{\Psi^{\ls t}_{\!\nls\varrho,\mspace{0.75mu} L}}[2]\!}{\varrho}\nls \left(\norm{V^{\ls 2}_L\nls \ast\nls \abs{\Delta\Psi^{\ls t}_{\!\varrho,\ls L}}^2}[\infty]^{\frac{1}{2}}+\tfrac{1}{\varrho}\ls \norm{V_L\!\ast\nls \abs{\Psi^{\ls t}_{\!\varrho,\ls L}}^2}[\infty]\,\norm{V^{\ls 2}_L\nls \ast\nls \abs{\Psi^{\ls t}_{\!\varrho,\ls L}}^2}[\infty]^{\frac{1}{2}}\right)\!\norm{\mathcal{N}^{\frac{1}{2}}\psi}\,\norm{\psi},
        \end{split}\\
        \abs*{\partial_t\mspace{0.75mu}\mathcal{Q}^{(3)}_{\varrho,\ls L}(t)[\psi]}\leq\tfrac{\sqrt{8}}{\varrho}\left(\norm{V_L\!\ast\nls \abs{\Delta\Psi^{\ls t}_{\!\varrho,\ls L}}^2}[\infty]^{\frac{1}{2}}+\tfrac{1}{\varrho}\ls \norm{V_L\!\ast\nls \abs{\Psi^{\ls t}_{\!\varrho,\ls L}}^2}[\infty]^{\frac{3}{2}} \right)\!\sqrt{\mathcal{V}_{\nls L}[\psi]\ls }\,\norm{\mathcal{N}^{\frac{1}{2}}\psi},
    \end{gather*}
    where $\mathcal{V}_{\nls L}[\ls \cdot\ls ]$ stands for the Hermitian quadratic form associated with the potential of the Hamiltonian~\eqref{eq:formHamiltonianFock}.
    \begin{proof}
        The result follows by the same steps as in the proof of Proposition~\ref{th:generatorTermsAPEstimates}.

    \end{proof}
\end{cor}

\subsection{Proof of the Main Results}\label{sec:proofMainResults}

This section is devoted to the proof of Theorem~\ref{th:gamma1Convergence}.\newline
First, consider the Hermitian quadratic form
$$\mathbb{E}_{\,\mathcal{U}_{\varrho, L}(t)\ls \xi}[\ls \mathcal{N}\ls ] + \mathcal{G}_{\varrho,\ls L}(t)[\ls \mathcal{U}_{\varrho,\ls L}(t)\ls \xi],\qquad\xi\in\fdom{\mathcal{H}_{\varrho,\ls L}}\cap\dom{\mathcal{N}},$$
where $\mathcal{U}_{\varrho,\ls L}(t)\!\in\nls \bounded*{\mathcal{F}_{\mathrm{s}}\big(L^2(\Lambda_L)\big)}$ is the fluctuation dynamics introduced in~\eqref{def:fluctuationDynamics1}, and $\mathcal{G}_{\varrho,\ls L}[\ls\cdot\ls]$ is the quadratic form defined in~\eqref{def:effectiveGenerator}.
Differentiating this quantity with respect to time yields (\cfr~\eqref{def:generator})
\begin{equation}\label{eq:startGronwall}
    \frac{d}{d\ls t} \!\left(\mathbb{E}_{\,\mathcal{U}_{\varrho, L}(t)\ls \xi}[\ls \mathcal{N}\ls ] + \mathcal{G}_{\varrho,\ls L}(t)[\ls \mathcal{U}_{\varrho,\ls L}(t)\ls \xi]\right)=-i\,\mathrm{ad}_{\mathcal{N}}\big(\mathcal{L}_{\varrho,\ls L}(t)\mspace{-0.75mu}\big)[\ls \mathcal{U}_{\varrho,\ls L}(t)\ls \xi]+\dot{\mathcal{G}}_{\varrho,\ls L}(t)[\ls \mathcal{U}_{\varrho,\ls L}(t)\ls \xi],
\end{equation}
where $\dot{\mathcal{G}}_{\varrho,\ls L}(t)[\ls \cdot\ls ]$ is defined in~\eqref{eq:derivativeEffectiveGenerator} and for all $\psi\in\fdom{\mathrm{ad}_{\mathcal{N}}\big(\mathcal{L}_{\varrho,\ls L}(t)}\supseteq\dom{\mathcal{N}}$
\begin{equation}\label{def:commutatorNGenerator}
    \begin{split}
        \mathrm{ad}_{\mathcal{N}}\big(\mathcal{L}_{\varrho,\ls L}(t)\mspace{-0.75mu}\big)[\psi]\vcentcolon=&\:\frac{2\ls i}{\varrho}\,\Im\!\integrate[\Lambda^2_L]{V_L(\vec{x}\nls -\nls \vec{y})\,\Psi^{\ls t}_{\!\varrho,\ls L}(\vec{x})\Psi^{\ls t}_{\!\varrho,\ls L}(\vec{y})\,\scalar{a_{\vec{y}}a_{\vec{x}}\psi}{\psi};\!d\vec{x}d\vec{y}}\,+\\
        &+\frac{2\ls i}{\varrho}\,\Im\!\integrate[\Lambda^2_L]{V_L(\vec{x}\nls -\nls \vec{y})\,\Psi^{\ls t}_{\!\varrho,\ls L}(\vec{y})\,\scalar{a_{\vec{y}}a_{\vec{x}}\psi}{a_{\vec{x}}\psi};\!d\vec{x}d\vec{y}}.
    \end{split}
\end{equation}
This result can be proven by restricting $\xi$ to a proper core domain so that the commutators $-i\ls [\mathcal{N},\mathcal{L}_{\varrho,\ls L}(t)]$ and $-i\ls [\mathcal{G}_{\varrho,\ls L}(t), \mathcal{L}_{\varrho,\ls L}(t)]=0$ can be evaluated.
The generalisation to $\xi\in\fdom{\mathcal{H}_{\varrho,\ls L}}\cap\dom{\mathcal{N}}$ (the space where a quasi-canonical coherent state can be energetically quasi-self-consistent) follows from a density argument.
The first step to control the fluctuation number is to find a proper upper bound for the r.h.s. of equation~\eqref{eq:startGronwall} in order to establish a Gr\"onwall inequality.
\begin{lemma}\label{th:numberPlusGeneratorGronwall}
    Take into account Assumptions~\ref{ass:initialBEC},~\ref{ass:tailCondition}, and~\ref{ass:kineticTailCondition}.
    Then, for every $T>0$ there exists $\omega_{\varrho,\ls L}(T)\nls >\nls 0$ satisfying $\limsup\limits_{\varrho\to\infty}\limsup\limits_{L\to\infty}\,\omega_{\varrho,\ls L}(T)<\infty$ such that for all $\xi\nls \in\nls \fdom{\mathcal{H}_{\varrho,\ls L}}\cap\dom{\mathcal{N}}$, $\varrho, L >0$, and $t\in[0,T],$
    $$\mathbb{E}_{\,\mathcal{U}_{\varrho, L}(t)\ls \xi}[\ls \mathcal{N}\ls ] + \abs*{\mathcal{G}_{\varrho,\ls L}(t)[\ls \mathcal{U}_{\varrho,\ls L}(t)\ls \xi]}\leq e^{\omega_{\varrho, L}(T)\,t}\big(\,\mathbb{E}_{\,\xi}[\ls \mathcal{N}\ls ] + \abs*{\mathcal{G}_{\varrho,\ls L}(0)[\xi]}\nls \big)+\left(e^{\omega_{\varrho, L}(T)\,t}\nls -1\right)\nls\tfrac{\norm{\Psi_{\!\varrho, L}}[2]^2\nls}{\varrho}\ls\norm{\xi}^2,$$
    where $\mathcal{G}_{\varrho,\ls L}(t)[\ls \cdot\ls ]$ is the Hermitian quadratic form defined in~\eqref{def:effectiveGenerator}, and $\mathcal{U}_{\varrho, L}(t)$ is the fluctuation dynamics introduced in~\eqref{def:fluctuationDynamics1}, with $\Psi^{\ls t}_{\!\varrho,\ls L}\!\in\mathfrak{A}^2(\Lambda_L)$ solving the Hartree equation~\eqref{eq:HartreePDE}.
    \begin{proof}
        This result extends that of \cite[Lemma 6.1]{FeKo25} to every compact time interval.\newline
        There, the inequality contained in~\cite[equation (6.6)]{FeKo25} is proven by means of Proposition~\ref{th:generatorTermsAPEstimates}, and Corollaries~\ref{th:generatorAPEstimate},~\ref{th:generatorDerivativeAPEstimates}.
        According to such an inequality, for all $t$ in an arbitrary compact time interval $[0,T]$,
        \begin{align}
            \abs*{\mspace{-0.75mu}\left(\nls-i\ls\ts\mathrm{ad}_{\mathcal{N}}\big(\mathcal{L}_{\varrho,\ls L}(t)\mspace{-0.75mu}\big)\nls +\dot{\mathcal{G}}_{\varrho,\ls L}(t)\!\right)\!\nls [\,\mathcal{U}_{\varrho,\ls L}(t)\ls \xi]}\nls &\leq \: \abs*{\mathrm{ad}_{\mathcal{N}}\big(\mathcal{L}_{\varrho,\ls L}(t)\mspace{-0.75mu}\big)[\,\mathcal{U}_{\varrho,\ls L}(t)\ls \xi]}+\abs{\dot{\mathcal{G}}_{\varrho,\ls L}(t)[\,\mathcal{U}_{\varrho,\ls L}(t)\ls \xi]}\nonumber\\
            &\mspace{-174mu}\leq
            \!\left[\ls \tfrac{4}{\varrho^3}\!\left(2\ls \mathfrak{b}+\norm{V_L}[2]^2\right)\nls \mathfrak{b}^2\norm{\Psi^{\ls t}_{\!\varrho,\ls L}}[\mathfrak{A}^0(\Lambda_L)]^6\!+\tfrac{4\ls\mathfrak{b}^2}{\varrho^2}\norm{\Psi^{\ls t}_{\!\varrho,\ls L}}[\mathfrak{A}^0(\Lambda_L)]^4+\right.\nonumber\\
            &\mspace{-150mu} +\tfrac{1}{\varrho}\!\left(16\ls \mathfrak{b}+\tfrac{33}{8}\ls \norm{V_L}[2]^2\right)\!\norm{\Psi^{\ls t}_{\!\varrho,\ls L}}[\mathfrak{A}^0(\Lambda_L)]^2\nls+\tfrac{4}{\varrho}\!\left(2\ls \mathfrak{b}+\norm{V_L}[2]^2\right)\!\norm{\Delta\nts\Psi^{\ls t}_{\!\varrho,\ls L}}[\mathfrak{A}^0(\Lambda_L)]^2+\\
            &\mspace{-150mu}\left.+\,\tfrac{6\ls \mathfrak{b}}{\varrho}\norm{\Psi^{\ls t}_{\!\varrho,\ls L}}[\mathfrak{A}^0(\Lambda_L)] \norm{\Delta\nts\Psi^{\ls t}_{\!\varrho,\ls L}}[\mathfrak{A}^0(\Lambda_L)]\right]\nls \mathbb{E}_{\,\mathcal{U}_{\varrho, L}(t)\ls \xi}[\ls \mathcal{N}\ls ]\ls +\abs*{\mathcal{G}_{\varrho,\ls L}(t)[\ls \mathcal{U}_{\varrho,\ls L}(t)\ls \xi]}+\tfrac{\vphantom{|_{p_1}}\norm{\Psi_{\!\varrho, L}}[2]^2\nls}{\varrho}\,  \norm{\xi}^2.\nonumber
        \end{align}
        The time-dependent function in the square brackets can be bounded from above by taking the supremum over $t\in[0,T]$.
        Hereafter, $T\longmapsto h_{\varrho,\ls L}(T)$ denotes such a nondecreasing function, which satisfy
        $$\limsup_{\varrho\to\infty}\limsup_{L\to\infty} h_{\varrho, L}(T)<\infty,\qquad\forall T>0,$$
        as a consequence of Lemma~\ref{th:uniformGWP} (the $L^2$-norm of the potential is bounded in $L$, as pointed out in Remark~\ref{rmk:potentialL2}).
        Thus,
        $$\abs*{\mspace{-0.75mu}\left(\nls-i\ls\ts\mathrm{ad}_{\mathcal{N}}\big(\mathcal{L}_{\varrho,\ls L}(t)\mspace{-0.75mu}\big)\nls +\dot{\mathcal{G}}_{\varrho,\ls L}(t)\!\right)\!\nls [\,\mathcal{U}_{\varrho,\ls L}(t)\ls \xi]}\nls \leq \omega_{\varrho,\ls L}(T)\!\left(\mathbb{E}_{\,\mathcal{U}_{\varrho, L}(t)\ls \xi}[\ls \mathcal{N}\ls ]+\abs*{\mathcal{G}_{\varrho,\ls L}(t)[\ls \mathcal{U}_{\varrho,\ls L}(t)\ls \xi]}+\tfrac{\norm{\Psi_{\!\varrho, L}}[2]^2\nls}{\varrho}\,  \norm{\xi}^2\nls \right)\!,$$
        where
        \begin{equation}
            \omega_{\varrho,\ls L}(T)\vcentcolon=\max\{1,h_{\varrho,\ls L}(T)\}
        \end{equation}
        satisfies $\limsup\limits_{\varrho\to\infty}\limsup\limits_{L\to\infty} \,\omega_{\varrho,\ls L}(T)<\infty$, because the limit superior commutes with nondecreasing, continuous functions such as $\max\{1, \ls \cdot\ls \}$.

        \smallskip

        \noindent Now, suppose $\xi\in\fdom{\mathcal{H}_{\varrho,\ls L}}\cap\dom{\mathcal{N}}$ is such that $\mathcal{G}_{\varrho,\ls L}(t)[\,\mathcal{U}_{\varrho,\ls L}(t)\ls \xi]=0$.
        In this case,
        $$\frac{d}{d\ls t} \,\mathbb{E}_{\,\mathcal{U}_{\varrho, L}(t)\ls \xi}[\ls \mathcal{N}\ls ] = -i\,\mathrm{ad}_{\mathcal{N}}\big(\mathcal{L}_{\varrho,\ls L}(t)\mspace{-0.75mu}\big)[\ls \mathcal{U}_{\varrho,\ls L}(t)\ls \xi]\leq \omega_{\varrho,\ls L}(T)\! \left(\mathbb{E}_{\,\mathcal{U}_{\varrho, L}(t)\ls \xi}[\ls \mathcal{N}\ls ] + \tfrac{\norm{\Psi_{\!\varrho, L}}[2]^2\nls}{\varrho}\,\norm{\xi}^2\right)$$
        and Gr\"onwall's lemma provides the result (one trivially has $0\nls \leq\nls  \abs{\mathcal{G}_{\varrho,\ls L}(0)[\xi]}$).\newline
        Finally, in case $\mathcal{G}_{\varrho,\ls L}(t)[\,\mathcal{U}_{\varrho,\ls L}(t)\ls \xi]\neq 0$, the following holds
        $$\frac{d}{d\ls t}\abs*{\mathcal{G}_{\varrho,\ls L}(t)[\,\mathcal{U}_{\varrho,\ls L}(t)\ls \xi]} \leq \abs*{\frac{d}{d\ls t}\, \mathcal{G}_{\varrho,\ls L}(t)[\,\mathcal{U}_{\varrho,\ls L}(t)\ls \xi]}=\abs*{\dot{\mathcal{G}}_{\varrho,\ls L}(t)[\,\mathcal{U}_{\varrho,\ls L}(t)\ls \xi]}\nls .$$
        Hence,
        \begin{align*}
            \frac{d}{d\ls t}\!\left(\mathbb{E}_{\,\mathcal{U}_{\varrho, L}(t)\ls \xi}[\ls \mathcal{N}\ls ]+\abs*{\mathcal{G}_{\varrho,\ls L}(t)[\,\mathcal{U}_{\varrho,\ls L}(t)\ls \xi]}\right)\!&\leq \abs*{\mathrm{ad}_{\mathcal{N}}\big(\mathcal{L}_{\varrho,\ls L}(t)\mspace{-0.75mu}\big)[\,\mathcal{U}_{\varrho,\ls L}(t)\ls \xi]}+\abs*{\dot{\mathcal{G}}_{\varrho,\ls L}(t)[\,\mathcal{U}_{\varrho,\ls L}(t)\ls \xi]}\\
            &\leq \omega_{\varrho,\ls L}(T)\!\left(\mathbb{E}_{\,\mathcal{U}_{\varrho, L}(t)\ls \xi}[\ls \mathcal{N}\ls ]+\abs*{\mathcal{G}_{\varrho,\ls L}(t)[\ls \mathcal{U}_{\varrho,\ls L}(t)\ls \xi]}+\tfrac{\norm{\Psi_{\!\varrho, L}}[2]^2\nls}{\varrho}\,  \norm{\xi}^2\nls \right)\!.
        \end{align*}
        Also in this case, Gr\"onwall's lemma yields the result.

    \end{proof}
\end{lemma}
The remaining results now follow.
\begin{proof}[Proof of Lemma~\ref{th:fluctuationsNumber}]
    This result is a direct consequence of Lemma~\ref{th:numberPlusGeneratorGronwall} and Proposition~\ref{th:energyOfVoid}.
    Its proof can be found in~\cite[Lemma 2.2]{FeKo25}; however, since this lemma is, in turn, the reason why the main theorem holds true, the details are provided below.\newline
    Owing to Lemma~\ref{th:numberPlusGeneratorGronwall},
    $$\mathbb{E}_{\,\mathcal{U}_{\varrho, L}(t)\ls \xi_{\varrho, L}}[\ls \mathcal{N}\ls ]\leq e^{\omega_{\varrho, L}(T)\,t}\big(\,\mathbb{E}_{\,\xi_{\varrho, L}}[\ls \mathcal{N}\ls ] + \abs*{\mathcal{G}_{\varrho,\ls L}(0)[\xi_{\varrho,\ls L}]}\nls \big)+\left(e^{\omega_{\varrho, L}(T)\,t}\nls -1\right)\nls\tfrac{\norm{\Psi_{\!\varrho, L}}[2]^2\nls}{\varrho},$$
    where $\omega_{\varrho,\ls L}(T)$ fulfils  $\,\limsup\limits_{\varrho\to\infty}\limsup\limits_{L\to\infty}\,\omega_{\varrho,\ls L}(T)\!<\nls\infty$ for all $T>0$.
    By Corollary~\ref{th:generatorAPEstimate}, the r.h.s. of the previous inequality can be controlled from above in terms of the expected energy and the expected number of the quasi-vacuum state.
    More precisely, for all $\psi\nls \in\nls \fdom{\mathcal{H}_{\varrho,\ls L}}\cap\dom{\mathcal{N}}$ and $\varepsilon\nls >\nls 0$
    \begin{equation}
        \abs*{\mathcal{G}_{\varrho,\ls L}(0)[\psi]}\leq (1\nls +\nls \varepsilon)\ls \mathcal{H}_{\varrho,\ls L}[\psi]+\!\left[\left(3+\tfrac{2}{\varepsilon}\right)\nls \norm{V_L}[1]+\tfrac{1}{4}\ls \norm{V_L}[2]^2\right]\nls \tfrac{\norm{\Psi_{\!\varrho, L}}[\infty]^2\!\nls }{\varrho}\;\mathbb{E}_{\,\psi}[\ls \mathcal{N}\ls ]+\tfrac{\norm{\Psi_{\!\varrho, L}}[2]^2\nls}{\varrho}\ls\norm{\psi}^2.
    \end{equation}
    For the sake of simplicity, take $\varepsilon=1$.
    Thus, recalling $\norm{V_L}[1]\leq \FT{V}_\infty(\vec{0})=\mathfrak{b}$
    $$\mathbb{E}_{\,\mathcal{U}_{\varrho, L}(t)\ls \xi_{\varrho, L}}\nts[\ls \mathcal{N}\ls ]\!\leq\nls e^{\omega_{\varrho, L}\nts(T)\ls t}\!\left[\ts 2\ls \mathcal{H}_{\varrho,\ls L}[\xi_{\varrho,\ls L}]\nts+\nls \left(\! \left(5\ls \mathfrak{b}\nts+\nts\tfrac{1}{4}\ts \norm{V_L}[2]^2\right)\nls \tfrac{\vphantom{|_{p_1}}\norm{\Psi_{\!\varrho, L}}[\infty]^2\nls\!}{\varrho}\nts+\nls 1\nls\right)\nls \mathbb{E}_{\,\xi_{\varrho, L}}\nts[\ls \mathcal{N}\ls ]\right]\nts +\nts \left(2\ls e^{\omega_{\varrho, L}\nts(T)\ls t}\!\nts -\nls 1\nls\right)\!\tfrac{\norm{\Psi_{\!\varrho, L}}[2]^2\nls}{\varrho}\nts.$$
    Since, both $\norm{V_L}[2]$ and $\tfrac{\norm{\Psi_{\!\varrho, L}}[\infty]\!}{\sqrt{\varrho\ls }}$ are finite in the iterated high-density thermodynamic limit (see Remark~\ref{rmk:potentialL2} and Proposition~\ref{th:goodInitialDatum}, item~\textit{i)-(a)}), Proposition~\ref{th:energyOfVoid} -- whose conditions are satisfied in light of Assumption~\ref{ass:energyConsistence} and Proposition~\ref{th:goodInitialDatum} -- proves that the r.h.s. of the previous inequality is much smaller than $\varrho L^3$.

\end{proof}
\begin{proof}[Proof of Theorem~\ref{th:gamma1Convergence}]
    Once Lemma~\ref{th:fluctuationsNumber} is established, the result follows from standard arguments.
    However, such an argument is presented in full for the reader's convenience.\newline
    Consider the following identity between integral kernels:
    \begin{equation}\label{eq:gamma1MinusLimit}
    \begin{split}
        \gamma^{(1)}_{\varphi^{\ls t}_{\nls\varrho, L}}\!(\vec{x},\vec{y})-\frac{\Psi^{\ls t}_{\!\varrho,\ls L}(\vec{x}) \ls \conj*{\Psi^{\ls t}_{\!\varrho,\ls L}(\vec{y})}}{\norm{\mathcal{N}^{\frac{1}{2}}\mathcal{W}(\Psi_{\!\varrho,\ls L})\ls \xi_{\varrho,\ls L}}^2}=&\:\frac{\scalar{\ls a_{\vec{y}}\,\mathcal{U}_{\varrho,\ls L}(t)\ls \xi_{\varrho,\ls L}}{a_{\vec{x}}\,\mathcal{U}_{\varrho,\ls L}(t)\ls \xi_{\varrho,\ls L}}}{\norm{\mathcal{N}^{\frac{1}{2}}\mathcal{W}(\Psi_{\!\varrho,\ls L})\ls \xi_{\varrho,\ls L}}^2}\ls +\\
        &+\Psi^{\ls t}_{\!\varrho,\ls L}(\vec{x})\,\frac{\scalar{a_{\vec{y}}\,\mathcal{U}_{\varrho,\ls L}(t)\ls \xi_{\varrho,\ls L}}{\mathcal{U}_{\varrho,\ls L}(t)\ls \xi_{\varrho,\ls L}}}{\norm{\mathcal{N}^{\frac{1}{2}}\mathcal{W}(\Psi_{\!\varrho,\ls L})\ls \xi_{\varrho,\ls L}}^2}\ls +\\
        &+\conj*{\Psi^{\ls t}_{\!\varrho,\ls L}(\vec{y})}\,\frac{\scalar{\ls \mathcal{U}_{\varrho,\ls L}(t)\ls \xi_{\varrho,\ls L}}{a_{\vec{x}}\,\mathcal{U}_{\varrho,\ls L}(t)\ls \xi_{\varrho,\ls L}}}{\norm{\mathcal{N}^{\frac{1}{2}}\mathcal{W}(\Psi_{\!\varrho,\ls L})\ls \xi_{\varrho,\ls L}}^2}.
    \end{split}
    \end{equation}
    Taking the Hilbert--Schmidt norms of the associated operators, %
    \hide{applying the generalised triangle inequality for higher powers on the r.h.s.
    \begin{equation}
        \bigg\lvert\sum_{i\ls =1}^n a_i\bigg\rvert^p\ns \leq n^{p-1}\sum_{i\ls =1}^n\, \abs{a_i}^p,\qquad \{a_i\}_{i\ls =1}^n\!\subset\C,\, p\geq 1,
    \end{equation}
    }%
    and recalling
    \begin{equation}\label{eq:NumberFromIntegral}
        \norm{\mathcal{N}^\frac{1}{2}\psi}^2=\integrate[\Lambda_L]{\norm{a_{\vec{x}} \psi}^2; d\vec{x}},\qquad \forall \psi\in\fdom{\mathcal{N}},
    \end{equation}
    yield
    $$\norm*{\gamma^{(1)}_{\varphi^{\ls t}_{\nls\varrho, L}}\!\nls -\tfrac{\lvert\Psi^{\ls t}_{\!\nls\varrho, L}\rangle\langle \Psi^{\ls t}_{\!\nls\varrho, L}\rvert}{\vphantom{|^{|^1}}\norm{\mathcal{N}^{\ts\infrac{1}{2}}\mathcal{W}(\Psi^{\ls 0}_{\!\nls\varrho, L})\ls \xi_{\varrho, L}}^2\!\nls }\ls }[\mathrm{HS}]\!\leq\tfrac{\varrho L^3}{\norm{\vphantom{|^{|^1}}\mathcal{N}^{\ts\infrac{1}{2}}\mathcal{W}(\Psi^{\ls 0}_{\!\nls\varrho, L})\ls\xi_{\varrho, L}}^2\!\nls }\,\sqrt{\tfrac{3}{(\varrho L^3)^2\!\nls }\nls \left(\mathbb{E}_{\,\mathcal{U}_{\varrho, L}(t)\ls \xi_{\varrho, L}}[\ls \mathcal{N}\ls ]\right)^{\!2}\!\nls +\tfrac{6}{\varrho L^3}\,\mathbb{E}_{\,\mathcal{U}_{\varrho, L}(t)\ls \xi_{\varrho, L}}[\ls\mathcal{N}\ls ]\ls }\ls .$$
    Since $\xi_{\varrho,\ls L}\!\in\nls \fdom{\mathcal{H}_{\varrho,\ls L}}\cap\dom{\mathcal{N}}$ is a quasi-vacuum state with respect to $\Psi^{\ls 0}_{\varrho,\ls L}$, the vector $\mathcal{W}(\Psi^{\ls 0}_{\!\varrho,\ls L})\ls \xi_{\varrho,\ls L}$ is a quasi-coherent state.
    Therefore, due to Lemma~\ref{th:fluctuationsNumber}
    \begin{equation}
        \lim_{\varrho\to\infty}\limsup_{L\to\infty}\norm*{\gamma^{(1)}_{\varphi^{\ls t}_{\nls\varrho, L}}\!\nls -\tfrac{\lvert\Psi^{\ls t}_{\!\nls\varrho, L}\rangle\langle \Psi^{\ls t}_{\!\nls\varrho, L}\rvert}{\vphantom{|^{|^1}}\norm{\mathcal{N}^{\ts\infrac{1}{2}}\mathcal{W}(\Psi^{\ls 0}_{\!\nls\varrho, L})\ls \xi_{\varrho, L}}^2\!\nls }\ls }[\mathrm{HS}]\!=0.
    \end{equation}
    Finally, one has
    \begin{align*}
        \norm*{\gamma^{(1)}_{\varphi^{\ls t}_{\nls\varrho, L}}\!\nls -\tfrac{\lvert\Psi^{\ls t}_{\!\nls\varrho, L}\rangle\langle \Psi^{\ls t}_{\!\nls\varrho, L}\rvert}{\vphantom{|^|}\norm{\Psi^{\ls t}_{\!\nls\varrho, L}}[2]^2}}[\mathrm{HS}]\!\leq &\, \norm*{\gamma^{(1)}_{\varphi^{\ls t}_{\nls\varrho, L}}\!\nls -\tfrac{\lvert\Psi^{\ls t}_{\!\nls\varrho, L}\rangle\langle \Psi^{\ls t}_{\!\nls\varrho, L}\rvert}{\vphantom{|^{|^1}}\norm{\mathcal{N}^{\ts\infrac{1}{2}}\mathcal{W}(\Psi^{\ls 0}_{\!\nls\varrho, L})\ls \xi_{\varrho, L}}^2\!\nls }\ls }[\mathrm{HS}]\ns +\, \abs*{\tfrac{\norm{\Psi^{\ls 0}_{\!\nls\varrho, L}}[2]^2}{\vphantom{|^{|^1}}\norm{\mathcal{N}^{\ts\infrac{1}{2}}\mathcal{W}(\Psi^{\ls 0}_{\!\nls\varrho, L})\ls \xi_{\varrho, L}}^2\!\nls }-1\ls}\\
        = & \, \norm*{\gamma^{(1)}_{\varphi^{\ls t}_{\nls\varrho, L}}\!\nls -\tfrac{\lvert\Psi^{\ls t}_{\!\nls\varrho, L}\rangle\langle \Psi^{\ls t}_{\!\nls\varrho, L}\rvert}{\vphantom{|^{|^1}}\norm{\mathcal{N}^{\ts\infrac{1}{2}}\mathcal{W}(\Psi^{\ls 0}_{\!\nls\varrho, L})\ls \xi_{\varrho, L}}^2\!\nls }\ls }[\mathrm{HS}]\ns +\, \abs*{\tfrac{\norm{\Psi_{\!\nls\varrho, L}}[2]^2}{\vphantom{\Big|}\norm{\Psi_{\!\nls\varrho, L}}[2]^2\ls +\ls\scalar{\xi_{\varrho, L}}{\big(\mathcal{N}+\ls\adj{a}(\Psi_{\!\nls\varrho, L})\ls +\ls a(\Psi_{\!\nls\varrho, L})\big)\ls \xi_{\varrho, L}}}-1\ls}\\
        =&\, \norm*{\gamma^{(1)}_{\varphi^{\ls t}_{\nls\varrho, L}}\!\nls -\tfrac{\lvert\Psi^{\ls t}_{\!\nls\varrho, L}\rangle\langle \Psi^{\ls t}_{\!\nls\varrho, L}\rvert}{\vphantom{|^{|^1}}\norm{\mathcal{N}^{\ts\infrac{1}{2}}\mathcal{W}(\Psi^{\ls 0}_{\!\nls\varrho, L})\ls \xi_{\varrho, L}}^2\!\nls }\ls }[\mathrm{HS}]\ns +\, \tfrac{\abs*{\scalar{\xi_{\varrho, L}}{\big(\mathcal{N}+\ls\adj{a}(\Psi_{\!\nls\varrho, L})\ls +\ls a(\Psi_{\!\nls\varrho, L})\big)\ls \xi_{\varrho, L}}}}{\vphantom{\Big |}\norm{\Psi_{\!\nls\varrho, L}}[2]^2\ls +\ls\scalar{\xi_{\varrho, L}}{\big(\mathcal{N}+\ls\adj{a}(\Psi_{\!\nls\varrho, L})\ls+\ls a(\Psi_{\!\nls\varrho, L})\big)\ls \xi_{\varrho, L}}}\\
        \leq &\,\norm*{\gamma^{(1)}_{\varphi^{\ls t}_{\nls\varrho, L}}\!\nls -\tfrac{\lvert\Psi^{\ls t}_{\!\nls\varrho, L}\rangle\langle \Psi^{\ls t}_{\!\nls\varrho, L}\rvert}{\vphantom{|^{|^1}}\norm{\mathcal{N}^{\ts\infrac{1}{2}}\mathcal{W}(\Psi^{\ls 0}_{\!\nls\varrho, L})\ls \xi_{\varrho, L}}^2\!\nls }\ls }[\mathrm{HS}]\ns +\, \tfrac{\norm{\mathcal{N}^{\ts\infrac{1}{2}}\xi_{\varrho, L}}^2\ls +\ls 2\ls\norm{\Psi_{\!\nls\varrho, L}}[2]\norm{\mathcal{N}^{\ts\infrac{1}{2}}\xi_{\varrho, L}}}{\vphantom{\Big|}\norm{\Psi_{\!\nls\varrho, L}}[2]^2\ls +\ls\scalar{\xi_{\varrho, L}}{\big(\mathcal{N}+\ls\adj{a}(\Psi_{\!\nls\varrho, L})\ls+\ls a(\Psi_{\!\nls\varrho, L})\big)\ls \xi_{\varrho, L}}},
    \end{align*}
    which vanishes in the iterated limit.
    Specifically, the upper bound in the right-hand side asymptotically behaves as
    $$\sqrt{\tfrac{6}{\varrho L^3}\,\mathbb{E}_{\,\mathcal{U}_{\varrho, L}(t)\ls \xi_{\varrho, L}}[\ls \mathcal{N}\ls ]\ls }\ls +2\ls\sqrt{\tfrac{1}{\vphantom{|^|}\norm{\Psi_{\!\nls\varrho, L}}[2]^2\nls}\,\mathbb{E}_{\ls \xi_{\varrho, L}}[\ls \mathcal{N}\ls ]\ls }\ls .$$
    Additionally, as pointed out in~\cite[Remark 1.4]{RoSc09} or~\cite[Footnote 3, p. 8]{BePoSc16}, the trace norm is controlled from above by twice the Hilbert--Schmidt norm, since $\tr\gamma^{(1)}_{\varphi^{\ls t}_{\nls\varrho, L}}\nLs=\frac{\tr\,\lvert\Psi^{\ls t}_{\!\nls\varrho, L}\rangle\langle\Psi^{\ls t}_{\!\nls\varrho, L}\rvert}{\vphantom{|^|}\norm{\Psi^{\ls t}_{\!\nls\varrho, L}}[2]^2}=1$.
    This justifies the rate of convergence discussed in Remark~\ref{rmk:rateOfConvergence}.
    
\end{proof}

\hide{\noindent\textbf{\large Declarations}

\medskip

\paragraph{Conflict of interest} No conflict of interest: the author has no financial or nonfinancial interests to disclose.
\paragraph{Data Availability} Data and code sharing is not applicable to this article, as no new data were created or analysed and no code was used in this study.
}

%-----------------------------------------
%    ###    ########  ########  ##     ## 
%   ## ##   ##     ## ##     ##  ##   ##  
%  ##   ##  ##     ## ##     ##   ## ##   
% ##     ## ########  ########     ###    
% ######### ##        ##          ## ##   
% ##     ## ##        ##         ##   ##  
% ##     ## ##        ##        ##     ## 
%-----------------------------------------

\appendix

\section{Properties of Quasi-Complete Bose--Einstein Condensates}\label{sec:qcBECproperties}

In this section, properties concerning the quantities introduced in Section~\ref{sec:qcBEC} are collected.

\smallskip

\noindent The first result states that the Weyl operator applied to a quasi-vacuum state corresponds to a quasi-canonical coherent state.
\begin{prop}\label{th:WeylCoherent}
    Consider $f_{\varrho,\ls L}\!\in\nls L^2(\Lambda_L)$ satisfying~\eqref{eq:becNormalization}, and $\Omega_{\varrho,\ls L}\!\in\nls \dom{\mathcal{N}}$ a quasi-vacuum state with respect to $f_{\varrho,\ls L}\ls $.
    Then, $\phi_{\varrho,\ls L}\!=\mathcal{W}(f_{\varrho,\ls L})\ls \Omega_{\varrho,\ls L}$ is a quasi-canonical coherent state.\newline
    Moreover, for any $g_{\varrho,\ls L}\nls \in\!L^2(\Lambda_L)$ such that $\norm{g_{\varrho,\ls L}}[2]=1$, $\phi_{\varrho,\ls L}$ is a quasi-eigenstate of $a(g_{\varrho,\ls L})$ with quasi-eigenvalue $\scalar{g_{\varrho,\ls L}}{f_{\varrho,\ls L}}[2]\ls $.
    \begin{proof}
        See~\cite[Proposition 4.1]{FeKo25}.

    \end{proof}
\end{prop}
\hide{\begin{remark}
    Item~\textit{ii)} of Definition~\ref{def:Q-Omega}  is required to prove quasi-canonical coherence in Proposition~\ref{th:WeylCoherent}, whereas the analogous weaker condition involving $\mathbb{E}_{\,\Omega_{\varrho,\ls L}}[\ls \mathcal{N}\nls +\phi(f_{\varrho,\ls L})]$ suffices only for quasi-coherence.
\end{remark}
}
Next, quasi-canonical coherent states are established to exhibit quasi-complete Bose--Einstein condensation.
\begin{prop}\label{th:eigenfunctionOfaMeansQBEC}
    Consider $f_{\varrho,\ls L}\nls \in\nls H^1(\Lambda_L)$ fulfilling~\eqref{eq:becNormalization} and
    $$\lim\limits_{\varrho\to\infty}\limsup\limits_{L\to\infty}\,\norm*{\tfrac{f_{\nls\varrho,\mspace{0.75mu} L}}{\norm{f_{\nls\varrho,\mspace{0.75mu} L}}[2]\!\nls}-\tfrac{1}{L^{3/2}}f\big(\tfrac{\vec{\cdot}}{L}\big)}[H^1(\Lambda_L)]\ns =0,\quad\text{for some}\Ls f \nls \in\! H^1(\T[3]) \Ls\text{s.t.}\Ls \norm{f}[L^2(\T[3])]=1 .$$
    Moreover, let $\phi_{\varrho,\ls L}\!\nls \in\nls \fdom{\mathcal{N}}\nls \smallsetminus\nls \ker{\mathcal{N}}$ be a quasi-eigenfunction of $a\Big(\tfrac{f_{\nls\varrho,\mspace{0.75mu} L}}{\norm{f_{\nls\varrho,\mspace{0.75mu} L}}[2]\!\nls}\Big)$ with quasi-eigenvalue $z_{\varrho,\ls L}\!\in\C$ satisfying
    $$\lim_{\varrho\to\infty}\limsup_{L\to\infty}\abs*{1-\frac{\abs{z_{\varrho,\ls L}}^2\,\norm{\phi_{\varrho,\ls L}}^2\!\nls }{\norm{\mathcal{N}^{\frac{1}{2}}\phi_{\varrho,\ls L}}^2}\,}=0.$$
    Then, $\phi_{\varrho,\ls L}$ exhibits the quasi-complete BEC $f_{\varrho,\ls L}$.
    \begin{remark}
        The assumption on the quasi-eigenvalue of the annihilation operators ensures that its square behaves the same as the expectation of the number of particles in the state $\phi_{\varrho,\ls L}$.
        This is what happens for exact canonical coherent states, where Bose--Einstein condensation occurs.
    \end{remark}
    \begin{proof}[Proof of Proposition~\ref{th:eigenfunctionOfaMeansQBEC}]
        The proof of this result can be found in~\cite[Proposition 4.4]{FeKo25}

    \end{proof}
\end{prop}
\begin{remark}\label{rmk:qcCoherentExhibitsqcBEC}
    By combining Propositions~\ref{th:WeylCoherent} and~\ref{th:eigenfunctionOfaMeansQBEC}, one obtains that $\mathcal{W}(\Psi_{\!\varrho,\ls L})\ls\xi_{\varrho,\ls L}$ exhibits quasi-complete condensation, provided that $\xi_{\varrho,\ls L}\!\in\nts\dom{\mathcal{N}}$ is a quasi-vacuum state with respect to the order parameter $\Psi_{\!\varrho,\ls L}\!\in\nls H^1(\Lambda_L)$ satisfying~\eqref{eq:becNormalization} and whose macroscopic counterpart is $\Psi\in H^1(\T[3])$.
\end{remark}

\noindent Under suitable assumptions, the expected energy of a quasi-vacuum state can be quantified.
\begin{prop}\label{th:energyOfVoid}
    Let $\Omega_{\varrho,\ls L}\!\in\nls \fdom{\mathcal{H}_{\varrho,\ls L}}\cap\dom{\mathcal{N}}$ be a quasi-vacuum state with respect to $\Phi_{\varrho,\ls L}\!\in\nls W^{2,\ls \infty}(\Lambda_L)$ satisfying~\eqref{eq:becNormalization}.
    Moreover, assume that
    \begin{enumerate}[label=\roman*), itemsep=2.5pt]
        \item $\limsup\limits_{\varrho\to\infty}\limsup\limits_{L\to\infty}\,\frac{L^{3/2}\!\nls }{\norm{\Phi_{\nls\varrho, L}}[2]\!\nls}\,\norm{\Phi_{\nls\varrho,\ls L}}[W^{2,\infty}(\Lambda_L)]\nls <\infty$;
        \item $\lim\limits_{\varrho\to\infty}\limsup\limits_{L\to\infty}\,\frac{1}{\varrho L^3}\ls \Big\lvert\mathcal{H}_{\varrho,\ls L}[\ls \mathcal{W}(\Phi_{\nls\varrho,\ls L})\ls\Omega_{\varrho,\ls L}]\nls -\mathscr{E}_{\varrho,\ls L}[\Phi_{\nls\varrho,\ls L}]\Big\rvert=0$.
    \end{enumerate}
    Then,
    $$\lim_{\varrho\to\infty}\limsup_{L\to\infty}\, \tfrac{1}{\varrho L^3} \ls\mathcal{H}_{\varrho,\ls L}[\Omega_{\varrho,\ls L}]=0.$$
    \begin{proof}
        This result has been proven in~\cite[Proposition 4.5]{FeKo25}; however, due to the central role played by this proposition, the proof is presented in detail.\newline
        Consider the quantity
        $\mathcal{H}_{\varrho,\ls L}[\ls \mathcal{W}(\Phi_{\nls\varrho,\ls L})\ls \Omega_{\varrho,\ls L}]$ and identity~\eqref{eq:HamiltonianWeylSandwich}; by Proposition~\ref{th:generatorTermsAPEstimates},
        \begin{equation*}
            \begin{split}
                \mathcal{H}_{\varrho,\ls L}[\Omega_{\varrho,\ls L}]\leq &\:\mathcal{H}[\ls \mathcal{W}(\Phi_{\varrho,\ls L})\ls \Omega_{\varrho,\ls L}]-\mathscr{E}_{\varrho,\ls L}[\Phi_{\varrho,\ls L}]+\tfrac{1}{2\ls \varrho}\mathcal{V}_{\nls L}[\Omega_{\varrho,\ls L}]+\tfrac{\,\norm{\Phi_{\nls\varrho,\mspace{0.75mu} L}}[2]^2\!}{2\ls\varrho}\, +\\
                &+\nls \left(\tfrac{7}{\varrho}\ls \norm{V_L\!\ast\nls \abs{\Phi_{\varrho,\ls L}}^2}[\infty]\nls +\tfrac{1}{2\ls \varrho}\ls \norm{V^{\ls 2}_L\nls \ast\nls \abs{\Phi_{\varrho,\ls L}}^2}[\infty]\right)\nls \mathbb{E}_{\,\Omega_{\varrho,\ls L}}[\ls \mathcal{N}\ls ]\ls +\\
                &+\left(\norm{\Delta\Phi_{\varrho,\ls L}}[\infty]\nls +\tfrac{1}{\varrho}\ls \norm{V_L\!\ast\nls \abs{\Phi_{\varrho,\ls L}}^2}[\infty]\norm{\Phi_{\varrho,\ls L}}[\infty]\right)\!\sqrt{L^3\,\mathbb{E}_{\,\Omega_{\varrho,\ls L}}[\ls \mathcal{N}\ls ]\ls }\ls .
            \end{split}
        \end{equation*}
        In the last row, the linear contribution $\mathcal{Q}^{(1)}_{\varrho,\ls L}(t)[\Omega_{\varrho,\ls L}]$ coming from~\eqref{eq:HamiltonianWeylSandwich} has been estimated.
        Then, making use of Young's inequality for convolutions and recalling $\norm{V_L}[1]\nls \leq\nls  \FT{V}_\infty(\vec{0})=\mathfrak{b}$,
        \begin{align*}
                \mathcal{H}_{\varrho,\ls L}[\Omega_{\varrho,\ls L}]\leq &\:\mathcal{H}[\ls \mathcal{W}(\Phi_{\varrho,\ls L})\ls \Omega_{\varrho,\ls L}]-\mathscr{E}_{\varrho,\ls L}[\Phi_{\varrho,\ls L}]+\tfrac{1}{2}\mathcal{H}_{\varrho,\ls L}[\Omega_{\varrho,\ls L}]+\tfrac{\,\norm{\Phi_{\nls\varrho,\mspace{0.75mu} L}}[2]^2\!}{2\ls\varrho}\, +\\
                &+\nls \left(7\ls \mathfrak{b}\ls \tfrac{\norm{\Phi_{\varrho,\ls L}}[\infty]^2\!\nls }{\varrho}\nls +\tfrac{\norm{V_L}[2]^2}{2}\,\tfrac{\norm{\Phi_{\varrho,\ls L}}[\infty]^2\!\nls }{\varrho}\right)\nls \mathbb{E}_{\,\Omega_{\varrho,\ls L}}[\ls \mathcal{N}\ls ]\ls +\\
                &+\left(\tfrac{\norm{\Delta\Phi_{\varrho,\ls L}}[\infty]\!\nls }{\sqrt{\varrho\ls }}\nls +\mathfrak{b}\ls \tfrac{\norm{\Phi_{\varrho,\ls L}}[\infty]^3\!\nls }{\varrho^{\ls 3/2}}\right)\!\sqrt{\varrho L^3\,\mathbb{E}_{\,\Omega_{\varrho,\ls L}}[\ls \mathcal{N}\ls ]\ls }\\[5pt]
                \implies \frac{1}{\varrho L^3}\ls \mathcal{H}_{\varrho,\ls L}[\Omega_{\varrho,\ls L}]\leq &\:\tfrac{2}{\varrho L^3\!\nls }\abs*{\mathcal{H}[\ls \mathcal{W}(\Phi_{\varrho,\ls L})\ls \Omega_{\varrho,\ls L}]-\mathscr{E}_{\varrho,\ls L}[\Phi_{\varrho,\ls L}]}+\tfrac{1}{\varrho}\tfrac{\,\norm{\Phi_{\nls\varrho,\mspace{0.75mu} L}}[2]^2\!}{\varrho L^3}\, +\\
                &+\nls \left(14\ls \mathfrak{b}+\norm{V_L}[2]^2\right)\nls \tfrac{L^3\,\norm{\Phi_{\varrho,\ls L}}[\infty]^2\!\nls }{\norm{\Phi_{\nls\varrho,\mspace{0.75mu} L}}[2]^2}\,\tfrac{\norm{\Phi_{\nls\varrho,\mspace{0.75mu} L}}[2]^4}{\vphantom{|^|}(\varrho L^3)^2}\,\tfrac{\mathbb{E}_{\,\Omega_{\varrho,\ls L}}[\ls \mathcal{N}\ls ]}{\vphantom{|^|}\norm{\Phi_{\nls\varrho,\mspace{0.75mu} L}}[2]^2}\ls +\\
                &+2\nls \left(\tfrac{L^{3/2}\,\norm{\Delta\Phi_{\varrho,\ls L}}[\infty]\!\nls }{\vphantom{|^|}\norm{\Phi_{\nls\varrho,\mspace{0.75mu} L}}[2]}\nls +\mathfrak{b}\ls \tfrac{L^{9/2}\,\norm{\Phi_{\varrho,\ls L}}[\infty]^3\!\nls }{\norm{\Phi_{\nls\varrho,\mspace{0.75mu} L}}[2]^3}\ls\tfrac{\norm{\Phi_{\nls\varrho,\mspace{0.75mu} L}}[2]^2}{\varrho L^3}\right)\!\tfrac{\norm{\Phi_{\nls\varrho,\mspace{0.75mu} L}}[2]^2}{\varrho L^3} \sqrt{\tfrac{\mathbb{E}_{\,\Omega_{\varrho,\ls L}}[\ls \mathcal{N}\ls ]}{\vphantom{|^|}\norm{\Phi_{\nls\varrho,\mspace{0.75mu} L}}[2]^2}\ls }\ls .
        \end{align*}
        Hypotheses~\textit{i)} and \textit{ii)} ensure that the r.h.s. of the previous inequality vanishes in the iterated limit, as $\Omega_{\varrho,\ls L}$ is a quasi-vacuum state with respect to $\Phi_{\varrho,\ls L}$.
        
    \end{proof}
\end{prop}
\begin{remark}\label{rmk:potentialL2}
    In the proof of the previous proposition, the boundedness of the sequence $\{\norm{V_L}[2]\}_{L>\ls 0}$ was taken for granted.
    This is indeed the case, as an immediate interpolation estimate yields
    $$\norm{V_L}[2]\leq \nls \sqrt{\norm{V_L}[1]\norm{V_L}[\infty]\!\nls }\:\leq\nls \sqrt{\,\mathfrak{b}\ls \norm{V_\infty}[L^\infty(\R^3)]\!\nls }\;+O(L^{-3-\delta_1}).$$
    \hide{This is already enough, but for the sake of completeness, this estimate can be refined as follows
    \begin{align*}
        \norm{V_L}[2]^2&=\sum_{\mathclap{\vec{n},\ls\vec{m}\ls\in\,\Z^3}}\quad\integrate[\Lambda_L\nts+\ts\vec{n}L]{V_\infty(\vec{y})\ls V_\infty\big(\vec{y}+\nts(\vec{n}\nls-\nls\vec{m})L\big); d\vec{y}}=\sum_{\vec{k}\ls\in\,\Z^3}\integrate[\R^3]{V_\infty(\vec{y})\ls V_\infty(\vec{y}-\vec{k}L);d\vec{y}}\\[-5pt]
        &=\norm{V_\infty}[L^2(\R^3)]^2\nls+\sum_{\mathclap{\substack{\vec{k}\ls \in\,\Z^3 \ls :\\[1.5pt] \vec{k}\ls \neq\ls  \vec{0}}}}\;\left[\integrate[\abs{\vec{y}}\ls \leq\ls \abs{\vec{k}}L/2]{V_\infty(\vec{y})\ls V_\infty(\vec{y}\nls -\nls \vec{k}L); d\vec{y}}\,+\nls\integrate[\abs{\vec{y}}\ls >\ls \abs{\vec{k}}L/2]{V_\infty(\vec{y})\ls V_\infty(\vec{y}\nls -\nls \vec{k}L);d\vec{y}}\right]\\[-7.5pt]
        &\leq \norm{V_\infty}[L^2(\R^3)]^2\nls+\sum_{\mathclap{\substack{\vec{k}\ls \in\,\Z^3 \ls :\\[1.5pt] \vec{k}\ls \neq\ls  \vec{0}}}}\;\left[\integrate[\abs{\vec{y}}\ls \leq\ls \abs{\vec{k}}L/2]{V_\infty(\vec{y})\,\frac{C}{(1+\abs{\vec{k}L\nls -\nls \vec{y}})^{\ls 3\ls +\ls \delta_1}\nquad}\quad;d\vec{y}}\!\nls+\nls\integrate[\abs{\vec{y}}\ls >\ls \abs{\vec{k}}L/2]{V_\infty(\vec{y}\nls -\nls \vec{k}L)\,\frac{C}{(1+\abs{\vec{y}})^{\ls 3\ls +\ls \delta_1}\nquad}\quad;d\vec{y}}\!\right]\\[-5pt]
        &\leq\norm{V_\infty}[L^2(\R^3)]^2\nls +2\ls \mathfrak{b}\sum_{\mathclap{\substack{\vec{k}\ls \in\,\Z^3 \ls :\\[1.5pt] \vec{k}\ls \neq\ls  \vec{0}}}}\:\frac{C}{(1+\abs{\vec{k}}L/2)^{\ls 3\ls +\ls \delta_1}\nquad}\quad\leq \norm{V_\infty}[L^2(\R^3)]^2\nls +O(L^{-3-\delta_1}).
    \end{align*}
    }
\end{remark}
The last result concerns the characterisation of those cases where quasi-complete Bose--Einstein condensation occurs in momentum states.
\begin{prop}\label{th:BECmomentumCharacterisation}
    Let $\psi_{\varrho,\ls L}\!\in\nls \fdom{\mathcal{N}}\nls \smallsetminus\nls \ker{\mathcal{N}}$ with $\norm{\psi_{\varrho,\ls L}}\nls =\nls 1$ exhibit the quasi-complete Bose--Einstein condensate $\Phi_{\!\varrho,\ls L}\!\in\nls H^1(\Lambda_L)$ with associated macroscopic counterpart $\Phi\in H^1(\T[3])$.
    Then,
    $$\Phi(\vec{y}) = e^{2\pi \ls i\,\vec{k}_0\ls\cdot\,\vec{y}\,+\,i\ls\vartheta}\Ls\text{for some}\;\vec{k}_0\!\in\nls\Z^3\nls,\ls\vartheta\nts\in\nls [0,2\pi) \Ls\iff\Ls \lim_{\varrho\to\infty}\limsup_{L\to\infty}\norm*{\gamma^{(1)}_{\psi_{\varrho, L}}\ns -\langle\gamma^{(1)}_{\psi_{\varrho, L}}\rangle}[\mathrm{HS}]\!=0,$$
    where the integral kernel of $\langle\gamma^{(1)}_{\psi_{\varrho, L}}\rangle\in\schatten{1}[L^2(\Lambda_L)]$ is
    \begin{equation*}%\label{def:traslationInvariantProj}
        \langle\gamma^{(1)}_{\psi_{\varrho, L}}\rangle(\vec{x},\vec{y})\vcentcolon=\frac{1}{L^3}\integrate[\Lambda_L]{\gamma^{(1)}_{\psi_{\varrho, L}}(\vec{x}\nls +\nls\vec{z},\vec{y}\nls +\nls\vec{z}); d\vec{z}},\qquad \vec{x},\vec{y}\in\Lambda_L.
    \end{equation*}
    \begin{proof}
        The proof of this statement is a combination of~\cite[Proposition 4.2, Corollary 4.3]{FeKo25}.

    \end{proof}
\end{prop}

%\section{Born Expansion of the Scattering Length}

%-------------------------------
% ########  #### ########      
% ##     ##  ##  ##     ##     
% ##     ##  ##  ##     ##     
% ########   ##  ########      
% ##     ##  ##  ##     ##     
% ##     ##  ##  ##     ## ### 
% ########  #### ########  ###
%-------------------------------

%\vspace{2.5cm}
\bibliographystyle{plainnat}
\bibliography{references}

\end{document}